# Circular Communities in Weighted Directed Networks: Detection, Composition, and Orientation with Economic Dominance Theory

Didier Lebert

Unité d’Économie Appliquée, ENSTA – Institut Polytechnique de Paris
i3-CRG, École Polytechnique – CNRS (UMR 9217)
didier.lebert@ensta.fr

## Abstract

Economic networks are shaped not only by the flows they exchange, but also by the circuits through which dependence returns to its starting point. Economic Dominance Theory (EDT), initiated by Lantner, measures this circular interdependence through the determinant of a normalized matrix of directed relations. This paper develops that foundation into a coherent method for detecting and interpreting circular communities. It first identifies the relations that sustain feedback and uses them to construct partitions. Arc removal, Schur-complement merging, and a hybrid procedure explore complementary arrangements of blocks; a common criterion selects the partitions that internalize the greatest excess circularity relative to a uniform reference over ordered pairs. The method then opens the resulting structures from within: closed walks are distinguished by length, circularity is allocated exactly among the arcs and nodes that carry it, and its antisymmetric component reveals the orientation of returns and the circulatory roles of nodes. The same four-node example accompanies the formal argument throughout. Applications to 42 economics journals, the cat cortex, international trade in vehicle parts and electricity, and a world input–output table illustrate how circular communities differ from groupings based on exchange volume alone. In the citation network, a small economic-history group carries a striking share of internalized feedback; the odd-length reading reveals different geographical and functional organizations; and the allocated current shows how strongly circulating networks can remain weakly oriented. Together, these developments make EDT a practical framework for locating communities and explaining the feedback structures that hold them together.

# A guide to the argument

Economic Dominance Theory (EDT) begins with an intuitively accessible idea: a relation becomes part of circular interdependence when influence can travel through the network and come back. This paper shows how that idea leads from observed flows to a measure of feedback, from feedback to communities, and from communities to a description of the relations and positions within them. No prior reading of Lebert (2026a) is required. The argument is self-contained; Lantner's determinant and each subsequent construction are introduced before they are used.

The first movement answers the question of location: which arcs sustain returns, and which blocks keep those returns inside? The second distinguishes the lengths of the underlying closed walks and broadens the exploration of possible partitions. The third examines the communities that have been found: how their circularity is shared among relations, whether it follows a preferred direction, and which nodes play similar circulatory roles. Table 1 summarizes these three movements, all based on the same determinantal object.

**Table 1. From a flow network to the communities, directions, and roles of its feedback.**

| Question asked | EDT object used | What the reader learns | Sections |
| --- | --- | --- | --- |
| How much return does the network contain? | Determinant and Lantnerian circularity | Acyclic transmission and circular interdependence are separated by one determinant. | 2 |
| Where do returns become internal to groups? | Arc removal, trajectories of partitions, internalization criterion | Arc contributions generate candidate communities; an internalization criterion compares them. | 3–4 |
| What kinds of returns organize the blocks? | Lantner polynomial, traces and roots-of-unity filters | Closed-walk lengths distinguish bilateral back-and-forth from other forms of feedback. | 5–8 |
| Which relations and nodes carry the return? | Integrated allocation of the Aumann–Shapley type | An exact allocation distributes total circularity across the structure. | 9 |
| How is circulation directed, and who plays which role? | Antisymmetric part of the allocation and its spectral modes | A balanced current and a role analysis describe the organization inside and across blocks. | 10–12 |

Sections 2–4 build the basic method, beginning with flows and ending with a partition of the 42-journal citation network. Sections 5–8 show why a community supported by reciprocal pairs need not be the same as one supported by odd-length returns, and explain how the candidate-search procedures complement one another. Sections 9–12 revisit the same networks from inside their circulating structures: allocation identifies the relations carrying the return, orientation describes its net direction, and roles compare the ways in which nodes participate. The proofs and implementation details are provided in appendices; the main text concentrates on the reasoning and its interpretation.

A four-node example provides a common reference throughout. A, B, and C form a directed cycle, while A also sends a flow to D, which does not return it. The circuit will be seen first as a determinant, then as a three-node block, then as an amount distributed equally among its three arcs and finally as an oriented current. Reusing the same example makes visible what each mathematical step adds to the preceding one.

One distinction guides the entire analysis: propagation is not the same as circular interdependence. A chain can transmit influence without closing a return. The determinant records the closed component; the internalization criterion shows where that component lies; allocation and orientation tell us how it circulates. Appendix E relates the notation to the earlier EDT working paper.

# Contents

# 1 Introduction

Consider a network of international trade, inter-industry transactions, or scientific citations. Some flows are large and lead outward along open chains; others, even when modest, connect actors through sequences that return to their origin. The second configuration creates a collective interdependence: each position belongs to a structure in which influence can circulate and come back. The question that motivates this paper is whether such returns can reveal the communities of a directed network. We show that Economic Dominance Theory provides the algebra, the algorithms, and an interpretable selection criterion needed to answer it.

The usual language of community detection is that of concentration. Modularity (Newman and Girvan, 2004), including its extension to weighted directed networks (Leicht and Newman, 2008), looks for blocks whose internal connections exceed a reference based on network strengths. EDT offers a complementary structural question: not simply whether links are numerous or strong inside a group, but whether they form returns that bind its members together. An open hierarchy may carry large flows without sustaining much circularity, while a smaller group can be tightly interdependent through repeated feedback. The distinction is particularly useful in networks where size and concentration do not tell the whole story (Fortunato and Barthélemy, 2007; Piccardi and Tajoli, 2012).

The approach builds on a distinct theory of network structure. It starts from Economic Dominance Theory (EDT), initiated by Lantner (1972, 1974), which gives an algebraic form to Perroux’s (1950) programme on economic spaces and which is best understood as a prolongation of input–output analysis toward the study of network structure. In EDT the structuring object is not the concentration of links but the *interdependence* they generate. A directed flow from $i$ to $j$ creates a dependence; when a chain of such flows returns to its origin, dependence becomes interdependence. This circular component is read in the determinant of the Ghosh or Leontief matrix associated with the network. The determinant expands over collections of disjoint elementary circuits. It equals one in an acyclic structure and approaches zero when feedback becomes predominant. This reading has been applied to international trade flows by Lantner and Lebert (2015) and Lebert and El Younsi (2015), extended to multilayer trade structures by Lebert and Poindron (2025), and given a dynamic form in the first paper of this series (Lebert, 2026a).

The paper's first contribution is to turn EDT into a sequence of operations for finding communities. From the normalized flow matrix, we identify the relations that belong to returns; from those relations, we generate candidate groupings; from the determinant of each grouping, we evaluate how much of the network's circularity has become internal. This construction gives community detection a meaning rooted in interdependence. Its second contribution is to make the resulting communities readable: the lengths of returns describe what holds them together, the allocation identifies the relations carrying their circularity, and an oriented current reveals how that circulation is organized. These are successive questions about one network, not separate inventories of indicators.

**Locating circular interdependence.** Lantner's determinant gives a global measure of feedback. Jacobi's formula makes the effect of deleting each arc calculable (Lebert and Poindron, 2025): an arc matters when its removal destroys returns. Removing the least consequential arcs and rebuilding the remaining strongly connected groups generates a sequence of candidate partitions. The partition theorem then measures how much circularity closes within any proposed blocks. Comparing that internalized amount with a uniform-pair reference leads to an explicit criterion of excess internalization. Schur-complement merging and a hybrid procedure enlarge the range of candidate partitions, while retaining the same criterion for their evaluation. Capacity normalization keeps the economic meaning of the original global matrix throughout this process.

**Reading the composition of communities.** Once the blocks have been identified, their feedback can be examined by length. Indeed, a bilateral reciprocity, a triangle of exchanges and a loop of five countries do not describe the same organization, and two partitions with similar internalization may rest on very different compositions. Spectral tools can in principle distinguish these compositions, through propagation over time, through the alternation of even and odd lengths, or through the frequency associated with phases; but they are usually employed separately and without explicit link to Lantner’s determinant. We show that the three spectral readings are three evaluations of the polynomial $D(z) = \det(I - zB)$, that Lantnerian removals measure masses of closed walks, and that a roots-of-unity filter isolates the share of these masses carried by a class of lengths. Only a class containing odd lengths alone excludes pure reciprocity: classes of multiples, often assimilated to circuits of a given length, contain reciprocities travelled several times. The framework connects EDT to Mason’s gain rule (1953, 1956), to the zeta function of graphs (Bowen and Lanford, 1970), to Bonacich’s centralities (1987) and to the theory of Markovian loops (Le Jan and Lemaire, 2013). On the methodological side, the internalization criterion decomposes exactly by classes, and we separate the *generation* of candidate partitions from their *selection*. Three structured trajectories explore part of the space of partitions: arc removal generalized to a class of lengths, a merging of blocks whose gain is given exactly by a Schur complement, and a hybrid procedure. These trajectories have different blind spots. The partitions they generate are then compared by one principle internal to EDT.

**Understanding how communities circulate.** The final step makes a detected block intelligible from within: which relations carry its circularity, how is it directed, and what roles do its nodes perform? Removal measures are counterfactual: they say what circulation would lose in the absence of an arc or a node, but they do not form a decomposition, since the same closed walk is counted as many times as it uses arcs. We construct a matrix $C(z)$, obtained by radially integrating the sensitivity of circularity to arc weights. It is non-negative, balanced at every node, and sums exactly to total circularity; every closed walk shares its weight equally among its steps. It coincides with the Aumann–Shapley allocation, is identical under row, column or symmetric normalization, and is transposed with the network. Its antisymmetric part $\Omega$ is a divergence-free current that changes sign when the direction of the network is reversed. It vanishes at length two: a reciprocal dyad, even an unbalanced one, is not sufficient to produce an orientation. More generally, orientation vanishes when flows satisfy Kolmogorov’s reversibility criterion. Finally, the allocation provides a new object on which established methods for structural roles can be applied. The resulting role analysis asks which nodes fulfil comparable functions in the circulation that returns upon itself.

**Illustrations and empirical insight.** The network of 42 economics journals compiled by Pieters and Baumgartner (2002) provides a continuous example: we first detect its circular communities, then revisit those communities through their length composition, allocated relations, and oriented positions. The cat cortex (Scannell et al., 1999; Zamora-López et al., 2010) illustrates a comparison with known functional systems, while the BACI trade layers for vehicle parts and electricity reveal contrasting geographical forms of feedback. The 2011 WIOD table extends the method to relations among industries and countries. These cases show readers how to interpret the same formal operations in networks with very different economic or functional meanings.

The illustrations yield a series of connected findings. In the citation network, the economic-history triad carries nearly half of the circularity internalized by the partition selected through the expanded search, although large generalist journals dominate citation volumes. On the cat cortex, the odd-length reading reaches an adjusted Rand index of 0.88 with the four functional systems; in vehicle-parts trade, it reveals a transcontinental organization that differs from the regional blocks found with all return lengths. Allocation then brings a further distinction to light. Across the four networks examined for orientation, the observed current is two to eight times weaker than under randomized directions of bilateral imbalances, even when circularity itself is substantial. Finally, circulatory roles distinguish specialist and satellite patterns in the journal and trade examples, while the input–output case shows how strongly a national circulation regime can shape the role of an industry. Each observation illuminates a different dimension of the same feedback structure.

The repeated return to familiar networks is deliberate. A reader who has identified a community among the journals in Section 4 can subsequently see what lengths sustain it in Section 8, which arcs carry its feedback in Section 9, how those arcs form a net current in Section 10, and which types of participation emerge in Sections 11–12. The empirical material therefore accompanies the conceptual progression: first finding a structure, then understanding how it works.

The argument unfolds in four movements. Sections 2–4 establish the determinantal measure and the first community-detection algorithm. Sections 5–8 distinguish returns by length, introduce complementary exploration procedures, and compare the communities found in four networks. Sections 9–11 move inside those communities by allocating circularity, identifying its oriented component, and defining circulatory roles. Section 12 then brings these three readings together on the empirical networks. Section 13 discusses their relation to other approaches and their conditions of use; Section 14 summarizes what EDT adds to the analysis of network structure.

# 2 The determinantal core: circularity as a mass of closed walks

> **Reading guide.** We begin with the decisive distinction between an open transmission chain and a return circuit. Capacities give the flows a common scale; the determinant then measures the circulation that these normalized relations sustain. Two exact expansions, one by elementary circuits and one by closed walks, explain why this single number can support the community analysis that follows.

## 2.1 Flows, capacities and the interdependence matrix

The construction starts from a weighted digraph with $n$ nodes describing bilateral flows. Let $W = [w_{ij}]$ be the flow matrix, where $w_{ij} \geq 0$ measures the flow sent by $i$ to $j$. Internal flows are excluded: $w_{ii} = 0$ for every $i$. The object analysed is therefore exclusively the network of cross relations. The diagonal is emptied before any margin or normalization is computed. A self-loop contributes neither to capacities nor to the circulation between nodes; keeping it would mix into circularity a feedback that involves no other node.

Write $s_i^{\text{out}} = \sum_j w_{ij}$ and $s_i^{\text{in}} = \sum_j w_{ji}$ for the out-strength and in-strength of node $i$. The *capacity* of node $i$ is the larger of the two:

$$m_i = \max\left(s_i^{\text{out}},\, s_i^{\text{in}}\right). \tag{1}$$

For an isolated node ($m_i = 0$), the corresponding row and column of B are defined as zero. We consider networks with at least two nodes. The matrix of normalized coefficients $B = [b_{ij}]$ is defined by $b_{ij} = w_{ij}/m_i$, that is, $B = \text{diag}(m)^{-1}W$. The interdependence matrix, a Ghosh (1958) matrix, is

$$M = I_n - B. \tag{2}$$

Rows are senders: $b_{ij}$ measures the direct exposure of $j$ to the outgoing influence of $i$, relative to the larger side of $i$’s position. Every row of $B$ sums to at most one, with equality for the nodes whose emissions equal or exceed their receptions. Sub-stochasticity only gives $\rho(B) \leq 1$, where $\rho$ denotes the spectral radius. In an irreducible component, one deficit row is enough to make the inequality strict; in the reducible case, no closed class may remain entirely saturated. We assume

$$\rho(B) < 1$$

and check it before any inversion. Sub-matrices and removals always keep the capacities of the complete network: a local renormalization would change the object being measured.

> **Running example** (flows and capacities). Let A send 2 units to B and 1 to D, let B send 3 to C, and let C send 4 back to A. A, B, and C close a circuit; D receives an open branch. Their outgoing totals are 3, 3, 4, 0; the incoming totals are 4, 2, 3, 1. The capacity of each node is the larger total: 4, 3, 4, 1. After normalization the four non-zero coefficients are A → B = 1/2, B → C = 1, C → A = 1, and A → D = 1/4. We keep these capacities fixed when examining a subset or deleting a relation, so that every comparison refers to the same original network.

The numbers make the spectral condition intuitive. One complete tour A → B → C → A retains one half of the initial weight. Successive tours become less important, so their contributions can be added. The branch A → D participates in propagation but contributes nothing to a closed tour. The determinant thus singles out the part of the structure that returns.

Emptying the diagonal makes the level of aggregation matter. When two nodes are merged, the flows that linked them become self-loops of the aggregate node and disappear from the computation, although they were relations between distinct nodes in the initial network. The effect can be substantial; Section 12.5 gives an example in which aggregation alone would erase 9.5 percentage points of inter-industry flows. We therefore keep native classifications throughout.

## 2.2 Why capacity: singularity under closed canonical normalizations

Capacity normalization preserves the distinction between a node that sends more than it receives and one that receives more than it sends. It thereby gives the matrix a meaningful residual and, under the spectral condition stated above, makes its determinant usable as a measure of circularity. The following two propositions establish the corresponding algebraic properties.

**Proposition 1 (Outflow normalization is singular).** If every node has positive out-strength and one normalizes by out-strength alone, that is, if $m_i = s_i^{\text{out}}$, then $B$ is row-stochastic, its spectral radius equals 1, and $M$ is singular.

*Proof.* Under this normalization every row of $B$ sums to one, so $B\mathbf{1} = \mathbf{1}$: the vector of ones is an eigenvector with eigenvalue 1. Since $B$ is non-negative, the Perron–Frobenius theorem gives $\rho(B) = 1$, hence $\det(M) = \det(I_n - B) = 0$. □

If all in-strengths are positive, normalization by incoming strength on columns is column-stochastic and yields the same singularity. Networks with zero-strength rows or columns require separate treatment; singularity does not follow from these normalizations without the positivity condition. The next proposition states the symmetry between the two readings.

**Proposition 2 (Ghosh–Leontief duality; Miller and Blair, 2009).** Let $B(W)$ be the coefficient matrix built from (1) and (2), and $B(W^\top)$ the one built in the same way from the transposed matrix. Then the interdependence matrix of the reversed network is diagonally similar to the transpose of the original. The determinant, all principal minors, and arc factors (up to reversal of indices) are identical in the two readings. The removal trajectories and their partitions coincide under paired tie-breaking; with independently randomized ties, the two readings induce the same distribution of trajectories.

*Proof.* Capacities are invariant under transposition, the maximum being symmetric in its arguments, so that $m_i(W^\top) = m_i(W)$. It follows that

$$B(W^\top) = \mathrm{diag}(m)^{-1} B(W)^\top \mathrm{diag}(m), \qquad M(W^\top) = \mathrm{diag}(m)^{-1} M(W)^\top \mathrm{diag}(m).$$

A similarity preserves the spectrum, and a diagonal similarity moreover preserves every principal minor, hence every block determinant. For the arc factors, passing to the inverse gives $f_{ij}(W^\top) = f_{ji}(W)$: the two factors attached to the same pair are exchanged without changing value. With paired tie-breaking, the transposed trajectory is the mirror image of the original and yields the same partitions, since strong connectivity is invariant under reversal of all arcs. □

The reading by outlets and the reading by technical coefficients therefore lead to the same partition with corresponding tie-breaking. Only their interpretation changes: a block that is dominant in the first reading is dependent in the second. The determinant records circuits, which are unchanged when their direction is reversed. The economic commentary, on the other hand, must state clearly which direction is retained.

This result should be set against the case excluded by Proposition 1: the two fully stochastic canonical normalizations of the input–output literature set the determinant to zero and make the method empty on a network with positive corresponding margins. The capacity normalization, by bounding each row with a denominator at least equal to its sum, guarantees sub-stochasticity. A row is strictly sub-stochastic when its node receives more than it sends. This row deficit has a direct reading. The sum of row $i$ of $M$ is

$$1 - \sum_j b_{ij} = 1 - \frac{s_i^{\mathrm{out}}}{\max\left(s_i^{\mathrm{out}},\, s_i^{\mathrm{in}}\right)}. \tag{3}$$

The residual is zero when the node sends at least as much as it receives and positive otherwise. It then measures the node’s relative deficit. We shall say that a saturated row corresponds to a node in surplus, whereas a positive residual characterizes a node in deficit. In a citation network, the distinction opposes journals that diffuse more than they absorb to those that absorb more than they diffuse. It recovers an elementary property of the Ghosh matrix: row sums of M are non-negative. These deficits provide the leakage required for invertibility when every closed communicating class contains a deficit row.

Proposition 1 thus receives an economic reading. When all out-strengths are positive, normalizing by out-strength alone saturates all rows and amounts to closing the system artificially. No node can then absorb more than it diffuses, the determinant vanishes and interdependence can no longer be measured. The capacity normalization, on the contrary, keeps the residuals needed for the measure while bounding them.

> **Key point.** The capacity normalization is not a technical convenience. It keeps the deficits and surpluses that prevent the system from being closed artificially. If every row is saturated, the determinant vanishes and the measure of interdependence disappears.

## 2.3 The determinant, circuits and total interdependence

Two properties follow, which will be used constantly. First, $M$ is a non-singular M-matrix, so its inverse is non-negative: the inverse is the Neumann series of $B$,

$$M^{-1} = I + B + B^2 + B^3 + \cdots,$$

all of whose terms are non-negative. The entry $(B^t)_{ij}$ is the total weight of the directed walks of length $t$ from $i$ to $j$, the weight of a walk being the product of the coefficients carried by its successive arcs;

$M^{-1}$ therefore accumulates direct and indirect propagation through walks of every length. Second, the determinant lies in the interval $(0,1]$, the value 1 being reached if and only if the graph is acyclic.

This matrix makes it possible to move from the description of flows to a measure of their circulation. Lantner (1974) established that the determinant of $M$ admits a combinatorial expansion over the Hamiltonian partial graphs of the associated digraph, that is, over the collections of pairwise disjoint elementary circuits; these correspond to the Sachs (1964) subgraphs of spectral graph theory. Each term is the product of the weights of the arcs belonging to the circuits concerned, with a sign determined by their number. The gap between $\det(M)$ and one thus measures, at the global scale, the intensity of circulation. A purely hierarchical structure, without any circuit, gives $\det(M) = 1$, whereas a value approaching zero signals the predominance of feedback loops. For the oriented three-cycle $1 \to 2 \to 3 \to 1$ with coefficients $a$, $b$, $c$, for instance, $\det(M) = 1 - abc$: if any one of the three links disappears, the cycle is broken and the determinant returns to one, even though the remaining open chain still transmits influence.

> **Running example** (what the determinant sees). In the four-node example, the only elementary circuit is A → B → C → A. Its normalized weight is 1/2, so the determinant is $1 - 1/2 = 1/2$ and total circularity is $\ln(2)$, about 0.693. The extra link A → D transmits influence but does not alter that result: there is no route from D back to A. If any of the three circuit arcs is removed, the determinant returns to 1 and circularity becomes zero. The same calculation can be understood without knowing the general determinant expansion.

*This reading is structural, not statistical.* It assumes no null model, no gravity reference, no probability law on links. It measures an algebraic property of the structure itself. It is this autonomy that we intend to preserve all the way to the partition criterion.

It is more convenient to work in logarithmic form. We set

$$J = -\log\det(M). \tag{4}$$

This quantity measures total interdependence; we call it the (Lantnerian) *circularity* of the structure. Unlike the determinant, which is multiplicative, it is additive over independent components. It is zero without feedback and increases as feedback strengthens. All logarithms are natural, so that circularity is expressed in nats.

## 2.4 The Lantner polynomial and the trace formula

The decompositions developed below require looking at the determinant not at a single point but as a function. For $|z| \leq 1$, set

$$D(z) = \det(I - zB), \qquad R(z) = (I - zB)^{-1}, \qquad J(z) = -\log D(z), \tag{5}$$

the logarithm being defined by the analytic branch starting from $J(0) = 0$. We call $D(z)$ the *Lantner polynomial*, $R(z)$ the resolvent, and the variable $z$ the *horizon*. For a set of nodes $A$, we write $D_A(z)$ and $J_A(z)$ for the quantities computed on the principal sub-matrix $B[A]$. $D(1) = \det M$ is Lantner’s determinant, and $J = J(1)$ is total interdependence.

**Proposition 3 (Trace formula).** For $|z| \leq 1$,

$$R(z) = \sum_{t \geq 0} z^t B^t, \qquad J(z) = \sum_{t \geq 1} \frac{z^t}{t} \operatorname{tr}(B^t) = -\sum_{\ell} \log(1 - z\lambda_\ell), \tag{6}$$

where the $\lambda_\ell$ are the eigenvalues of $B$.

The reader may now distinguish two exact descriptions of one object. The determinant expands in elementary circuits, which never repeat nodes; the logarithm of the determinant expands in closed walks, which may traverse the same circuit several times. The first form explains why feedback is structurally decisive; the second permits us to compare the lengths and contributions of returns. Neither description treats a merely open path as circularity.

The term $\mathrm{tr}(B^t)$ is the total weight of the closed walks of length $t$, that is, of the sequences of $t$ arcs that return to their starting point. Since the diagonal of $B$ is zero, the term $t = 1$ vanishes and the series starts at length two. A closed walk is counted in $\mathrm{tr}(B^t)$ with its starting point: the same closed walk appears once for each node at which it can be rooted, and the factor $1/t$ corrects for this multiplicity. A walk may repeat nodes and arcs and must not be confused with an elementary circuit. Unlike Lantner’s expansion, whose signs alternate, this expression has positive terms only. The function $1/D(z)$ is the weighted zeta function of the digraph (Bowen and Lanford, 1970).

> **Reading guide.** The passage from elementary circuits to closed walks is deliberate. Lantner’s determinantal expansion is combinatorial and bears on collections of disjoint circuits. The trace formula, for its part, adds up closed walks that may revisit nodes and arcs. It is this second expression, with positive terms, that makes a clean decomposition by length possible. We use *circuit* for a simple directed cycle and *closed walk* for the terms entering $\mathrm{tr}(B^t)$.

## 2.5 Lantnerian removals measure closed walks

EDT reasons by removal: the centrality of a node is read as the ratio between the determinant of the structure deprived of that node and that of the complete structure, and the circulation mass of an arc as the factor by which its removal multiplies the determinant. These quantities admit an exact reading in terms of closed walks. Let $B^{(ij)}$ denote the matrix deprived of the single arc $(i,j)$ and $J^{(ij)}(z)$ its circularity; let $D_{\bar{\imath}}(z)$ and $J_{\bar{\imath}}(z)$ denote the determinant and circularity of the structure deprived of node $i$. Let $\mu_i(t)$ and $\mu_{ij}(t)$ denote the weight of the rooted closed walks of length $t$ that visit $i$, respectively that use the arc $(i,j)$ at least once.

**Proposition 4 (Removals and closed walks).** For $|z| \leq 1$,

$$\log L_i(z) = \log \frac{D_{\bar{\imath}}(z)}{D(z)} = \log R_{ii}(z) = J(z) - J_{\bar{\imath}}(z) = \sum_t \frac{z^t}{t} \, \mu_i(t), \tag{7}$$

$$\log f_{ij}(z) = \log\left(1 + z \, b_{ij} \, R_{ji}(z)\right) = J(z) - J^{(ij)}(z) = \sum_t \frac{z^t}{t} \, \mu_{ij}(t). \tag{8}$$

For $z = 1$, $L_i = R_{ii}$ is the Lantner centrality of node $i$ and $\log f_{ij}$ is the circulation mass of the arc $(i,j)$, which Section 3 uses as an arc centrality. The proof (Appendix A) combines Cramer’s rule, the matrix determinant lemma and Proposition 3. The identity $L_i = D_{\bar{\imath}}/D$ reveals a characteristic feature of EDT: a local quantity is defined by comparing the determinant of the entire structure with the determinant of the structure in which the node is absent. Local position and global structure are not separate objects.

## 2.6 Four connections

Four connections situate this framework. First, the amplifier of a path defined by Lantner and Lebert (2015), equal to the ratio of the determinant of the structure deprived of the path to the complete determinant, is closely related to the determinant ratio entering Mason’s gain rule (1953, 1956) for signal-flow graphs.

Second, the row sums of $R(z) - I$ are, up to a constant, Bonacich’s (1987) family of centralities, $c(\beta) = \alpha(I - \beta A)^{-1}A\mathbf{1}$, whose parameter $\beta$ is our variable $z$; the capacity normalization makes the whole disc $|z| \leq 1$ admissible, and the point $z = 1$ corresponds to the complete multiplier. The substantive difference is that Bonacich counts open paths starting from a node, whereas circularity bears on closed walks.

Third, in the theory of Markovian loops, the mass of the loops of a sub-Markovian chain is expressed by $-\mathrm{logdet}(I - P)$, and the clusters induced by Poissonian ensembles of loops are governed by ratios of determinants (Le Jan and Lemaire, 2013). The difference $J - J^{\mathrm{intra}}(\Pi)$ used below finds there a probabilistic reading as the mass of the loops that connect distinct blocks. The results on clusters are mainly established for symmetric walks, their extension to general directed matrices must be made explicit, and that theory does not provide the reference term of our criterion.

Fourth, Djurdjevac Conrad et al. (2015) already build groupings from a cycle decomposition of a directed random walk: grouping from cycles is not in itself a novelty. What is specific here is the weighting of cycles through the determinant, the normalization, and the principle by which partitions are selected.

# 3 Locating interdependence: arc centrality and partitions

> **Reading guide.** The determinant tells us how much circularity the network contains. We now use it to answer the question of community detection: which arcs keep returns alive, which groups appear when these relations are rebuilt, and how should we compare the groups obtained? The result is a complete route from the global measure to an interpretable partition.

## 3.1 A circuit-based arc centrality

The global measure (4) can be examined arc by arc through the effect of removal. Lantner’s expansion attributes circulation directly to circuits, but does not indicate what each of the arcs composing them carries. Jacobi’s formula makes it possible to establish this exactly. Let $M^{(ij)}$ denote the matrix obtained by setting to zero the single coefficient with indices $(i,j)$ of $M$, which amounts to deleting the corresponding arc from the digraph.

**Proposition 5 (Determinant lemma).** For every arc $(i,j)$ of the digraph,

$$\det\left(M^{(ij)}\right) = \det(M) \cdot f_{ij}, \tag{9}$$

with

$$f_{ij} = 1 - M_{ij}\,(M^{-1})_{ji}. \tag{10}$$

**Proposition 6 (Arc factors).** Under the assumptions above, $f_{ij} = 1 + b_{ij}\,(M^{-1})_{ji} \geq 1$ for every arc, with equality if and only if no circuit of the digraph uses the arc $(i,j)$.

*Proof.* Off the diagonal, $M_{ij} = -b_{ij}$, which gives the first equality. Since $M$ is a non-singular M-matrix, $M^{-1} \geq 0$ entry by entry, and $b_{ij} \geq 0$ by construction. The product is therefore non-negative. It vanishes only if $(M^{-1})_{ji} = 0$, that is, if there is no path from $j$ to $i$, hence no circuit through $(i,j)$. □

These results specify the meaning of the proposed centrality. Removing an arc can only increase the determinant and bring the structure closer to acyclicity, since a deletion cannot create a circuit. The quantity $\log f_{ij}$ measures exactly the mass of circulation destroyed by this removal; by Proposition 4, it is the weight of all the closed walks that use the arc. It therefore bears on an object different from the betweenness of Girvan and Newman (2002), which counts the shortest paths using the arc. An obligatory passage may thus be central in the geodesic sense without belonging to any circuit; its circuit centrality is then zero. The arc $i \rightarrow j$ matters to the extent that the rest of the network provides a way for influence to return from $j$ to $i$.

> **Running example** (which arc sustains the community?). Deleting A → D leaves the A → B → C → A circuit intact and changes no circularity. Deleting any one of the other three arcs breaks the return and destroys all ln(2) units of circularity. The algorithm therefore recognizes the three circuit arcs as jointly structuring the group {A, B, C}, although their original flow volumes differ. The open branch and the closed circuit play different roles in the same flow network.
>
> **Key point.** An arc's circulatory importance depends on the possibility of returning through the rest of the network. This makes it possible to identify relations that bind a group together rather than merely connect it to the outside.

## 3.2 The removal trajectory and candidate partitions

The factor also provides the order of deletions: the least structuring arc minimizes $\log f_{ij}$, whereas the most circulating arc maximizes it. This leads directly to a removal procedure. At each step, one removes the arc whose factor is minimal, that is, the arc whose disappearance destroys the least circulation. The computation is then repeated on the reduced graph. The most accessory relations thus disappear first, while the most strongly interdependent circuits survive longest.

Equivalently, one may remove at each step the arc that minimizes the gap between the new determinant and the old one.

**Proposition 7 (Equivalent removal rule).** At each step, the arc minimizing $|\det(M^{(ij)}) - \det(M)|$ is the one that minimizes $f_{ij}$.

*Proof.* By Propositions 5 and 6, the gap equals $\det(M) \cdot (f_{ij} - 1)$, a non-negative quantity whose first factor does not depend on the arc considered within a given step. □

The equivalence is exact. It reduces the cost of computation considerably: a single inversion provides all arc factors simultaneously, and a rank-one update by the Sherman–Morrison formula is then sufficient after each removal.

The removal order is recomputed as the network changes, so that an arc is assessed in the structure that remains at each step. If several arcs have the same contribution, ties are broken randomly and the experiment is repeated to assess stability. In the first citation application the largest strongly connected component comprises all nodes. For a general network, the procedures retain the full node set, including all strongly connected components and isolates. These rules make the transformation from arc scores to candidate partitions reproducible.

The removal trajectory bears on arcs, however, not directly on partitions. To move from the former to the latter, the graph is rebuilt from its most circulating elements. Starting from the empty graph, composed of $n$ strongly connected components reduced to isolated nodes, the arcs are reintroduced in the reverse order of their removal and, after each addition, the decomposition into strongly connected components is recorded. Blocks thus form by aggregation around the densest circuits. The number of components decreases from $n$ to 1 along this reconstruction, monotonically: adding an arc can only merge components. For each value $K$ encountered, the partition observed at its first appearance is retained. One thus obtains a family of nested partitions, indexed by their cardinality, which constitutes the structural trajectory of the network. Monotonicity allows extraction by bisection instead of sequential scanning, which divides the computational cost substantially. This gain does not change the results, but makes feasible the thousands of replications used in the tests of Section 4.

The reverse construction is especially revealing: begin with isolated nodes, restore the last surviving links first, and watch the strongly connected groups form and merge. A strongly connected group is one in which each node can reach every other along directed paths. Each such stage proposes a possible partition. The algorithm produces a family of nested ways of dividing the network, rather than one grouping chosen without explanation.

> **Key point.** Arc removal generates a trajectory of candidate communities. The determinant-based selection criterion now gives a common answer to the next question: among these candidates, which grouping captures the most circular interdependence relative to its size?

An alternative reading would follow plateaus of the determinant itself. Such plateaus occur when an arc belongs to no return. In the densely interconnected citation network, however, every arc has a positive circulatory contribution. Strongly connected components therefore provide the informative stages of reconstruction, while the determinant remains the criterion used to compare those stages.

## 3.3 The internalization criterion

The trajectory provides a family of candidate partitions, among which the most informative structural reading remains to be chosen. Let $\Pi = \{A_1, \ldots, A_K\}$ be a partition of the nodes, and $M_b$ the diagonal block of $M$ corresponding to $A_b$. The interdependence *internalized* by the partition is defined as

$$J^{\text{intra}}(\Pi) = -\sum_{b=1}^{K} \log \det M_b. \tag{11}$$

This quantity is bounded. For an M-matrix, Fischer’s inequality implies that the product of the determinants of the diagonal blocks is at least the determinant of the complete matrix (Horn and Johnson, 1985):

$$\det(M) \leq \prod_{b=1}^{K} \det M_b. \tag{12}$$

Taking logarithms and changing sign,

$$0 \leq J^{\text{intra}}(\Pi) \leq J. \tag{13}$$

This is the EDT partition theorem (Lantner, 1974; Lebert, 2026a): suppressing all arcs between blocks cannot decrease the determinant, because it removes every feedback mechanism that requires more than one block. $J^{\text{intra}}$ is the circularity that closes entirely inside blocks; $J - J^{\text{intra}}$ is the circularity that needs at least one block boundary to be crossed.

The partition into unit blocks reaches the lower bound, since it internalizes no interdependence. The single block reaches the upper bound, since it internalizes all of it. Their ratio $J^{\text{intra}}/J$ therefore defines, when circularity is positive, an internalization rate between 0 and 1, which decreases as the partition is refined. Maximizing this rate alone would always lead to the single block; a reference is therefore needed. A linear interpolation based only on the number of blocks would be arbitrary and would ignore their size. A large block accompanied by many unit blocks does not have the same capacity for internalization as a partition of the same cardinality made of blocks of similar sizes.

We retain instead a reference based on pairs. If interdependence were uniformly distributed over ordered pairs, the share internalized by a partition would simply be the share of those pairs that it makes internal:

$$\Delta(\Pi) = J^{\text{intra}}(\Pi) - \frac{\sum_b n_b (n_b - 1)}{n(n-1)} \cdot J, \tag{14}$$

where $n_b$ denotes the cardinality of block $A_b$. Among the candidate partitions, the partition retained is the one that maximizes $\Delta$. The criterion requires neither a gravity model nor a Bernoulli law for links. Its uniform-pair benchmark is an explicit counterfactual convention; it is not mathematically implied by the determinant of $M$. It uses only network size and total observed circularity, and expresses a hypothetical uniform allocation over ordered pairs. The criterion admits a marginal reading. A first-difference analysis identifies the mergers that bring the largest marginal internalization gains; maximizing $\Delta$ instead compares cumulative internalization with the uniform reference. A local maximum occurs where the net discrete gain changes sign, not necessarily where an individual merger brings the largest gain.

> **Running example** (choosing a partition). Consider {A, B, C} | {D}. The first block retains the entire return, so its internalized circularity is ln(2). Of the twelve ordered pairs of distinct nodes, six lie inside the three-node block. The uniform-pair reference is therefore one half of ln(2), and the excess internalization is also one half of ln(2). The four singletons internalize none; the single four-node block internalizes all circularity but receives the same value as its reference, giving zero excess. The intermediate partition stands out because it captures the loop without enlarging the block unnecessarily.
>
> **Key point.** Community detection now has two transparent parts: trajectories construct candidate blocks; the internalization criterion selects the candidate whose blocks capture the greatest excess of the network's circularity relative to the share of node pairs they contain.

## 3.4 Reading the selected partition: internalization and stability

The number of blocks selected can depend strongly on network size and on the geometry of the candidate trajectory, as well as on the arrangement of flows. Applied to null networks that preserve the topology and the two strength sequences of the observed network, the procedure returns optima spread across a substantial range of cardinalities, within which the observed one is not exceptional in this application. It would therefore be improper to conclude from an application that the network studied “has $K$ communities”. What can be tested and concluded is that the sampled null networks do not reproduce the observed excess of internalization under the stated constraints.

A selected maximum is meaningful through its criterion and its comparison set. This is also familiar from modularity, whose maximum on a corresponding random network may be non-trivial. In other words, like any optimization criterion applied to a trajectory of partitions, $\Delta$ designates an optimum without conferring on it, by itself, the status of a *natural* division of the network. The maximal value may be only slightly detached from neighbouring values, so that several levels of partition offer almost equivalent structural readings. A comparable difficulty is well documented for modularity, whose objective function frequently admits many distinct partitions with very close scores (Good et al., 2010). The complete trajectory and the profile of $\Delta$ must therefore be examined together with the selected partition.

The practical outcome is a structural diagnosis that can be explained: the selected partition identifies the blocks, its score measures excess internalized circularity, and its trajectory reveals the neighbouring organizations from which it emerged. These three pieces of information are worth reporting together.

# 4 A first application: cross-citations among economics journals

## 4.1 Data and reading convention

The application uses the network of cross-citations built by Pieters and Baumgartner (2002) for 42 economics journals between 1995 and 1997. Copic et al. (2009) used the same corpus to illustrate their maximum-likelihood method of community detection. The comparison therefore bears on a strictly identical object. Journal acronyms are listed in Appendix B.

The direction convention commands the whole interpretation and must be made explicit. The coefficient $w_{ij}$ measures the number of times journal $i$ is cited by journal $j$: row $i$ therefore describes the diffusion of $i$, that is, the whole of its outlets in citations. This is a Ghosh reading applied to “ideas”, and the associated graph is an influence graph in Lantner’s (1974) sense. The corpus confirms it: *Econometrica* has a ratio of row sum to column sum of 6.52, and the *Journal of Political Economy* a ratio of 4.84, whereas the *Journal of Economic Literature* and the *Journal of Economic Perspectives*, which are survey journals, reach 0.74 and 0.58 respectively.

The corpus contains 55,271 citations, of which 11,751 self-citations (21.3% of the total) are removed in accordance with the construction of Section 2. The network of cross relations therefore carries 43,520 citations, distributed over 783 of the 1,722 possible ordered pairs, for a density of 0.455. The digraph forms a single strongly connected component comprising the 42 journals. The whole network is thus analysed.

The capacity normalization gives a spectral radius of 0.5457, well inside the unit disc, and a determinant of 0.5150. The total interdependence of the structure is therefore $J = 0.6636$. The factors associated with the 783 arcs range from 1.0000002 to 1.1634. None reaches exactly one: every arc takes part in at least one circuit. This is consistent with the strong connectivity of the digraph and confirms that the reading by plateaus of the determinant is degenerate here.

## 4.2 Circuit mass is not betweenness

The mass of circuits is highly concentrated. The first five arcs of the ranking link the same three journals: *Journal of Economic History* (JEH), *Economic History Review* (EHR) and *Explorations in Economic History* (EEH). The arc JEH → EHR alone carries a logarithmic mass of 0.1513, and the reverse arc 0.1421. The sixth, from the *Journal of Monetary Economics* to the *Journal of Economic Theory*, falls to 0.0347. The difference with betweenness is clear-cut. Betweenness places at the top the large-volume generalist journals, notably the *American Economic Review* (AER), whereas circuit centrality favours a specialized triad of more modest volume but almost perfectly reciprocal. An arc may therefore be an obligatory passage without carrying any circuit or, on the contrary, take a strong part in circulation without being geodesically central.

Figure 1 generalizes this contrast to the 783 arcs. The rank correlation between the two measures is only 0.511, and their extremes overlap little. The arcs of the economic-history triad dominate the mass of circuits without being particularly central in terms of betweenness, whereas the arcs with the highest betweenness, all directed toward the *American Economic Review*, occupy middling positions in the circuit ranking. The clearest example is the arc from *Explorations in Economic History* to the *Economic History Review*: its betweenness is zero, but its circuit mass places it seventh. More generally, 548 of the 783 arcs, or 70% of the network, have zero betweenness, whereas none has zero circuit mass. The circuit reading therefore distinguishes relations that geodesics leave undifferentiated.

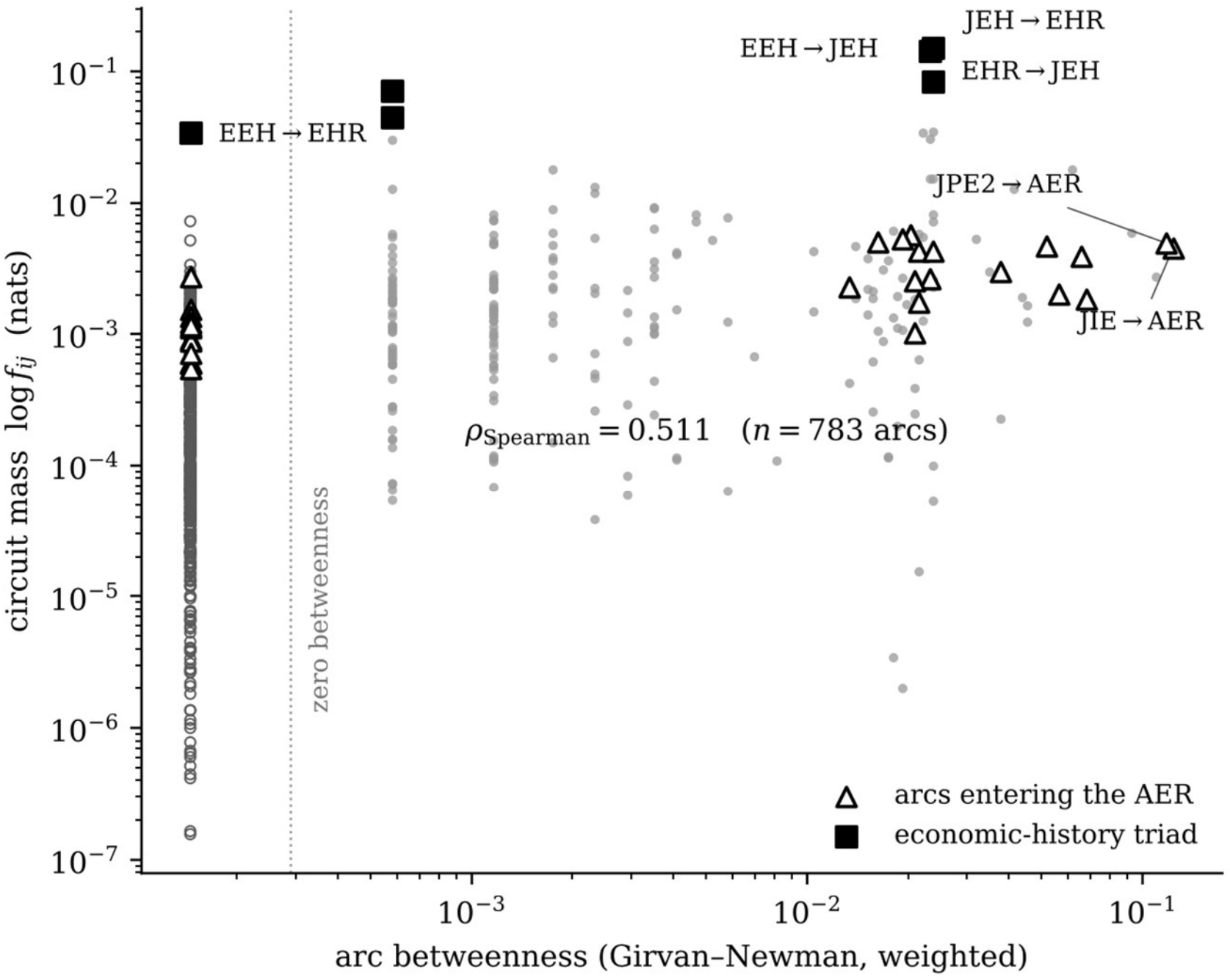

**Figure 1. Circuit mass and arc betweenness for the 783 arcs of the citation network.**

*Note.* Each point is an arc. Vertical axis: circuit mass $\log f_{ij}$ of Proposition 5; horizontal axis: arc betweenness in the sense of Girvan and Newman (2002), computed on the weighted graph. Both scales are logarithmic. Black squares are the six arcs internal to the economic-history triad; white triangles are the arcs entering the *American Economic Review*. The open circles aligned on the left are the 548 arcs with zero betweenness, plotted at a conventional abscissa so as to remain visible on a logarithmic scale. Computing weighted betweenness requires converting weights into distances; we use the inverse of the flow, a common practice in this context. $\rho_{\text{Spearman}}$ is Spearman’s rank correlation coefficient.

## 4.3 Partition along the arc-removal trajectory

As arcs are reintroduced, the internalization criterion reaches its maximum for a partition into nineteen blocks, with $J^{\text{intra}} = 0.4564$, a uniform reference of 0.0509 and therefore $\Delta = 0.4056$ (Figure 2). The corresponding internalization rate is 0.688. In other words, this partition selected along procedure A captures a little more than two thirds of total interdependence. The partition comprises nine non-trivial blocks and ten isolated journals. Table 2 gives its decomposition, ordered by decreasing contribution to internalized interdependence. This is the optimum within procedure A; the final maximum rule, which also considers other trajectories, is introduced in Section 6 and gives a different optimum in Section 8.1.

The number 50.9% in Table 2 refers to circularity internalized by this procedure-A partition, not to 50.9% of the network’s citations and not to the final partition obtained when the alternative algorithms of Section 6 are allowed. These denominators matter for the economic reading: a small thematic group can carry a major part of the feedback without dominating the volume of exchanges.

**Table 2. Decomposition of internalized interdependence ($K = 19$).**

| Block | $-\text{logdet}$ | % of $J^{\text{intra}}$ |
| --- | ---: | ---: |
| EHR, EEH, JEH | 0.2323 | 50.9 |
| E, IER, JE, JET, JHR, JLE1, JME1, OBES, RES1, RES2 | 0.1103 | 24.2 |
| AJAE, JEEM, LAE | 0.0444 | 9.7 |
| AER, JME2, JPE1, QJE | 0.0164 | 3.6 |
| JLE2, JLEO, RJE | 0.0152 | 3.3 |
| HE, JHE | 0.0151 | 3.3 |
| EG, JDE, WD | 0.0126 | 2.8 |

| Block | $-\text{logdet}$ | % of $J^{\text{intra}}$ |
| --- | --- | --- |
| JPE2, NTJ | 0.0073 | 1.6 |
| CJE2, JIE | 0.0028 | 0.6 |

*Note.* The isolated journals are BPEA, CJE1, EI, EJ, EER, JCE, JEL, JEP, JUE and OEP (see Appendix B).

Figure 2 gathers these results. The upper panel shows the observed trajectory of the criterion, the mean of the two hundred null networks described in Section 4.5, the interval between their 5th and 95th percentiles, and the maximum reached over all replications. From 4 to 40 blocks, the observed curve lies above the maxima of the sampled null trajectories. This comparison pertains to the trajectory generated by procedure A and to the finite null ensemble, not to every admissible rearrangement or to the eventual maximum-rule partition. The figure also makes visible the extent of the plateau that surrounds the maximum: between 13 and 27 blocks, the criterion varies by less than 5%, and the selected peak stands out only weakly. The lower panel decomposes the criterion into its two terms, internalized interdependence and the uniform pair reference, whose shaded gap is precisely $\Delta$.

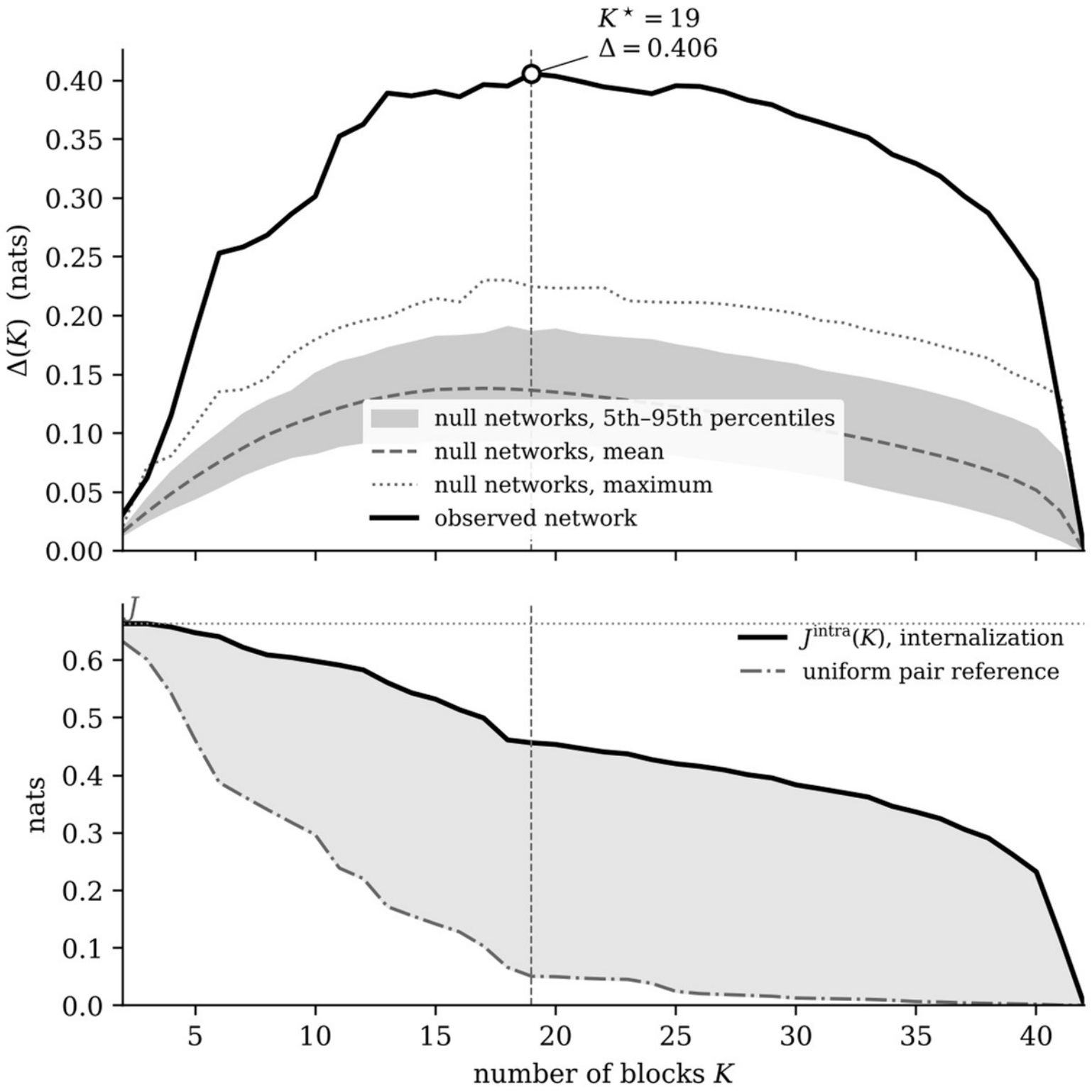

**Figure 2. The internalization criterion along the trajectory, compared with the null model.**

*Note.* Upper panel: $\Delta(K)$ for the observed network (solid line), mean of the 200 null networks with preserved margins and support (dashed), interval between the 5th and 95th percentiles of their distribution (shaded area), and maximum reached over the 200 replications (dotted). The circle marks the observed maximum, $K = 19$ and $\Delta = 0.4056$. Lower panel: internalized interdependence $J^{\text{intra}}(K)$ (solid line) and uniform pair reference (dash-dotted); the shaded area between the two curves is the criterion $\Delta$. The horizontal line marks total interdependence $J = 0.6636$. All values are in nats.

Two properties stand out from the partition. The blocks are, first, thematically readable: economic history, theory and general econometrics, agricultural and environmental economics, generalist journals, law and industrial organization, health, development, public finance and international trade. This organization is obtained without any disciplinary information, from citation flows alone. The distribution of interdependence is, second, very asymmetric. Three economic-history journals carry 50.9% of internalized interdependence; the theoretical block, which has ten journals, carries 24.2%, and the seven other blocks together less than a quarter. Circulation is therefore not organized around poles of comparable weight, but around a strongly looped focus surrounded by more peripheral sets.

The contrast with the generalist journals is particularly instructive. The *American Economic Review*, the *Journal of Political Economy*, the *Quarterly Journal of Economics* and the *Journal of Monetary Economics* form a block, but it carries only 3.6% of internalized interdependence although it concentrates a large share of citation volume. *Volume and circulation are two distinct properties.* The distinction between cognitive surplus and deficit confirms it. Only eight journals diffuse at least as much as they absorb: *Econometrica* (6.52), *Journal of Political Economy* (4.84), *Quarterly Journal of Economics* (3.46), *American Economic Review* (2.88), *Review of Economic Studies* (2.59), *Brookings Papers* (1.86), *Journal of Law and Economics* (1.53) and *Journal of Monetary Economics* (1.10). The generalist quartet is there in full.

The economic-history triad has the opposite profile. In this procedure-A partition, it alone carries more than half of internalized interdependence, but remains clearly in deficit: 0.64 for *Explorations in Economic History*, 0.40 for the *Economic History Review* and 0.23 for the *Journal of Economic History*. These journals therefore absorb more than they diffuse while constituting the main focus of circulation of the network. Dominance and circulation appear here as two distinct dimensions of the structure.

## 4.4 Stability, duality and normalization

The stability of this partition can first be assessed through the random resolution of ties. Over 200 independent trajectories, the maximum of $\Delta$ is always reached for nineteen blocks, and the co-classification matrix is degenerate: each pair of journals is either always grouped or never. The partition therefore does not depend on the order in which ties are resolved. Likewise, the dual invariance established by Proposition 2 has been checked numerically. Applied to the transposed matrix, the procedure returns the same determinant to the fifteenth decimal, the same value of nineteen blocks and exactly the same partition, even though the two coefficient matrices differ appreciably (the maximal gap between their entries reaches 0.4629). The result does not depend on the reading direction, as anticipated.

Robustness to the choice of normalization provides a more demanding test. Proposition 1 excludes fully stochastic canonical normalizations because they make the determinant singular. We therefore use, as a symmetric variant, the half-sum of in- and out-strengths. The spectral radius is then 0.7306. The arc-removal optimum has twenty-one blocks, and its adjusted Rand index relative to the nineteen-block procedure-A partition reaches 0.727. The seven thematic blocks are unchanged; only the theoretical block splits in two. Economic history remains the first contributor, with 29% of total interdependence.

## 4.5 A null model with preserved margins and support

Beyond its internal stability, the significance of the partition must be assessed by means of a null model that undoes the arrangement of flows without altering the quantities on which the construction depends. Two constraints are required: the support of the digraph must be preserved, failing which the comparison would bear on networks of different densities, and the two strength sequences must be preserved as well, since the capacities $m_i$, and therefore the whole normalization, depend on them.

Other null models were considered but do not hold the same conditions fixed. A multinomial model based on marginal strengths produces networks with about 1,570 arcs, rather than the observed 783, and thus changes the support constraint. It yields a $z$-score of 131, which is not comparable to the test conditional on the observed support. Permuting weights on a fixed support, or changing the support while retaining the weight distribution, generally changes node strengths and hence the capacity denominators. Such models answer other conditional questions; a higher total circularity does not, by itself, invalidate a null model. The configuration reference underlying modularity is different again: it builds expected connections from node strengths rather than preserving the observed support and both margins exactly.

Checkerboard rewiring satisfies the two constraints exactly. One chooses two arcs $(i,j)$ and $(k,l)$ such that the crossed positions $(i,l)$ and $(k,j)$ also carry flows. An integer quantity $\delta$ is then transferred: $\delta$ is added to the first two positions and subtracted from the other two. As long as $\delta$ is bounded so as to keep the four cells strictly positive, the operation preserves row sums, column sums and the support. A succession of such moves defines a random walk on the set of matrices having the same margins and the same support as the observed matrix. We produce 200 replications, each after 150,000 attempted moves. Table 3 summarizes the results.

**Table 3. Comparison with the null model with preserved margins and support (200 replications).**

| Statistic | Observed | Null (mean $\pm$ s.d.) | Null (max) | $z$ |
| --- | --- | --- | --- | --- |
| Maximal $\Delta$ | 0.4056 | $0.1464 \pm 0.0276$ | 0.2302 | 9.38 |
| Total interdependence $J$ | 0.6636 | $0.3492 \pm 0.0305$ | 0.4482 | 10.32 |

In both cases, no replication reaches the observed value. With the usual correction for a Monte Carlo test, the empirical $p$-value is therefore $p = (0 + 1)/(200 + 1) = 0.005$. The observed arrangement of citations produces 1.9 times more interdependence than the mean of the simulated rearrangements, and this interdependence is 2.8 times more internalizable by a partition. The gaps are of the order of nine to ten standard deviations, and the maximum obtained over 200 replications remains far below the observed value.

The checkerboard test deliberately holds fixed the connections and the in- and out-strengths on which normalization depends. Its samples retain some similarity with the starting network: the average correlation of weights is 0.56, with a range from 0.48 to 0.66. The observed excess of internalization remains much larger than the sampled values, while the strength of the Monte Carlo inference depends on the mixing behaviour of this constrained randomization.

The test also separates two questions that are sometimes confused. Observed internalization is unusually high relative to the sampled rearrangements, while the number of blocks selected is similar to their typical cardinality (nine to twenty-four, with a mode at eighteen). The substance of the result is therefore the organization and strength of the blocks' feedback, not the number nineteen taken in isolation.

The null model is an external check on a partition that has already been defined by EDT. It measures how the observed distribution of feedback compares with rearrangements that keep capacities and topology fixed; Section 8 applies the same logic to the other networks and to filtered lengths.

## 4.6 Comparison with a likelihood-based partition

A last assessment confronts these results with the partitions proposed by Copic et al. (2009). Their method maximizes a likelihood with two parameters, corresponding to the probabilities of within- and between-community links. Evaluated by our criterion, their four partitions obtain $\Delta = 0.3860$ for 16 blocks, 0.3777 for 7 blocks, 0.3562 for 20 blocks and 0.3219 for 24 blocks. The partition selected by the internalization criterion reaches a higher value, equal to 0.4056.

The likelihood comparison reveals the specificity of the criterion. At fixed cardinality, the Copic et al. (2009) partitions have higher log-likelihood at 24 and 20 blocks, whereas the EDT trajectory does better at 7 blocks and coincides at 16. Between 18 and 17 blocks, the two criteria give strikingly different readings: bringing the generalist quartet into the theoretical block changes likelihood markedly but leaves excess internalized circularity nearly unchanged. The merger adds 16.7% of total citation flows from the quartet (15.7% from AER alone), yet its gain in log-circularity (0.0381) is almost offset by the rise in the pair reference (0.0370 over 48 added internal ordered pairs).

This divergence agrees with the reading of Pieters and Baumgartner (2002). They describe the generalist block as the top of a hierarchical organization, fed by large flows coming from the other fields but with little reciprocity. The corpus confirms it: the quartet receives 5,251 citations from the theoretical core and sends it only 1,998. It is therefore dominant in Lantner’s sense, since it influences more than it is influenced in return. This dominance generates few circuits, which is precisely what the determinant distinguishes from a mere concentration of volume.

The two criteria therefore capture different objects. Likelihood rewards the concentration of volumes; internalization measures a gain in circulation net of the cost induced by the size of blocks. A set that is dense in the first sense may remain weakly looped in the second. Economic Dominance Theory invites us precisely to distinguish these two properties.

## 4.7 What the first community analysis reveals

The journal example makes the method tangible. A determinant measuring global feedback becomes an arc score, a sequence of reconstructed strongly connected groups, and finally a partition chosen by excess internalization. The economic-history triad is particularly instructive: its feedback is strong even though its citation volume is modest, whereas large generalist journals dominate many open influences. EDT thus distinguishes the volume of exchange, positions of dominance, and the circular interdependence that sustains a community.

The trajectory also teaches us how to read a result. The nineteen-block solution of procedure A is stable in the reported tie-breaking experiments, and its criterion has a wide high-scoring range nearby. The number nineteen is therefore less informative than the blocks' contributions and the path by which they form. The checkerboard comparisons show that the observed internalization is unusually strong under the chosen restrictions on the rearrangements.

We can now deepen this first view without changing the determinant. Different communities may be sustained by different kinds of returns. Moreover, another path through the space of partitions may reveal a grouping with higher internalization. Sections 5 and 6 answer these questions in sequence: first we distinguish the lengths of closed walks, then we enrich the search for partitions while preserving one common selection principle. Later, in Sections 9–12, the same feedback will be distributed among arcs and read as an oriented current.

# 5 Decomposing circularity by the length of closed walks

> **Reading guide.** Circularity is a sum of returns, and those returns have different lengths. A two-step back-and-forth, a three-country loop, and a longer chain that closes are distinct ways of producing interdependence. The trace expansion allows us to examine them separately, so that a detected community can be characterized by the kind of feedback that holds it together.

The first partition groups together all forms of return. The natural next question is what the underlying circulation is made of. For example, a pair of countries that trade intensely in both directions can be part of a strong all-length block, while several countries connected through an oriented triangle can form a collective return that is not visible in bilateral volumes alone. The log-determinant series distinguishes these mechanisms by the length of their closed walks. This is a way of describing the inner structure of a community, not a replacement for the partition criterion.

## 5.1 Three readings of one function

The quantities of Proposition 4 are generating series $X(z) = \sum_t x_t \, z^t$ with non-negative coefficients, indexed by the length of walks. The three usual spectral readings correspond to three choices of $z$ (Figure 3).

The reading by *propagation* fixes $z = r \in (0,1]$. The weight $r^t$ attenuates long walks, and Lantner’s point is recovered for $r = 1$. This parameter recalls the walk time of Markov stability (Delvenne et al., 2010) without being identical to it, because the walks are closed here, the structure “leaks”, and $r$ does not represent a calendar duration.

The reading by *sign* fixes $z = -1$. $X(-1)$ opposes even lengths to odd ones, like the negative parameter $\beta$ by which Bonacich (1987) defines power in exchange networks.

The reading by *frequency* travels along the circle $z = e^{i\theta}$. $X(e^{i\theta})$ is the Fourier transform of the length profile, that is, the frequency response in the sense of graph signal processing (Sandryhaila and Moura, 2013). Its values at the roots of unity isolate classes of lengths.

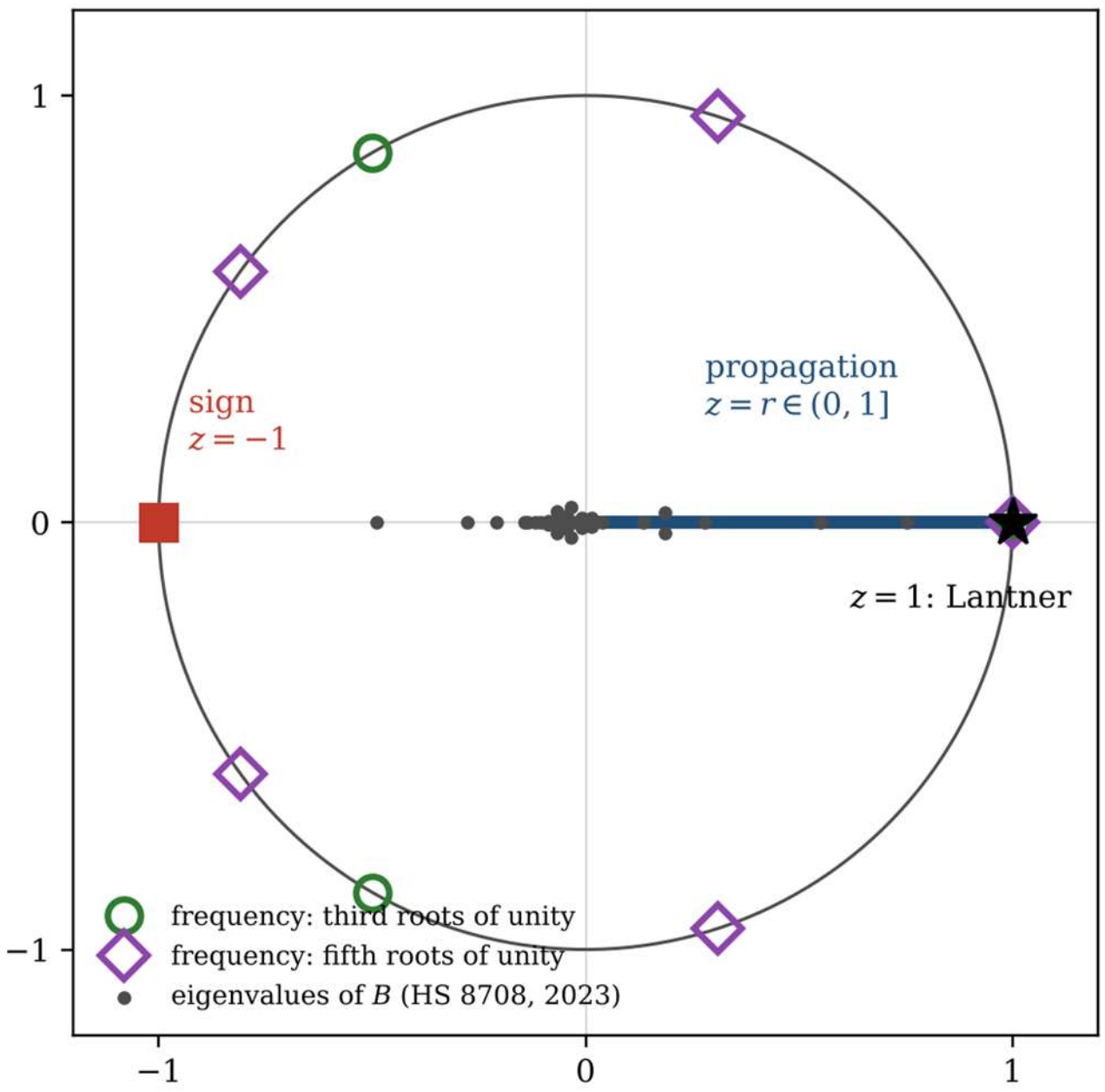

**Figure 3. The three readings in the plane of $z$.**

*Note.* The real segment corresponds to propagation, the point $z = -1$ to sign, the roots of unity to frequency (circles: third roots, diamonds: fifth roots); the point $z = 1$ is Lantner’s. The grey dots are the eigenvalues of $B$ for trade in vehicle parts (HS 8708, 2023).

## 5.2 The roots-of-unity filter

**Proposition 8 (Roots-of-unity filter).** For $k \geq 1$, $0 \leq s < k$, $r \in (0,1]$ and $\zeta = e^{2i\pi/k}$,

$$X_{k,s}(r) = \frac{1}{k}\sum_{a=0}^{k-1} \zeta^{-as}\, X(r\,\zeta^{a}) = \sum_{t \equiv s \,(\mathrm{mod}\, k)} x_t\, r^t \geq 0, \qquad \sum_{s=0}^{k-1} X_{k,s} = X. \tag{15}$$

The proof rests on the fact that $\frac{1}{k}\sum_a \zeta^{a(t-s)}$ equals 1 if $t \equiv s$ modulo $k$ and 0 otherwise (multisection of series). The reading by sign is the case $k = 2$: $X_{2,1} = 1/2\,(X(1) - X(-1))$ is the odd part.

We write $J_{k,s}(r)$ and $[\log f_{ij}]_{k,s}(r)$ for the filtered quantities. Thus $J_{2,1}$ is the interdependence carried by closed walks of odd length, and $J_{3,0}$ that of lengths 3, 6, 9, and so on. A class $(k, s)$ is the set of lengths congruent to $s$ modulo $k$; the class $(1,0)$ contains all lengths. $J_{k,s}$ is evaluated from the eigenvalues of $B$; arc masses are evaluated by the direct formula of Proposition 4 or, failing that, by the difference between the filtered circularities of the complete and reduced structures.

> **Interpretation of the filters.** A reciprocal pair A ↔ B generates closed walks of length 2, 4, 6 and so forth: the same two nodes can be visited repeatedly. Consequently, the class “multiples of three” contains some length-six walks even in a network with no triangle. The odd-length filter excludes these bilateral returns, but it also excludes directed squares and every other even-length return. It is therefore a deliberate choice of which kind of feedback to study, not an operation that simply subtracts reciprocities while leaving everything else unchanged.

## 5.3 Which classes exclude reciprocity

A class of lengths does not correspond to a type of circuit. Multiples of 3 contain triangles, but also a reciprocity travelled three times (length 6); multiples of 5 contain a reciprocity travelled five times (length 10). The following proposition states which classes exclude pure reciprocity.

**Proposition 9 (Selectivity with respect to reciprocity).** If the sub-structure $B[A]$ is bipartite, in particular if it reduces to reciprocities without any circuit of odd length, then $J_{k,s}(B[A]) = 0$ for every class all of whose lengths are odd, that is, for $k$ even and $s$ odd. For any other class, $J_{k,s}(B[A]) > 0$ as soon as $B[A]$ contains a reciprocity.

In a bipartite digraph, every closed walk has even length. A class with $k$ odd contains lengths of both parities ($s$ and $s + k$), and a class with $k$ and $s$ even contains only even lengths; a reciprocity produces closed walks of all even lengths. Filtering on odd lengths also removes genuine simple even-length cycles (for example, a directed cycle of length four), not just reciprocal dyads. The class of odd lengths, $(k, s) = (2,1)$, is therefore the widest of the classes that isolate the circularity going beyond reciprocity. It is the one we retain as the main filter; multiples of 3 are reported as a complement, together with the share of length 6.

> **Key point.** A class of lengths does not automatically correspond to a shape of circuit. Multiples of 3 contain triangles, but also back-and-forth movements repeated until a length that is a multiple of 3 is reached. Odd circularity therefore plays a special role: it is the widest class that excludes every purely bipartite structure and, with it, pure reciprocity; the exclusion of other even-length cycles must not be overlooked.

## 5.4 Invariance to the reading direction and parity

The construction can be applied to the transposed matrix $W^\top$, which amounts to moving from a reading by outlets (Ghosh) to a reading by supplies (Leontief).

**Proposition 10 (Invariance to the reading direction).** For every $z$, the two readings give the same $J_{k,s}$ and the same block determinants, and exchange $[\log f_{ij}]_{k,s}$ and $[\log f_{ji}]_{k,s}$. The criteria of Section 6 are therefore identical for every partition. The trajectories of the removal procedure coincide up to transposition if ties are paired by transposition; under uniform random tie-breaking, invariance holds for the law of the trajectories and not for each realization.

Capacities being invariant under transposition, $B(W^\top) = \mathrm{diag}(m)^{-1} B(W)^\top \mathrm{diag}(m)$ (Proposition 2): $I - zB(W^\top)$ is similar, by a diagonal similarity, to the transpose of $I - zB(W)$, and all its principal minors are preserved.

The proposition admits a more general reading. Write the symmetrically normalized form $\hat{B} = \mathrm{diag}(m)^{-1/2}\, W\, \mathrm{diag}(m)^{-1/2}$, which is similar to $B$, and its decomposition $\hat{B} = S + K$ into a symmetric part, reciprocity, and an antisymmetric part, bilateral imbalances (Lebert, 2026b). Changing the reading direction amounts to replacing $K$ by $-K$. All circularity quantities are therefore even in $K$, and in particular

$$\mathrm{tr}(\hat{B}^2) = \| S \|_F^2 - \| K \|_F^2, \qquad \mathrm{tr}(\hat{B}^3) = \mathrm{tr}(S^3) + 3\,\mathrm{tr}(SK^2), \tag{16}$$

where $\|\cdot\|_F$ is the Frobenius norm. The asymmetry budget $\| K \|_F^2$ is subtracted one for one from the circularity of length 2, and odd lengths depend on the orientation of imbalances through the term $\mathrm{tr}(SK^2)$. By construction, the method sees only what is even in $K$; quantities that change sign with the reading direction, such as the Hodge potential or the Balassa index, belong to another analysis. Section 10 returns to this limitation and makes it its starting point.

# 6 Constructing and comparing circular communities

> **Reading guide.** Once circularity can be filtered by length, the community search can target the corresponding kind of return. The selection principle stays the same, but we let different algorithms generate candidates. Arc removal, block merging and a hybrid trajectory reveal complementary possible structures; the highest excess internalization among their candidates gives the selected partition.

## 6.1 The filtered criterion

For a class $(k, s)$, a horizon $r$ and a partition $\Pi = \{A_1, \ldots, A_K\}$ of the nodes, with cardinalities $n_b$, the filtered internalized interdependence and the criterion are defined as

$$J_{k,s}^{\mathrm{intra}}(\Pi; r) = \sum_b J_{k,s}(B[A_b]; r), \qquad \Delta_{k,s}(\Pi; r) = J_{k,s}^{\mathrm{intra}}(\Pi; r) - \frac{\sum_b n_b (n_b - 1)}{n(n - 1)} J_{k,s}( \tag{17}$$

The reference that is subtracted is that of Section 3: it corresponds to an internalization uniformly distributed over ordered pairs of nodes. For a block of given size, it therefore indicates the circularity that would be internalized if interdependence had no particular propensity to concentrate in that block. A positive contribution to the criterion means that the block internalizes more circularity than its size alone justifies; a negative contribution means the opposite. The reference term is thus not an algorithmic penalty added to the procedure: it expresses the Lantnerian principle of comparison between observed and uniform internalization.

**Proposition 11 (Bounds, decomposition, generalization).** (i) For every partition, $0 \le J_{k,s}^{\mathrm{intra}}(\Pi; r) \le J_{k,s}(B; r)$. (ii) For a given partition, $\Delta(\Pi; r) = \sum_{s=0}^{k-1} \Delta_{k,s}(\Pi; r)$; in particular $\Delta = \Delta_{2,0} + \Delta_{2,1}$. (iii) For $(k, s) = (1,0)$ and $r = 1$, the criterion is that of equation (14).

Point (i) holds because, for each length, the closed walks internal to blocks form a subset of the closed walks of the network, all of positive weight; it replaces, class by class, the Fischer inequality used for total circularity. Point (ii) follows from the linearity of the filter. The decomposition (ii) makes it possible to read the composition of any partition, including those of a plateau.

## 6.2 Structured exploration and the selection principle

The partition problem comprises two operations that should be distinguished. The first consists in exploring the space of partitions without claiming to enumerate it. The structure of the network defines here several trajectories of candidate partitions, obtained by arc removal, by merging of blocks, or by a combination of the two. The second is independent of these trajectories: all candidate partitions are compared by the same Lantnerian internalization criterion. If $\mathcal{C}_A$, $\mathcal{C}_B$ and $\mathcal{C}_H$ denote the sets of candidates visited by the three trajectories, the partition retained maximizes the criterion over their union. It is therefore the best candidate encountered in the sense of EDT, not the guaranteed solution of an exhaustive optimization over the set of possible partitions. This distinction between path of exploration and principle of selection is essential: the procedures produce the candidates; the criterion decides between them.

> **The three procedures in ordinary language.** A begins with links: remove the least consequential ones, then reconstruct the strongly connected blocks. B begins with blocks: merge those whose union produces the largest gain in the criterion, using the Schur complement to calculate it. H begins with the partition found by A and then allows its blocks to merge further. Their different routes are useful because a community can be revealed either by the survival of its individual circuit relations or by the additional feedback created when two already formed groups join.
>
> **Key point.** The algorithms propose possible communities; EDT's internalization criterion supplies their common scale of comparison. This separation makes the method extensible: new exploration procedures may be added without redefining what counts as an informative partition.

## 6.3 Procedure A: arc removal

Procedure A generalizes that of Section 3.

1. Compute the filtered arc masses $\left[\log f_{ij}\right]_{k,s}(r)$, which requires $k$ inversions of $I - r\zeta^a B$.

2. Remove the arc of minimal mass, breaking ties at random, then recompute on the reduced network, until arcs are exhausted.

3. Reintroduce the arcs in the reverse order of their removal, record the strongly connected components after each addition, and retain the first partition encountered for each cardinality.

4. Retain the partition of this trajectory that maximizes $\Delta_{k,s}$.

For $(k, s) = (1,0)$ and $r = 1$, the procedure recovers the partition of Section 4 on citations: 19 blocks and $\Delta = 0.4056$. The procedure sees the circuits of the entire network, since the mass of an arc counts all the closed walks that use it. In return, it visits only the partitions into strongly connected components of a single trajectory.

An arc-removal trajectory can be read as a film of feedback surviving progressively stronger deletions. The reverse film shows blocks appearing and joining. This reading makes it possible to trace a selected partition back to the arcs that sustain its closed interdependence.

## 6.4 Procedure B: merging by Schur complement

Section 4.7 announced an agglomerative process based on the Schur complement. For two disjoint sets $U$ and $V$, the circularity gain of their union can be written exactly.

**Proposition 12 (Merger gain).** Let $\Lambda_{U,V}(r) = J_{U \cup V}(r) - J_U(r) - J_V(r)$. Then

$$\Lambda_{U,V}(r) = -\mathrm{logdet}\left(I - T_{U,V}(r)\right) \geq 0, \qquad T_{U,V}(r) = r^2 R_V(r) B_{VU} R_U(r) B_{UV}, \tag{18}$$

where $R_U(r) = (I - rB[U])^{-1}$ and $B_{UV}$ is the block of coefficients from $U$ to $V$. The variation of the criterion at the merger is

$$\Delta(\Pi_{U \cup V}; r) - \Delta(\Pi; r) = \Lambda_{U,V}(r) - \frac{2\,|U|\,|V|}{n(n-1)} J(r). \tag{19}$$

The operator $T_{U,V}$ describes a round trip between the two blocks, with internal propagation within each. The proof factorizes the determinant of the sub-matrix on $U \cup V$ by the Schur complement (Appendix A); the gain is positive because it counts the closed walks confined to $U \cup V$ that visit both blocks. The filtered gain is obtained by applying the filter of Proposition 8 to $\Lambda_{U,V}$, which amounts to computing $J_{k,s}$ directly on the three sub-matrices.

Procedure B starts from singletons, computes the net gains of all mergers, retains the highest and starts again until the single block is reached, including when the best gain is negative; it then keeps, among the partitions it has visited, the one with the highest criterion. Each merger gain is exact, but the trajectory is greedy and does not guarantee that the global maximum of the criterion is reached.

Procedure B has a structural blind spot. The walks counted by $\Lambda_{U,V}$ are confined to $U \cup V$: an oriented cycle of length $\ell$ produces no gain as long as its $\ell$ nodes are not all gathered. Merging two consecutive nodes of an oriented pentagon yields nothing and costs the reference; the procedure prefers other mergers and does not reconstitute the cycle. Reciprocities and dense communities, each pair of which already carries circularity, are on the contrary well served.

For the odd-length filter, every first merger combines two singletons and therefore internalizes zero odd circularity. All such mergers have the same negative contribution from the uniform-pair reference, irrespective of their weights. A greedy B trajectory would consequently be determined by arbitrary ties. For this filter, the analysis uses A and H, which can preserve or start from blocks already carrying odd-length returns.

Merging provides a complementary perspective. Two blocks can form a new round trip when the flows between them are taken together; the Schur complement measures the corresponding gain exactly. A long directed cycle, however, may close only after several blocks have been merged. Arc removal is therefore especially valuable for such structures, while merging can discover aggregations that a single removal trajectory does not encounter.

Why is merging different? Two groups can exchange influence in both directions and create a new return even if neither group contains that return on its own. The Schur complement calculates this gain without requiring us to list all the walks. However, a directed cycle passing through five separate groups does not yet close when only two groups are merged: a greedy merger can overlook it. This is the structural reason for keeping algorithm A alongside B.

## 6.5 Hybrid procedure, pruning and selection rule

Procedure H applies A, then continues by merging from the partition retained by A. It inherits A’s capacity to reconstitute cycles and B’s capacity to group blocks that A’s trajectory separates; by construction, $\Delta_H \geq \Delta_A$.

Every partition retained is then pruned: a block $A_b$ whose contribution to the criterion is negative,

$$J_{k,s}(B[A_b]) < \frac{n_b(n_b - 1)}{n(n - 1)} J_{k,s},$$

is dissolved into singletons, which strictly increases $\Delta_{k,s}$. Pruning removes in particular the blocks that carry no circularity of the class, such as bipartite components under the odd filter; it thereby deals with the case of periodic components, whose arcs have zero filtered mass and produce massive ties in A’s trajectory.

> **Key point.** Three ways of exploring the network converge on one question: which partition internalizes the greatest excess of feedback? Their strength lies in revealing different candidate structures and evaluating them with a shared, easily interpreted principle.
>
> **What the maximum rule actually does.** The resulting operational rule is short: construct several plausible partitions, evaluate for each the circularity closed inside its blocks, subtract the same uniform-pair reference, and retain the highest score encountered. Pruning discards blocks that contribute negatively to this difference. Nothing in this rule guarantees that the best partition among all mathematically possible partitions has been found; its strength lies in giving a common, interpretable way to compare different exploratory paths.
>
> **Key point.** Procedures A, B and H are not three competing definitions of community. They are three paths of exploration with different blind spots. The final choice is still made by the same criterion of excess internalization.

Costs remain modest. A trajectory of A requires, at each removal, $k$ inversions of $n \times n$ matrices, brought down to $O(kn^2)$ by the Sherman–Morrison formula. Procedure B requires $O(n^2)$ initial evaluations of gains, then $O(n)$ at each merger. On the networks studied, the three procedures take a few seconds in total.

## 6.6 Validity conditions

### 6.6.1 Mass of the class

Since $\mathrm{tr}(B^t) = \sum_\ell \lambda_\ell^t \leq n\rho^t$, the circularity of a class of multiples of $k$ is bounded.

**Proposition 13 (Mass bound).** $J_{k,0} \leq -\frac{n}{k}\log(1 - \rho^k)$.

The circularity of classes of high lengths dies out like $\rho^k$. The bound guarantees that a class is negligible when $\rho$ is small, but it is loose: on citations, it is about 2.5 for $k = 3$, whereas $J_{3,0}$ is 0.085. The practical diagnostic is the ratio $J_{k,s}/J$, computed directly from the eigenvalues (Figure 4). When it is small, the filtered partition inherits from neighbouring lengths, and the method must say so instead of producing a division. A small mass motivates a check of precision and stability; it does not by itself prove the absence of structure.

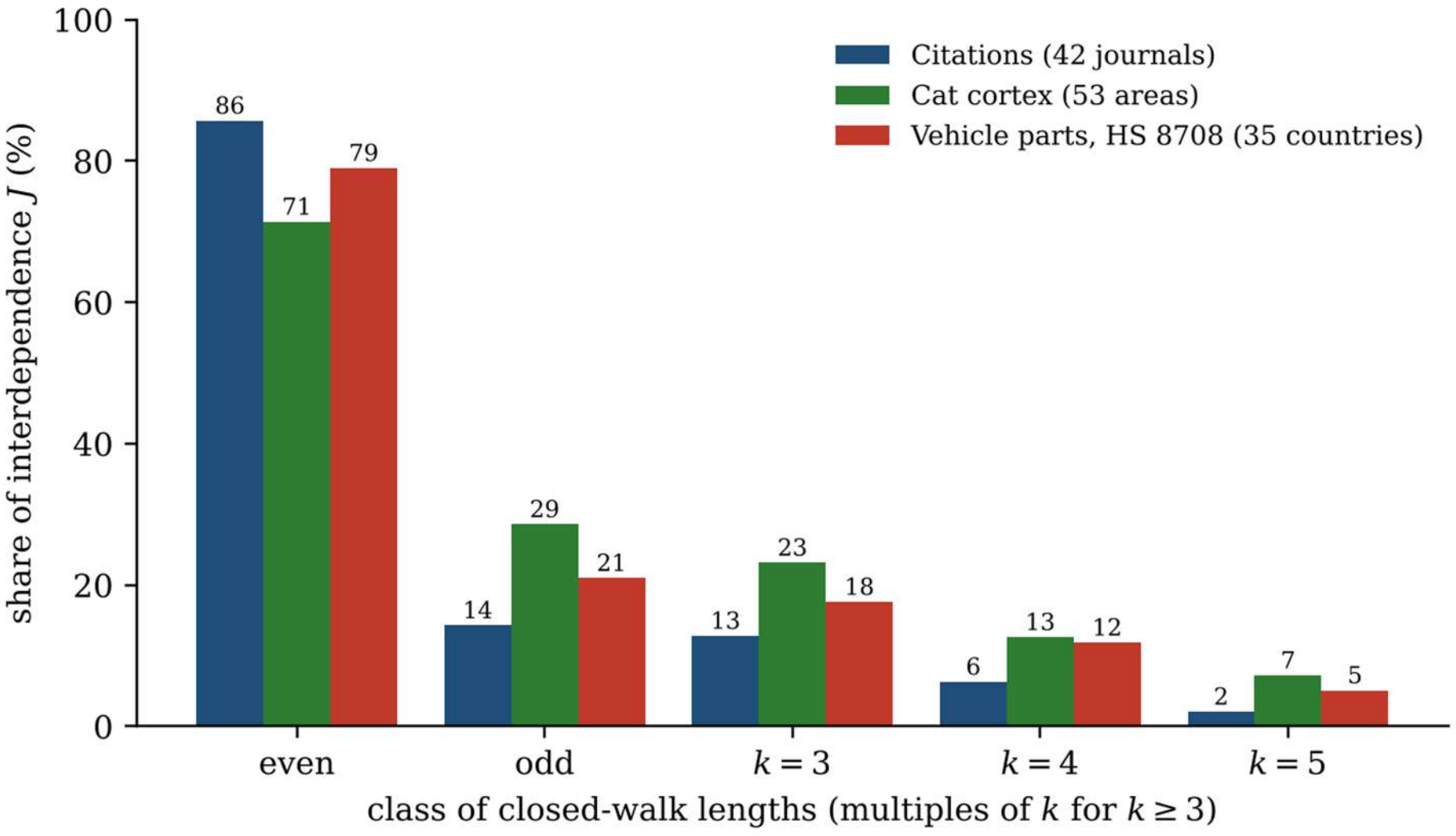

**Figure 4. Preliminary diagnostic: share of interdependence $J$ carried by each class of closed-walk lengths. Capacity normalization.**

*Note.* Classes on the horizontal axis: even lengths, odd lengths, and multiples of $k$ for $k = 3,4,5$.

### 6.6.2 Selectivity and redundancy

Proposition 9 fixes selectivity: only the odd class, and its sub-classes, exclude pure reciprocity. Two classes are, moreover, redundant when their mass is dominated by the same length. Length 3 carries 82% of odd circularity for citations, 59% for the cat cortex and 63% for vehicle parts; it carries 92%, 73% and 76% of that of multiples of 3, length 6 carrying 8%, 16% and 18% respectively. For trade in electricity, length 6 even carries 51% of the circularity of multiples of 3, against 41% for length 3: the class is dominated there by reciprocities travelled three times. Redundancy is checked by comparing the ratios $J_{k,s}/J$ of nested classes and the share of their smallest length.

### 6.6.3 Cardinality, resolution and cospectrality

A candidate partition has two aspects: which blocks it forms, and how many blocks it contains. The pair reference makes it possible to read the first aspect in relation to the second and also yields a concrete detectability condition.

> **Reading guide.** Read the partition first through the circularity internalized by its blocks and through the kinds of returns responsible for it. The number of blocks helps organize the display; stability across algorithms, length classes and reasonable reference choices shows which groupings carry the clearest structural signal.

**Proposition 14 (Detectability).** For a class of positive total mass, a pruned partition contains a block $A_b$ of $n_b \geq 2$ nodes only if

$$\frac{J_{k,s}(B[A_b])}{J_{k,s}(B)} \geq \frac{n_b(n_b - 1)}{n(n - 1)}. \tag{20}$$

The reference grows like the square of the size of the block, whereas the circularity of an oriented cycle grows only with its arcs and decreases with their weights. A long cycle of low intensity is therefore penalized by the criterion itself, independently of the procedure: Section 7 gives an example. Conversely, Section 8 shows that the procedures do not always reach the maximum of the criterion: on citations as on the cat cortex, merging clearly exceeds the original procedure. Finally, the total masses $J_{k,s}$ depend only on the spectrum of $B$: two cospectral structures have the same aggregate profiles, a question reminiscent of Kac’s (1966), but partitions, which are based on sub-matrices, distinguish them in general.

The designed graphs make the mechanisms visible because their return structures are known in advance. They show when arc removal reconstructs a long directed cycle, when merging profits from reciprocal relations, and how the common criterion chooses between these possibilities. The observed networks then illustrate the same calculations in less transparent configurations.

# 7 Designed examples of circular communities

## 7.1 Design

The constructed cases were fixed before the data were examined. The four structures comprise sixteen nodes in total; adding the common sink yields a seventeen-node network.

- R, bipartite reciprocity: four nodes linked by reciprocities two by two, according to a complete bipartite graph $K_{2,2}$; all its closed walks have even length.
- T, oriented triangle: three nodes in a cycle $T_1 \rightarrow T_2 \rightarrow T_3 \rightarrow T_1$.
- P, oriented pentagon: five nodes in a cycle.
- D, dense community: four nodes linked in both directions, which contains reciprocities, triangles and walks of all lengths.
- Z, sink: every node sends it a quarter of its internal flows, which guarantees $\rho(B) < 1$ without altering the structure of the blocks.

Noise links the blocks: each ordered pair of nodes from different blocks receives, with probability 0.3, a flow uniform on $[0, \varepsilon]$, for $\varepsilon \in \{0, 0.05, 0.1, 0.2, 0.4\}$, internal flows being equal to 1 (1/3 in the dense block). All matrices come from flows normalized by capacity. For each noise level, twenty networks are drawn, and one records, for each procedure and each class, the frequency with which each structure is recovered exactly as a block of the partition.

## 7.2 Results

Figure 5 reports the detection frequencies. Three lessons emerge.

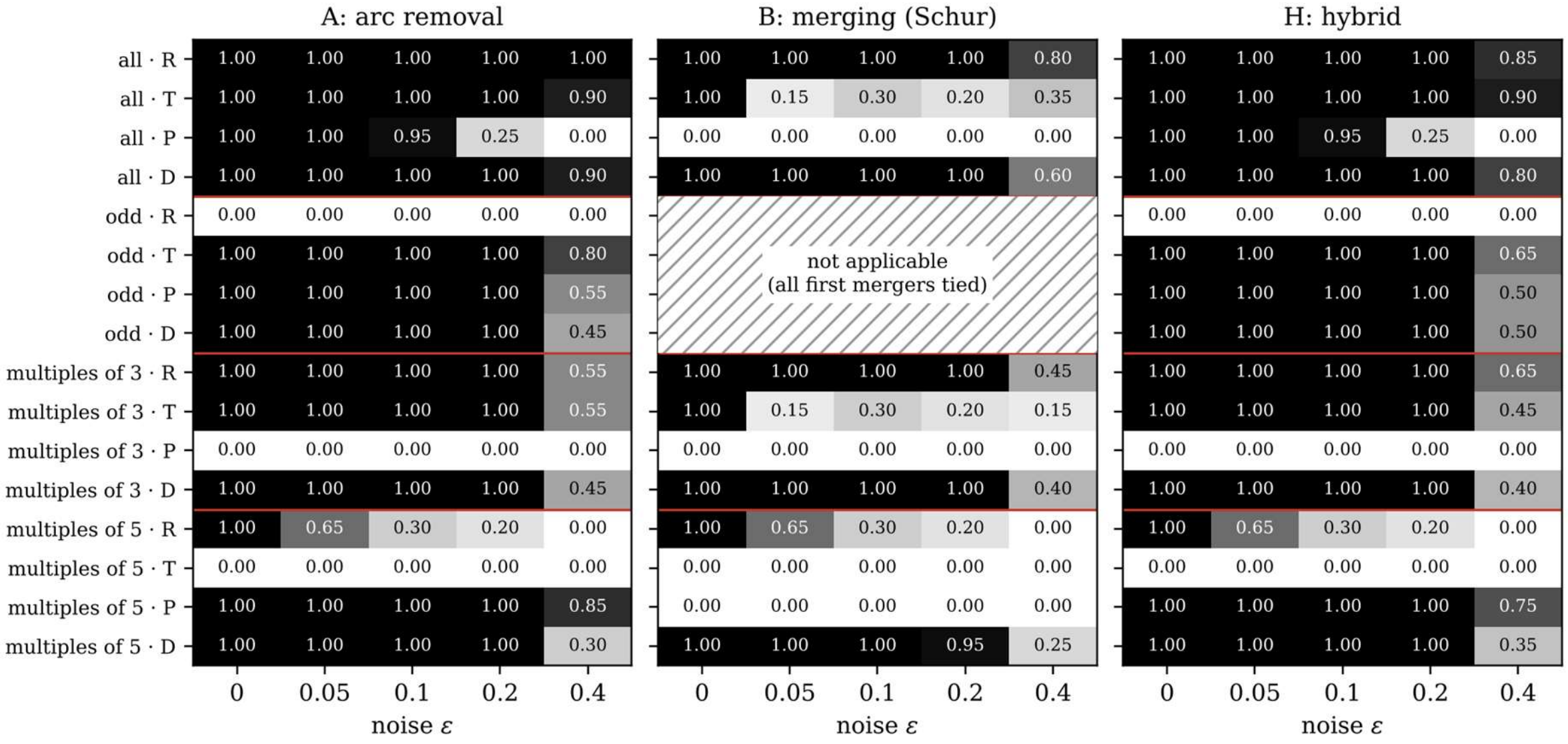

**Figure 5. Constructed cases: frequency of exact detection of each structure (R, bipartite reciprocity; T, oriented triangle; P, oriented pentagon; D, dense community) by class of lengths, procedure and noise level $\boldsymbol{\varepsilon}$. Twenty networks per cell.**

*Note.* Rows: class of lengths (all, odd, multiples of 3, multiples of 5) and structure. Columns: noise level $\varepsilon$. Hatched area: procedure B is not used in the odd class.

*The procedures have different blind spots.* Without noise and for all lengths, A and H recover the four structures. B recovers the reciprocity, the triangle and the dense community, but never the pentagon, in accordance with the blind spot described in Section 6.4. When B misses a structure, its criterion is lower than that of A: over the twenty networks of each noise level and for all lengths, $\Delta_B$ never exceeds $\Delta_A$ up to $\varepsilon = 0.2$, and the maximum rule retains A in every case. At $\varepsilon = 0.4$, B prevails in 20% of the networks; the three procedures then deteriorate, A and H remaining the most robust. Under the odd filter, B is not applicable, since all its first mergers are tied (Section 6.4).

*The detection of long cycles is also limited by the criterion.* For all lengths, the pentagon is recovered by A up to $\varepsilon = 0.1$, then in 25% of the networks at $\varepsilon = 0.2$. This is no longer a defect of procedure: noise increases total circularity, and the pentagon no longer satisfies the detectability condition of Proposition 14, so that pruning dissolves it. Under the odd filter, where the reference circularity is lower, it remains detected in all networks at $\varepsilon = 0.2$.

*Classes are selective, in accordance with Proposition 9.* Under the odd filter, the bipartite reciprocity is never detected, whereas the triangle, the pentagon and the dense community are detected systematically up to $\varepsilon = 0.2$. Under the filter of multiples of 3, the reciprocity is on the contrary detected, through its walks of length 6, and the pentagon is not; under the filter of multiples of 5, the reciprocity is detected through its walks of length 10 in the absence of noise, and still in 65% of the networks for $\varepsilon = 0.05$. A class of multiples therefore does not designate a type of circuit.

Interpretation checks distinguish three notions that are often confused. A symmetric triangle (three nodes linked in both directions) carries 27% of its circularity in odd lengths, although its spectrum is entirely real: odd lengths and complex eigenvalues are distinct notions. An isolated reciprocity carries 10% of its circularity in multiples of 3 without containing any triangle. An acyclic hierarchy has zero circularity; the three procedures retain there the partition into singletons, with $\Delta = 0$.

# 8 What the communities reveal in observed networks

The same method is now applied to four networks with contrasting meanings. Citations among economics journals demonstrate how expanding the candidate search changes the selected partition without changing the criterion. The cat cortex provides an external classification against which the meaning of the detected groups can be examined. Vehicle-parts trade shows how all-length and odd-length returns organize countries at different geographical scales. Electricity provides a final illustration in which the infrastructure sharply constrains the possible circuit structure.

The four observed networks play different pedagogical roles. The citations among economic journals let us contrast a first partitioning route with the expanded search. The cortical network shows how a change in the lengths of returns can change a grouping relative to an external classification. Vehicle-parts trade shows how an analysis of all returns and an analysis restricted to odd lengths can suggest different geographical organizations. Electricity is a useful counterexample because its geography and infrastructure strongly constrain possible links.

## 8.1 Cross-citations among economics journals

The first network is that of Section 4: 783 arcs, a single strongly connected component, a spectral radius of 0.546 and a total interdependence $J = 0.6636$.

**All lengths.** Procedure A recovers the partition of Section 4: 19 blocks, nine of them non-trivial, and $\Delta = 0.4056$. Merging (B) obtains a higher criterion, $\Delta = 0.4252$, for 13 blocks of which eleven are non-trivial; the maximum rule retains it (Table 4). The initial procedure of Section 3 therefore did not reach the best candidate now identified for its own criterion. The adjusted Rand index (Hubert and Arabie, 1985) between the two partitions is 0.51. The economic-history triad still contributes 0.2323 nats, but now represents approximately 48.1% of the 0.4831 nats internalized by the final partition, compared with 50.9% in the procedure-A partition of Section 4.3.

This comparison gives a particularly clear lesson about algorithms and criteria. A produced the intelligible nineteen-block partition of Section 4; B encounters a thirteen-block partition with a larger value of exactly the same internalization criterion. The substantive definition of what is sought has not changed. What changed is the part of the enormous space of possible partitions that was explored.

**Table 4. Citations, all lengths: non-trivial blocks retained by the maximum rule (procedure B).**

| Block | Journals |
| --- | --- |
| Generalist and economic policy | AER, BPEA, EJ, EER, JEL, JEP, JME2, JPE1, QJE |
| Theory | E, IER, JE, JET, JME1, RES1 |
| Labour economics and applied econometrics | JHR, JLE1, RES2 |
| Law and industrial organization | EI, JLE2, JLEO, RJE |
| Public and urban economics | JPE2, JUE, NTJ |
| Economic history | EHR, EEH, JEH |
| Agriculture and environment | AJAE, JEEM, LAE |
| Development | EG, JDE, WD |
| Health | HE, JHE |
| International trade | CJE2, JIE |
| Oxford journals | OBES, OEP |

Compared with the partition of Section 4, the theoretical block splits: labour economics and applied econometrics (JHR, JLE1, RES2) break away from it, as does OBES, which joins OEP. The generalist quartet widens to BPEA, EJ, EER, JEL and JEP, and two existing blocks extend to previously isolated journals: EI joins law and industrial organization, JUE public economics.

**The plateau.** Figure 6 compares the profiles of the criterion by number of blocks. The plateau of B is higher and flatter than that of A: the criterion stays above 0.42 between 10 and 18 blocks. The decomposition of Proposition 11 sheds light on that of A: between 13 and 19 blocks, the odd share of the criterion goes from 10.9% to 8.3%. The more aggregated partitions of A’s plateau internalize more odd circularity, the one with 19 blocks more reciprocity. On B’s plateau, this share stays close to 9%.

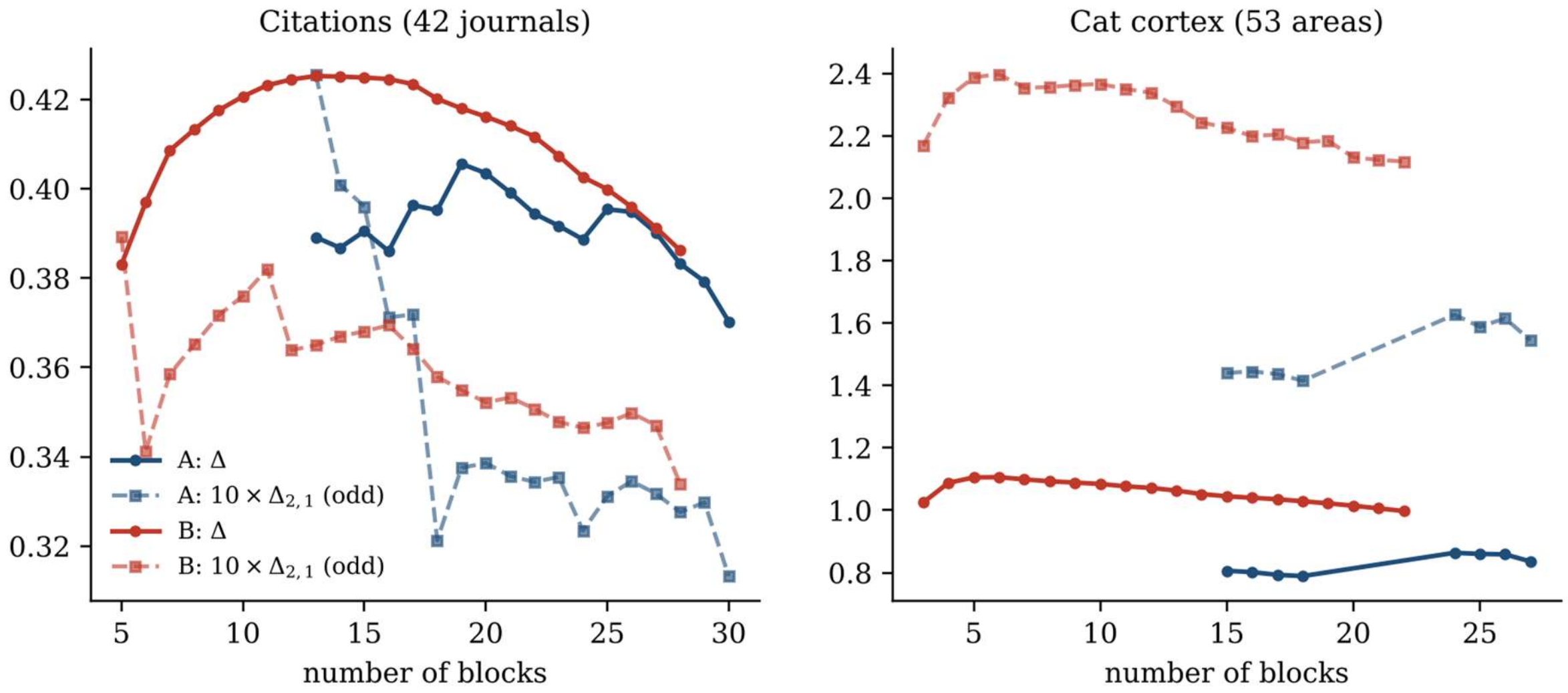

**Figure 6. Profiles of the criterion by number of blocks for procedures A (arc removal) and B (merging), and odd share of the criterion (multiplied by 10 for readability), over the partitions reaching at least 90% of the maximum.**

*Note.* Solid lines: $\Delta$; dashed lines: $10 \times \Delta_{2,1}$, the odd component of the criterion for the same partitions.

**Odd lengths.** Under the odd filter, where the candidates are those of A and H (Section 6.4), the maximum rule retains H: 15 blocks, three of them non-trivial, with $\Delta_{2,1} = 0.0449$. The first gathers 23 journals: the generalists, theory and econometrics, economic policy, labour economics (JHR, JLE1), law and industrial organization (JLE2, JLEO, RJE), public economics (JPE2) and international trade (JIE). The second is the agricultural and environmental block (AJAE, JEEM, LAE). The third is the economic-history triad, joined by JEL. The remaining blocks are not retained because their odd-length internalization is insufficient under the criterion. This does not establish that their even-length feedback consists only of reciprocal dyads. Section 4.6 observed that merging the generalist quartet with the theoretical block brought almost no net gain in internalization; the reading by lengths specifies why: their separation in the all-length partition is linked to even-length feedback, whereas odd-length closed walks contribute to integrating them.

**Horizon.** For all lengths, partitions are stable when the horizon decreases: the adjusted Rand index with the partition at $r = 1$ is 1 for $r = 0.75$ and 0.95 for $r = 0.5$. Under the odd filter, they are unchanged at $r = 0.75$ and change at $r = 0.5$ (0.77), because walks of length 3 dominate more and more.

## 8.2 The cat cortex: an external functional classification

The second network is the cortico-cortical connectivity of the cat compiled by Scannell et al. (1999), in the 53-area version distributed by Zamora-López et al. (2010): 826 directed projections, weighted by an ordinal intensity (1 weak, 2 intermediate or unknown, 3 strong). The areas fall into four known functional systems: visual (16 areas), auditory (7), somato-motor (16) and fronto-limbic (14). This division classically serves as a reference for community-detection methods (Hilgetag et al., 2000). Since the weights are ordinal and not flows, the capacity normalization is interpreted here as a relative distribution of the intensity of projections. The network has a single strongly connected component, 73% of reciprocal arcs, a spectral radius of 0.863 and $J = 2.44$.

**Table 5. Cat cortex: agreement with the four functional systems (adjusted Rand index).**

| Method | Agreement | Blocks |
| --- | --- | --- |
| Louvain, directed modularity (NetworkX, 20 seeds) | 0.60 (0.58 to 0.66) | 3 to 4 |
| Infomap (official implementation, 50 trials) | 0.84 | 4 |
| Circularity, all lengths (procedure B) | 0.77 | 6 |
| Circularity, odd lengths (procedure H) | 0.88 | 7 |
| Circularity, multiples of 3 (procedure H) | 0.88 | 7 |

Under the odd filter, the somato-motor system (16 areas) is recovered in full; the visual system loses two areas (PS and 20b, isolated); the auditory system is recovered in full and takes in area 36; the fronto-limbic system loses that area and Ig, isolated. For all lengths, agreement is lower: the visual area AES joins the somato-motor block, area 20b the fronto-limbic block, and PS and Ig form a pair. Restricting the analysis to odd-length closed walks improves the recovery of the functional systems: it is on this network that the odd filter brings the clearest gain, against an external functional classification (Table 5).

The procedures also differ: procedure A alone reaches an agreement of only 0.37 for all lengths and 0.56 for odd lengths; merging and the hybrid procedure account for most of the result, in accordance with the maximum rule. The plateau of B (Figure 6) peaks at 6 blocks and stays above 1.05 between 4 and 14 blocks, with an odd share of the criterion stable around 21%.

## 8.3 World trade in vehicle parts

The third network is heading 8708 of the Harmonized System (parts and accessories of motor vehicles) in CEPII’s BACI database for 2023 (Gaulier and Zignago, 2010). It was selected after a screening of the 1,152 four-digit headings according to the conditions of Section 6.6: high circularity ($J = 1.18$), odd share of 21%, almost total reciprocity of arcs, significant commercial weight (2% of world trade) and moderate computational cost. The 35 countries retained cover 91% of the flows of the heading; $w_{ij}$ measures the exports of country $i$ to country $j$. The spectral radius is 0.753.

**All lengths.** The maximum rule retains merging (B): 13 blocks, four of them non-trivial, which correspond to the large regional production chains of the automotive industry (Table 6).

**Table 6. Vehicle parts (HS 8708, 2023): non-trivial blocks.**

| | All lengths (B) | Odd lengths (A) |
| --- | --- | --- |
| Europe | AUT, BEL, CZE, DEU, ESP, FRA, GBR, HUN, ITA, NLD, POL, PRT, ROU, SVK, SWE, TUR | Transcontinental block: Europe (16 countries), CAN, MEX, USA, CHN, KOR, MAR |
| North America | CAN, MEX, USA | (merged) |
| Asia | CHN, IDN, JPN, THA, VNM | IDN, JPN, THA, VNM |
| Mercosur | ARG, BRA | disappears |
| Isolated | ARE, AUS, IND, KOR, MAR, MYS, RUS, Taiwan, ZAF | ARE, ARG, AUS, BRA, IND, MYS, RUS, Taiwan, ZAF |

The reading by odd lengths brings a substantive result. The European and North American regional blocks merge with China, Korea and Morocco into a transcontinental block: their distinction in the all-length partition is supported by even-length feedback, including bilateral reciprocity, whereas odd-length closed walks cross regions, passing notably through China, Korea and Mexico. The Japan–South-East Asia block remains distinct, and the Argentina–Brazil pair disappears, since it rests only on reciprocity. Multiples of 3 give a third reading, which separates a Euro-Mediterranean block from an Americas–Asia block extended to India, but length 6 carries 18% of circularity there, and this partition is less robust (Section 8.7).

## 8.4 Trade in electricity: a limiting case

Heading 2716 (electrical energy) is the most circular of the 1,152 headings screened ($J = 3.70$; 53 countries, 233 arcs, ten strongly connected components). Its partition recovers the large interconnected electricity systems: continental Western Europe; South-East Europe and Turkey; the Nordic system (Denmark, Norway, Sweden); the Baltic countries, Finland and Poland; North America; as well as specific links (Italy–Montenegro, Laos–Thailand, Mozambique–South Africa). Under the odd filter, Latvia, Lithuania and Russia form a block, which evokes the synchronous system to which the Baltic countries still belonged in 2023.

The electricity network makes two features of the analysis particularly clear. First, the class of multiples of 3 is dominated there by length 6 (51% against 41% for length 3): North America and the Mozambique–South Africa pair, absent from the odd blocks, reappear under this filter through their reciprocities alone. Second, significance is weak ($z = 2.2$ for all lengths, not significant for odd lengths). The null model preserves the support of the network, that is, the topology of interconnections; yet in a physically constrained network it is this topology that makes the communities, and the arrangement of weights adds little to it. The test measures what weights add to topology, not topology itself.

## 8.5 Significance: the null model with preserved margins and support

The test takes up the null model of Section 4.5: a checkerboard rewiring that preserves exactly row and column sums, hence capacities, and the support of the digraph. Each replication comprises 150,000 attempted moves; the residual correlation between resampled and original weights is on average 0.56 for citations, 0.16 for the cat cortex and 0.57 for vehicle parts. On each rewired network, the three procedures, pruning and the maximum rule are rerun in full (Table 7 and Figure 7).

**Table 7. Checkerboard null model: criterion of the partition retained by the maximum rule (100 replications).**

| Network | Class | Proc. | $\Delta$ obs. | $\Delta$ null: mean (s.d.) | Null max | $z$ | $p$ |
| --- | --- | --- | --- | --- | --- | --- | --- |
| Citations | all | B | 0.4252 | 0.1670 (0.0248) | 0.2392 | 10.4 | 0.01 |
| Citations | odd | H | 0.0449 | 0.0243 (0.0036) | 0.0361 | 5.7 | 0.01 |
| Citations | multiples of 3 | B | 0.0433 | 0.0251 (0.0027) | 0.0360 | 6.7 | 0.01 |
| Cat cortex | all | B | 1.1061 | 0.8630 (0.0440) | 0.9745 | 5.5 | 0.01 |
| Cat cortex | odd | H | 0.2367 | 0.1675 (0.0159) | 0.2079 | 4.4 | 0.01 |
| Cat cortex | multiples of 3 | H | 0.2118 | 0.1598 (0.0108) | 0.1892 | 4.8 | 0.01 |
| Vehicle parts | all | B | 0.7208 | 0.3061 (0.0199) | 0.3628 | 20.9 | 0.01 |
| Vehicle parts | odd | A | 0.1161 | 0.0786 (0.0061) | 0.0965 | 6.2 | 0.01 |
| Vehicle parts | multiples of 3 | B | 0.1084 | 0.0673 (0.0053) | 0.0841 | 7.8 | 0.01 |
| Electricity | all | B | 3.1117 | 2.7720 (0.1573) | 3.1312 | 2.2 | 0.03 |
| Electricity | odd | H | 0.1635 | 0.1420 (0.0242) | 0.2107 | 0.9 | 0.22 |

*Note.* $p$ is the empirical $p$-value, with a minimum of $1/101 \approx 0.01$. Results by procedure are available on request. For citations, procedure A alone replicates the result of Section 4.5 ($z = 9.8$ against 9.4).

The partitions of the three applications are significant, with very variable intensity: strong for vehicle parts and citations, weaker for the cat cortex. In the latter case, rewiring with preserved margins retains a good part of the modular structure, which is carried by the degrees of the areas. The cardinality of partitions is not significant in general.

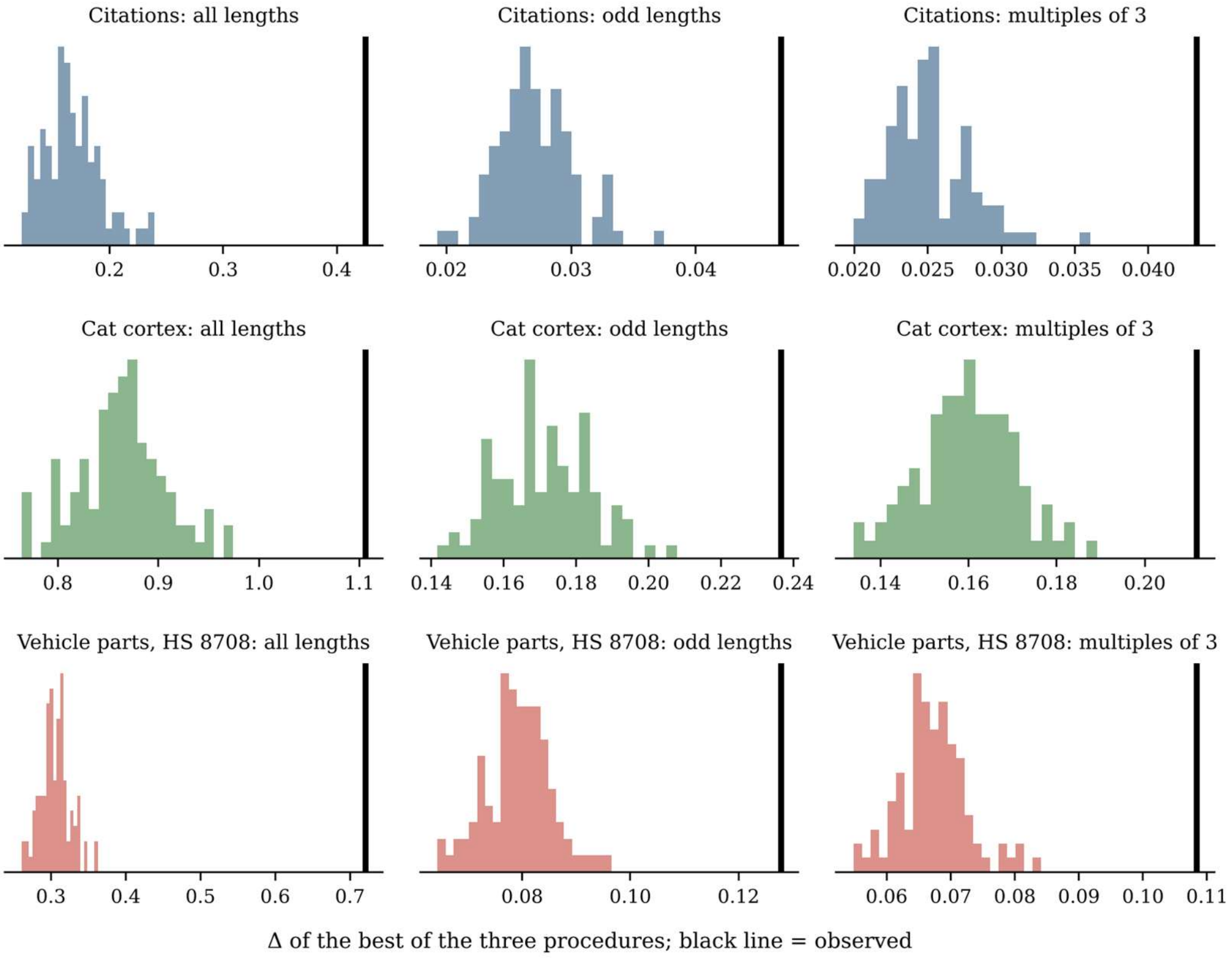

**Figure 7. Null distributions of the criterion of the partition retained by the maximum rule, for the three applications and the three classes. The black line marks the observed value.**

## 8.6 A first look at direction: bilateral imbalances

> **Reading guide.** Until now, the length filters have distinguished kinds of closed returns without deciding whether one direction of travel dominates the other. A first diagnostic examines the

> direction of bilateral imbalances and the way their signs combine around triangles. This prepares the analysis of orientation in Section 10, where direction will be measured on an exact allocation of circularity itself.

The checkerboard model preserves margins but modifies reciprocity. To isolate the role of the orientation of imbalances, a second test randomly permutes the direction of the flows of each pair of nodes. Under the capacity normalization, this permutation modifies the margins; we therefore use the sum margin $m_i^+ = s_i^{\text{out}} + s_i^{\text{in}}$, which is invariant under permutation (Lebert, 2026b). The permutation then preserves exactly the symmetric part $S$, the asymmetry budget $\| K \|_F^2$, $\text{tr}(\hat{B}^2)$ and the positivity of coefficients (Table 8).

**Table 8. Orientation placebo (sum margin, 500 draws) and orientation of triangles.**

| Quantity | Citations | Cat cortex | Vehicle parts |
| --- | --- | --- | --- |
| $J_{2,0}$ observed / placebo | 0.239 / 0.250 | 0.439 / 0.441 | 0.301 / 0.306 |
| $J_{3,0}$ observed / placebo | 0.024 / 0.051 | 0.076 / 0.083 | 0.036 / 0.049 |
| Ratio observed / placebo for $J_{3,0}$ | 0.47 | 0.92 | 0.72 |
| Cyclic share of the weight of triangles (25% under random orientation) | 0.26% | 10.2% | 2.0% |
| Share of the budget carried by the Hodge gradient (ratio to the dimensional share) | 57% (7.2) | 34% (3.4) | 27% (4.7) |

*Note.* For the three networks and the two quantities $J$, no draw is below the observed value ($p = 1/501$).

At identical reciprocity and asymmetry budget, the observed orientation reduces the circularity of multiples of 3 in the three networks, by 53% for citations, 28% for vehicle parts and 8% for the cat cortex (Figure 8). The interpretation can be checked directly: for each triangle of the support, the orientation of the three bilateral imbalances is classified as cyclic or transitive, and the triangle is weighted by the product of absolute values. The cyclic share is far below the 25% expected under random orientation: imbalances are almost perfectly transitive for citations and trade, and clearly transitive for the cortex. The order of magnitude of the reduction follows that of transitivity.

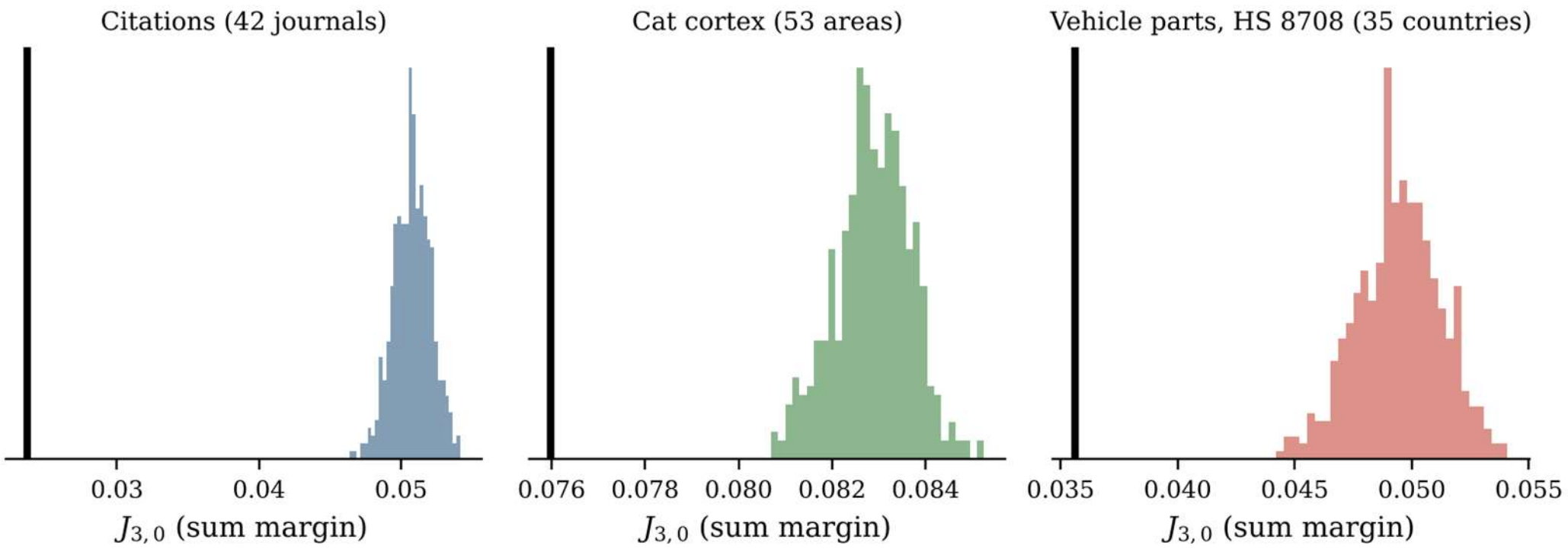

**Figure 8. Orientation placebo: circularity of multiples of 3 under random permutation of the direction of the flows of each pair. The black line marks the observed value.**

As a complementary check, the Helmholtz–Hodge decomposition (Jiang et al., 2011) confirms that circulation in Hodge’s sense and the oriented circularity measured here are not the same thing. On these networks, the rotational residual may be carried by deviations from additivity within triangles whose imbalances remain transitively oriented. This result sheds light on the low spectral yield of circulation noted by Lebert (2026b), without entering the construction of partitions.

## 8.7 Stability and alternative normalization

Procedure B is deterministic in the absence of ties, which is why it is set aside in the odd class, where its first mergers are all tied. For procedure A, the random resolution of ties introduces no variability: over 10 to 20 seeds depending on the network, the adjusted Rand index between partitions is 1 for all classes. Robustness to normalization and to the horizon is more contrasted (Table 9).

**Table 9. Robustness of the partitions retained (adjusted Rand index with the reference partition).**

| Network | Class | Sum margin | Horizon $r = 0.75$ | Horizon $r = 0.5$ |
| --- | --- | ---: | ---: | ---: |
| Citations | all | 1.00 | 1.00 | 0.95 |
| Citations | odd | 1.00 | 1.00 | 0.77 |
| Cat cortex | all | 0.83 | 0.86 | 0.75 |
| Cat cortex | odd | 1.00 | 0.98 | 0.96 |
| Vehicle parts | all | 0.57 | 0.66 | 0.64 |
| Vehicle parts | odd | 0.99 | 1.00 | 1.00 |
| Vehicle parts | multiples of 3 | 0.57 | 0.58 | 0.60 |

The robustness results add another structural reading. For the cat cortex and vehicle parts, the odd-length partition changes less under alternative normalization than the all-length partition. In vehicle-parts trade, the all-length and multiples-of-three partitions are more sensitive to normalization and horizon. A stable grouping thus points to a form of return that persists across these readings, while a changing grouping identifies the component of circularity on which the detected organization depends. The symmetrically normalized matrix gives the same result by diagonal similarity and provides an algebraic identity check.

## 8.8 What the internalization and length readings add

The empirical examples now give two complementary readings of community. The all-length criterion locates the blocks that keep feedback inside. The length filters reveal which forms of return account for this organization: in citations, the balance between reciprocal and odd-length feedback helps interpret nearby partitions; in the cortex, odd-length returns connect more closely to the functional systems; in vehicle-parts trade, they trace a transcontinental set beyond the bilateral regional blocs. The same partition need not organize every class of return in the same way, and that difference is itself structurally informative.

A further question follows naturally. The criterion tells us how much circularity is internal to a block, but two blocks with the same total may distribute that circulation very differently: one across many relations, another through a small set of arcs. Likewise, a closed return may be almost balanced between directions or carry a preferred orientation. Sections 9–11 extend the analysis from the boundaries of communities to the organization of circulation within them. The new objects remain exact constructions from the same log-determinant.

# 9 From communities to relations: allocating circularity

> **Reading guide.** The preceding sections located communities by the feedback they internalize. We now look inside the circulation that supports those blocks. Which arcs actually carry it, and how much of the total should each receive? An exact allocation answers this question and prepares two further readings: the direction in which feedback travels (Section 10) and the functions that nodes perform within it (Section 11).

A partition makes circular interdependence visible at the level of groups, yet a block is not a black box. Its return may pass repeatedly through a few key relations, or it may be spread among many actors.

The removal centrality of Section 3 already identifies the arcs that a return requires: it measures what disappears if a relation is suppressed. To describe the organization of the existing feedback, we now distribute total circularity among all its participating arcs. The distinction matters because one loop can disappear when any one of several arcs is deleted, whereas the observed amount of circulation can only be allocated once. The resulting matrix gives a detailed picture of the relations sustaining the communities.

We keep the same global object as before, the circularity $J(z) = -\log D(z) = \sum_{t \geq 1} \frac{z^t}{t} \mathrm{tr}(B^t)$ of Proposition 3, with $B = \mathrm{diag}(m)^{-1}W$ and $\rho(B) < 1$, so that the resolvent $R(z) = (I - zB)^{-1}$ exists for $0 \leq z \leq 1$ and $D(z)$ is strictly positive. Section 5 decomposed $J$ by the length of walks in order to build filters and partitions. We now seek to share it locally among arcs. The same allocation will make it possible to compare directions of return and forms of participation.

> **From deletion to distribution.** The logic is especially simple for the loop A → B → C → A. Each of its arcs is indispensable: removing any one destroys the entire loop. Yet the loop itself is one collective return, and its total circularity is shared by three steps. The construction below turns that equal-sharing intuition into an exact rule for arbitrary weighted directed networks.

## 9.1 From marginal sensitivity to allocation

Jacobi’s formula gives $\partial J(z) / \partial b_{ij} = z R_{ji}(z)$. Multiplying by the weight of the arc yields a logarithmic-weight sensitivity:

$$\Gamma_{ij}(z) = \frac{\partial J(z)}{\partial \log b_{ij}} = z \, b_{ij} \, R_{ji}(z) = \sum_{t \geq 1} z^t \, b_{ij} (B^{t-1})_{ji}. \tag{21}$$

**Proposition 15 (Marginal circulatory sensitivity).** For $B \geq 0$ and $\rho(B) < 1$, $\Gamma(z)$ is non-negative and balanced at every node, $\sum_j \Gamma_{ij}(z) = \sum_j \Gamma_{ji}(z)$, and its sum is $\sum_{ij} \Gamma_{ij}(z) = zJ'(z)$.

Each term of the expansion counts the closed walks that use the arc $i \to j$, with a multiplicity equal to the number of its occurrences. $\Gamma$ already forms a balanced circulation, but it does not decompose $J$: its sum is the logarithmic derivative of circularity with respect to the horizon, in which a walk of length $t$ receives a weight $t$ times greater than in $J$. To allocate circularity itself, a second step is necessary. Define

$$C_{ij}(z) = \int_0^z \frac{\Gamma_{ij}(u)}{u} \, du = \sum_{t \geq 1} \frac{z^t}{t} \, b_{ij} (B^{t-1})_{ji}. \tag{22}$$

Integration restores exactly the weights $1/t$ of the log-determinant.

**Proposition 16 (Complete and balanced allocation).** For $B \geq 0$ and $\rho(B) < 1$: (i) $C_{ij}(z) \geq 0$; (ii) $\sum_{ij} C_{ij}(z) = J(z)$; (iii) for every node $i$, $\sum_j C_{ij}(z) = \sum_j C_{ji}(z)$; (iv) $C_{ij}(z) = \sum_t \frac{z^t}{t} \nu_{ij}(t)$, where $\nu_{ij}(t) = b_{ij}(B^{t-1})_{ji}$ is the weight of the rooted closed walks of length $t$ whose first step is the arc $i \to j$.

Property (iv) gives $C$ a direct interpretation. The rootings of one closed walk are its circular permutations: each of its $t$ steps becomes the first in turn. The weight of the walk is therefore shared in $J$ equally among its steps; an arc travelled twice receives two shares. Thus $C$ is not a mere score attributed to arcs. It is an additive decomposition of $J$ into a balanced flow: every unit of circularity attributed to a node enters it as much as it leaves it. Balance follows from the closure of walks; it is not imposed from outside.

> **Running example** (an exact distribution). Each of the three circuit arcs A → B, B → C and C → A carries one third of ln(2), approximately 0.231. The open branch A → D receives zero, because none of its flow returns. The three allocations sum to ln(2), precisely the circularity of the entire network. By contrast, deleting any one circuit arc causes a loss of ln(2): removal measures how essential an arc is to closure; allocation measures its share of the circulation actually present.
>
> **Key point.** The community is now described by more than its boundary and total internalized circularity. Each arc receives a non-negative share of feedback, the shares add up to the total, and they form a balanced circulation at every node. This is the relational structure to which the analysis of orientation and roles will be applied.

## 9.2 Why the allocation is Aumann–Shapley

The radial passage from $\Gamma$ to $C$ has a precise allocation-theoretic interpretation.

**Proposition 17 (Aumann–Shapley).** $C(z)$ is the Aumann–Shapley allocation of the function $B \mapsto J(z; B)$ among the weights of arcs:

$$C_{ij}(z) = b_{ij} \int_0^1 \frac{\partial J(z;\cdot)}{\partial b_{ij}} (uB)\, du. \tag{23}$$

The proof rests on the identity $J(z; B) = J(1; zB)$: varying the horizon $z$ amounts to contracting all weights uniformly. The radial integral that defines $C$ is therefore exactly the rule of Aumann and Shapley (1974). It starts from the empty network, increases weights proportionally up to $B$ and accumulates marginal contributions along this path. The same construction is known in machine learning under the name of integrated gradients (Sundararajan, Taly and Yan, 2017). This correspondence attaches $C$ to an allocation rule whose axiomatic properties are established (Billera and Heath, 1982; Mirman and Tauman, 1982). The correspondence gives an interpretable foundation for the allocation and relates it to a well-developed theory of cost sharing; extensions of the axiomatic characterization to the particular function $J$ can be explored in further work.

> **Reading guide.** Radial integration has a familiar interpretation: imagine building the network from zero by increasing all its flows proportionally. At every stage, record the marginal contribution of each arc to circularity; adding these contributions along the way gives that arc's final allocation. The construction is the Aumann–Shapley rule applied to Lantnerian circularity.

$\Gamma$ remains useful as a marginal sensitivity and as a check. On economics journals and vehicle parts, the role similarities computed on $\Gamma$ and on $C$ are correlated at 0.995 and 0.991. $C$ is the main object, because it alone decomposes exactly $J$ and its components by length.

## 9.3 An allocation shared by the Ghosh and Leontief readings

**Proposition 18 (Invariance under diagonal similarity).** (i) For every diagonal matrix $E$ with strictly positive diagonal, $C(E^{-1}BE) = C(B)$. (ii) All normalizations of the form $E_1^{-1}WE_2^{-1}$, with $E_1E_2 = \mathrm{diag}(m)$, give the same allocation; this is the case of the row normalization $\mathrm{diag}(m)^{-1}W$ (Ghosh reading), the column normalization $W\mathrm{diag}(m)^{-1}$ (Leontief reading) and the symmetric normalization $\mathrm{diag}(m)^{-1/2}W\mathrm{diag}(m)^{-1/2}$. (iii) $C(B^\top) = C(B)^\top$ and, capacities being invariant under transposition, $C(W^\top) = C(W)^\top$.

Property (ii) has an immediate practical consequence: the allocation does not depend on the direction chosen for normalizing, but only on capacities. The three normalizations give numerically the same allocation. Property (iii) extends the duality of Proposition 2: reversing the network transposes $C$. Its antisymmetric part will therefore change sign, which gives a precise meaning to the duality between dominance in one reading and dependence in the other.

## 9.4 Connecting the allocation to partitions and removals

EDT reasons by removal. Section 3 measures the circulation mass of an arc by the factor $f_{ij}$ by which its removal multiplies the determinant, and the Lantner centrality of a node is $L_i = R_{ii}$. By Proposition 4, both are sums over the rooted closed walks that use the arc $(i,j)$, respectively that visit $i$, with weights $\mu_{ij}(t)$ and $\mu_i(t)$.

**Proposition 19 (Allocation and removals).** Let $c_i(z) = \sum_j C_{ij}(z)$ be the *participation* of node $i$. For every arc and every node, $C_{ij}(z) \leq \log f_{ij}(z)$ and $c_i(z) \leq \log R_{ii}(z)$, the inequalities being strict as soon as the left-hand side is positive. Summing, $\sum_{ij} C_{ij} = \sum_i c_i = J$, whereas $\sum_{ij} \log f_{ij} \geq 2J$ and $\sum_i \log R_{ii} \geq 2J$.

Removal measures and allocation answer two different questions. A removal measure attributes to an arc all the closed walks that would disappear with it; the same walk is therefore counted several times when it uses several arcs. Allocation attributes to each arc only the share corresponding to its passages. $C$ and $c$ are thus the additive versions of the arc mass and of the node centrality defined earlier. Since every closed walk without self-loop involves at least two arcs and two nodes, removal measures necessarily count circularity more than once. In the four networks of Section 12, the sum of arc masses represents 2.2 to 2.9 times $J$, and that of centralities 2.2 to 2.7 times this quantity. Removal measures a counterfactual loss; allocation shares out the circulation actually present.

The same logic links the allocation to the internalization criterion. For every partition $\Pi = \{A_b\}$, the internalized circularity $J^{\text{intra}}(\Pi) = \sum_b J(B[A_b])$ counts only the walks confined within a block. All their shares go to intra-block arcs, to which the walks that cross several blocks moreover bring part of theirs. It follows that

$$J^{\text{intra}}(\Pi) \leq \sum_b \sum_{i,j \in A_b} C_{ij}\,. \tag{24}$$

The inequality has an immediate interpretation. The circularity internalized by a block counts only returns that stay inside it from beginning to end. The allocation on its intra-block arcs may also contain shares of returns that cross other blocks before coming back. Adding the intra-block allocations therefore gives an upper bound on what the partition has fully internalized. Allocation and partitioning describe the same feedback at two resolutions: one identifies fully internal returns, the other records the arcs through which returns pass.

> **Reading a block from within.** In the four-node example, the partition {A, B, C} | {D} contains the entire return, so its internalized circularity equals the allocation summed over the arcs A → B, B → C and C → A. In a larger network with loops that move across several blocks, this equality need not hold: a loop can contribute to an arc within a block while remaining a cross-block return. This is exactly the information gained by reading the partition together with its allocation.

## 9.5 The same allocation, separated by return length

The length decomposition introduced in Section 5 also applies to the allocation. Each return is first assigned to its length and then shared among the arcs it traverses:

$$C(z) = \sum_{t \geq 2} C^{(t)}(z), \qquad C_{ij}^{(t)}(z) = \frac{z^t}{t} b_{ij}(B^{t-1})_{ji}, \tag{25}$$

and each layer $C^{(t)}$ is itself balanced. The filters of Section 5 therefore apply to $C$. In particular,

$$C^{\text{odd}}(z) = \sum_{t \text{ odd}} C^{(t)}(z) = \frac{C(z) - C(-z)}{2} \tag{26}$$

The odd-length allocation consequently identifies the relations carrying those collective returns that cannot be composed entirely of alternating back-and-forth steps. As with the earlier filter, this also excludes other even-length returns. For each node, the corresponding length profile describes whether its circular participation is mainly bilateral or involves longer circuits. We can thus describe the composition of a community from the perspective of the arcs and nodes that sustain it.

$$c_i(z) = \sum_{t} c_i^{(t)}(z), \qquad c_i^{(t)}(z) = \frac{z^t}{t}(B^t)_{ii}, \tag{27}$$

and, when $c_i > 0$, the length profile $\alpha_i^{(t)} = c_i^{(t)}/c_i$ is a distribution that describes what lengths the participation of the node is made of. By Proposition 16 (iv), $c_i^{(t)}$ shares the weight of each closed walk equally among its passages through $i$.

Computation raises no difficulty. With $G(z) = \sum_{t \geq 1} \frac{z^t}{t} B^{t-1} = \int_0^z R(u)\, du$, one has $C_{ij} = b_{ij}G_{ji}$. The series converges geometrically at rate $z\rho(B)$; when $B$ is invertible and diagonalizable, $G(z) = -B^{-1}\log(I - zB)$.

> **From allocated relations to oriented returns.** The end product of Section 9 can be read directly on a network diagram. Block boundaries indicate where feedback is internalized; the width of the allocated arcs indicates how that feedback is carried. The next step adds an arrow of a different meaning: a net circulation remaining after opposite directions of travel have been compared. It is obtained from the allocation, not by simply subtracting the original bilateral flows.

# 10 From allocated circulation to the direction of feedback

The determinant of a network is unchanged when every arc is reversed. This is appropriate for measuring how much circular feedback exists, but it leaves open the direction in which that feedback is organized. Allocation supplies the missing relational information. Once circularity has been shared among directed arcs, we can compare the amount allocated in each direction and isolate the component that carries a genuine net current. We thereby pass from locating communities to describing the orientation of their internal returns.

## 10.1 A balanced current within the circulation

For each pair of nodes, the allocation distinguishes feedback travelling in one direction from feedback travelling in the other. Its symmetric component describes their common part; its antisymmetric component describes the remaining directional difference. We write this decomposition as

$$\Sigma = \frac{C + C^\top}{2}, \qquad \Omega = \frac{C - C^\top}{2}, \tag{28}$$

so that $C_{ij} = \Sigma_{ij} + \Omega_{ij}$ and $C_{ji} = \Sigma_{ij} - \Omega_{ij}$. The non-negativity of $C$ implies $|\Omega_{ij}| \leq \Sigma_{ij}$. The matrix $\Sigma$ describes the non-oriented component of the allocation; it is not the same thing as the mass of the

reciprocal arcs of the raw network. The matrix $\Omega$ measures, on the contrary, the excess of circulation allocated in the direction $i \to j$ over the opposite direction. By convention, $\Omega_{ij} > 0$ means that circulation passes in excess from $i$ to $j$.

Write the symmetrically normalized form $\hat{B} = \mathrm{diag}(m)^{-1/2} W \mathrm{diag}(m)^{-1/2} = S + K$, with $S$ symmetric and $K$ antisymmetric, as in Section 5.4.

**Proposition 20 (Divergence-free current, odd in the asymmetry).** (i) $\Omega \mathbf{1} = 0$: no node is a net source or sink of the oriented current. (ii) $\Sigma(W^\top) = \Sigma(W)$ and $\Omega(W^\top) = -\Omega(W)$. (iii) For fixed $S$, $\Sigma$ is an even function and $\Omega$ an odd function of $K$.

The vocabulary must be precise. In vector analysis, a conservative field is a gradient; a divergence-free current belongs, on the contrary, to the component orthogonal to it. In the Hodge decomposition, $\Omega$ therefore belongs to the cyclic part and not to the gradient part. We shall simply speak of a divergence-free current, or solenoidal current.

Property (iii) makes the link with Section 5.4, which showed that $J$ and each of its components by length are even functions of the asymmetry $K$: they remain unchanged when the direction of all arcs is reversed. The object $\Omega$ completes precisely this reading. It is odd in $K$ and changes sign with the direction of the network, whereas total circularity and its symmetric component remain invariant. It therefore isolates the oriented part that the scalar measure of circularity cannot distinguish.

> **How to interpret the current.** This property connects direction to the preceding theory without introducing a separate object of measurement. The same closed walks that enter the determinant also enter the allocation; reversing the whole network leaves their total mass unchanged but reverses the sign of the current. Every node remains balanced, since a return must leave each intermediate node as often as it enters it. The orientation of a circular community is therefore a collective property of the feedback structure.

## 10.2 Why orientation is a multilateral property

**Proposition 21 (First orders).** $\Omega^{(2)} = 0$ and

$$\Omega_{ij}^{(3)} = \frac{z^3}{6} \sum_k \left( b_{ij} b_{jk} b_{ki} - b_{ji} b_{ik} b_{kj} \right). \tag{29}$$

A bilateral reciprocity, even one that is very asymmetric in weights, creates no orientation at length two: the outward and return steps belong to the same closed walk and receive equal shares. The first non-zero term can appear with triangles, by comparing the product of weights in one direction of travel with that of the opposite direction. Orientation thus first emerges as a multilateral property, distinct from the bilateral asymmetry $b_{ij} - b_{ji}$. Higher lengths then complete this reading. An odd circulation may moreover remain non-oriented: in a symmetric triangle, walks of length three exist, but their two directions offset each other.

> **Running example** (the direction of a return). The allocation of $\ln(2) / 3$ on A → B, B → C and C → A creates a net current around the triangle. Each node receives as much circularity as it passes on, but the return still has a definite direction of travel. Replace the triangle by a reciprocal pair: both directions receive the same allocation, even if their original flow weights differ, and the net current is zero. The current therefore measures the direction of closed circulation, rather than the imbalance in an isolated bilateral exchange.

> **Key point.** The first possible orientation arises in loops involving at least three steps. A reciprocal dyad can generate circularity, but it cannot by itself generate an oriented current. The distinction separates the intensity of feedback from the direction in which it circulates.

## 10.3 Reversible returns and the product of cycle ratios

The triangle suggests a more general principle. Two directions of a closed tour can carry the same product of weights even when individual bilateral relations are unequal. In that case their directional contributions compensate. Kolmogorov's reversibility criterion expresses precisely this balance at the scale of all cycles of a reciprocal support.

**Proposition 22 (Reversibility).** (i) Suppose the support of $W$ is symmetric ($w_{ij} > 0 \Leftrightarrow w_{ji} > 0$). If, for every cycle $i_1 \to i_2 \to \cdots \to i_k \to i_1$ of the support,

$$w_{i_1 i_2}\, w_{i_2 i_3} \cdots w_{i_k i_1} = w_{i_2 i_1}\, w_{i_3 i_2} \cdots w_{i_1 i_k}, \tag{30}$$

then $\Omega(z) = 0$ for every $z$ and for every normalization of the form $E_1^{-1} W E_2^{-1}$. (ii) On the nodes of positive participation, $P = \mathrm{diag}(c)^{-1} C$ is a transition matrix of which $c/J$ is a stationary distribution, and $\Omega = 0$ if and only if the associated Markov chain is reversible.

Condition (i) is Kolmogorov’s (1936) criterion, which characterizes the reversibility of a Markov chain (Kelly, 1979). Applied to $B$, it is equivalent to the existence of a diagonal similarity that symmetrizes $B$. Several consequences are immediate. A network of symmetric flows has no orientation, even if capacities differ. Nor does a reciprocal network whose undirected support contains no cycle. Above all, the condition bears on the flows themselves: capacities cancel out in the ratios

$$\frac{b_{ij}}{b_{ji}} = \frac{w_{ij}}{w_{ji}} \cdot \frac{m_j}{m_i}$$

along a cycle. The vanishing of $\Omega$ therefore does not depend on the normalization. The sufficient condition is expressed at the level of raw flows; the separate question of a converse implication from $\Omega = 0$ to the same cycle ratios $W$ can be studied further. Part (ii) gives an exact equivalence at the level of the allocation: $\Omega$ equals total circularity times $1/2$ times the stationary probability current of the chain defined by $C$.

> **Key point.** A circular network can be strongly interdependent and nevertheless have no net orientation. Reversibility asks whether the products of ratios along each cycle compensate. It is a property of complete returns, not an equality required separately for every pair of nodes.

Kolmogorov’s criterion also specifies the difference with the reading by signs used in Section 8.6. That reading classified a triangle as transitive or cyclic from the signs of its imbalances $w_{ij} - w_{ji}$. A triangle may nevertheless be transitive in this sense and violate reversibility. If node 1 dominates 2 and 3, and if 2 dominates 3, the ratios $w_{12}/w_{21} = w_{23}/w_{32} = w_{13}/w_{31} = 10$ still produce, along the cycle $1 \to 2 \to 3 \to 1$, a product $10 \times 10 \times 1/10 = 10 \neq 1$. Orientation then appears in spite of the transitivity of signs. The logarithm of the cycle ratio,

$$\kappa = \log \frac{w_{12}\, w_{23}\, w_{31}}{w_{21}\, w_{32}\, w_{13}},$$

measures the multiplicative imbalance between the two directions of a closed tour; its value is independent of the capacities. The North American vehicle-parts circuit examined in Section 12.4 provides a concrete example: a cycle can have a preferred direction even when the signs of its bilateral imbalances are transitively ordered.

## 10.4 Reading oriented cycles and their spectral modes

> **Reading guide.** The oriented current is already informative as a set of directed arcs. For more complex networks, its spectral representation organizes that current into a small number of modes, each associated with a plane of circulation and positions of nodes within it. The formulas below make it possible to identify which actors carry the main oriented returns. A complementary decomposition into weighted directed cycles often gives the most immediate economic interpretation.

A real antisymmetric matrix has a purely imaginary spectrum. If $\operatorname{rank}(\Omega) = 2r$, its non-zero eigenvalues are $\pm i\sigma_1, \ldots, \pm i\sigma_r$, with $\sigma_h > 0$, and there exist orthonormal pairs $(p_h, q_h)$, mutually orthogonal, such that $\Omega p_h = \sigma_h q_h$ and $\Omega q_h = -\sigma_h p_h$. For each node, set $a_{ih} = \sqrt{p_{ih}^2 + q_{ih}^2}$ and $\phi_{ih} = \operatorname{atan2}(q_{ih}, p_{ih})$, that is, $u_{ih} = a_{ih} e^{i\phi_{ih}} = p_{ih} + i q_{ih}$. We call the pair $(a_{ih}, \phi_{ih})$ the *oriented position* of node $i$ in mode $h$.

**Proposition 23 (Modal representation).**

$$\Omega = \sum_{h=1}^{r} \sigma_h \left(q_h p_h^\top - p_h q_h^\top\right), \qquad \Omega_{ij} = \sum_{h=1}^{r} \sigma_h \, a_{ih} \, a_{jh} \sin(\phi_{ih} - \phi_{jh}), \tag{31}$$

and $\sum_i a_{ih}^2 = 2$ for each mode. A common rotation of $(p_h, q_h)$ in its plane leaves $\Omega$ unchanged and shifts all the phases of the mode by the same angle: only the differences $\phi_{ih} - \phi_{jh}$ are identified.

With this convention, mode $h$ makes an excess circulate from $i$ to $j$ when $\phi_{ih} - \phi_{jh} \in (0, \pi)$. Its direction of rotation can therefore be read on a polar diagram, provided the convention chosen is stated. The precaution is important: in a numerical computation, the complex eigenvector associated with $+i\sigma_h$ is proportional to $p_h - i q_h$, and its argument is $-\phi_{ih}$ and not $\phi_{ih}$. Using this argument directly would reverse the apparent direction of all modes.

**Proposition 24 (Centering of modes).** For each mode, $\sum_i u_{ih} = 0$ and $\sum_i u_{ih}^2 = 0$. Consequently: (i) no mode can be carried by one or two nodes only; (ii) if a mode is carried by exactly three nodes, their amplitudes are $\sqrt{2/3}$ and their phases are pairwise $2\pi/3$ apart.

This constraint is important for empirical interpretation. When a mode is almost entirely carried by three nodes, phases separated by about $120^\circ$ and amplitudes close to 0.82 follow from centering. The empirical information lies in the identity of the nodes concerned, the degree of localization of the mode, its share in oriented energy and its direction of rotation. The same property confirms that an orientation cannot be reduced to a bilateral relation.

**Mode-level diagnostics.** The share of oriented energy of mode $h$ is $\omega_h = \sigma_h^2 / \sum_g \sigma_g^2$, and the effective number of modes is $N_\Omega = 1/\sum_h \omega_h^2$. When $N_\Omega$ is close to 1, one plane dominates and a single polar diagram is justified. When it is high, orientation is intrinsically multimodal. The localization of mode $h$ on node $i$ is $\eta_{ih} = a_{ih}^2/2$, which sums to 1 over nodes, and $1/\sum_i \eta_{ih}^2$ is the effective number of nodes that carry the mode.

**Node-level diagnostics.** At the level of the node, the oriented intensity $o_i = \| \Omega_{i\bullet} \|_2$ satisfies $o_i^2 = \sum_h \sigma_h^2 \, a_{ih}^2$. For $o_i > 0$, the modal composition $\pi_{ih} = \sigma_h^2 a_{ih}^2 / o_i^2$ and the effective number $N_i^\Omega = 1/\sum_h \pi_{ih}^2$ indicate in how many modes the node occupies a substantial oriented position. The oriented signature of the node is $[o_i; \{(\pi_{ih}, \phi_{ih})\}_h]$, whose invariant object is the set of phase differences. A phase is not interpreted when the amplitude of the node in the mode is negligible.

The intensity $o_i$ mixes two things: the volume of circulation that passes through the node and the share of this volume that is oriented. To separate them, we use the *irreversibility*

$$\iota_i = \frac{\sum_j |\Omega_{ij}|}{c_i} \in [0,1], \tag{32}$$

which measures the share of the participation of the node engaged in a net current. The upper bound follows from $|\Omega_{ij}| \leq \Sigma_{ij}$ and $\sum_j \Sigma_{ij} = c_i$.

**Decomposition into oriented cycles.** Finally, the positive part $\Omega^+ = \max(\Omega, 0)$ is a non-negative divergence-free flow. By the flow decomposition theorem (Ahuja et al., 1993), it can be written as a sum of weighted oriented cycles. The decomposition is not unique; a greedy procedure, which extracts at each step the cycle through the most heavily loaded arc, gives a direct reading of it. In economics, this list of weighted loops is often more telling than phases.

**Degenerate spectra.** When the $\sigma_h$ are distinct, each spectral plane is defined up to a rotation. If several values coincide, the corresponding planes can be mixed by orthogonal transformation; the phases attached to a particular plane are then no longer unique. The invariant object becomes the associated subspace, or its spectral projector. The same caution applies when values are almost equal. In the applications, we therefore report the spectrum $(\omega_h)$, check the gaps between consecutive values and, if necessary, interpret a subspace of modes instead of an isolated axis. This limitation accompanies every spectral reading; the important thing is to state it before the empirical interpretation.

> **Connecting orientation to roles.** At the end of this analysis we can now distinguish three things that may have looked similar in the raw flow matrix: the amount of closed interdependence, its distribution among relationships, and the portion that circulates with a net direction. The same community may carry a large quantity of balanced back-and-forth traffic or a smaller but clearly oriented loop. This distinction becomes particularly useful when nodes in different communities perform analogous functions. Section 11 turns to those circulatory roles.

# 11 From circular communities to the roles of nodes

## 11.1 Two complementary readings: communities and roles

A community tells us with whom a node is connected through repeated returns. A role tells us how that node takes part. Two countries in different regional blocs can each occupy a satellite position in circulation through a dominant partner; two journals in the same circular community can differ because one distributes its feedback over many partners while another participates almost exclusively in one reciprocal relation. The network literature formalizes this distinction through structural and regular equivalence (Lorrain and White, 1971; White et al., 1976; White and Reitz, 1983; Borgatti and Everett, 1992, 1993; Doreian et al., 2005). More recent approaches compare relational features or diffusion profiles (Henderson et al., 2012; Rossi and Ahmed, 2015; Donnat et al., 2018; Cooper and Barahona, 2010). EDT contributes a new relational object on which these established role methods can operate: the allocation of closed feedback.

The contribution is to apply established equivalence methods to the circularity allocation $C$ instead of the raw network. The question then becomes simple: which nodes fulfil comparable functions in the circulation that returns upon itself?

Two terms will be used in a strict sense. We call *circulatory role* an equivalence or a similarity computed on $C$. The term *position* often designates, in the network literature, a class of equivalent actors (Borgatti and Everett, 1992). To avoid this ambiguity, the coordinates derived from $\Omega$ are called *oriented positions* (Section 10.4).

> **Key point.** A community groups nodes that hold circular interdependence together; a circulatory role groups nodes that participate in similar ways. The two readings can reinforce one another, or cut across one another. Using the allocated matrix allows this distinction to be studied within a single EDT framework.

## 11.2 How to compare modes of circular participation

The participation $c_i$ indicates what share of circularity accrues to a node, but it does not describe the form of this participation. A reciprocal dyad and the centre of a figure-of-eight structure may receive the same mass while mobilizing a different number of partners. A first piece of information on form is obtained by normalizing the rows of $C$, that is, $p_{ij} = C_{ij}/c_i$, then computing the effective number of circulatory partners $N_i^{\text{eff}} = 1/\sum_j p_{ij}^2$. The length profile $\alpha_i^{(t)}$ provides a second. These two summaries nevertheless remain insufficient to define a role, which requires comparing the relational structures themselves.

Comparing the rows of $C$ directly would be too demanding: two homologous nodes belonging to two disjoint loops play the same role while being linked to different partners. Conversely, requiring only that they distribute their mass toward nodes that are themselves equivalent would amount to redefining regular equivalence. We therefore keep the latter notion and change only the object to which it is applied:

$$W \rightarrow B \rightarrow C(B) \rightarrow \text{established role method.}$$

A circulatory role is the function that a given similarity method identifies when it is applied to $C$ instead of $B$. This strategy allows a controlled comparison: the method remaining fixed, the differences between the roles derived from $B$ and those derived from $C$ come from the change of object.

The applications use REGE, the regular-equivalence algorithm for weighted data (White and Reitz, 1983; Borgatti and Everett, 1993). Two nodes are similar there when they are linked in a comparable manner to partners that are themselves similar. Incoming and outgoing profiles are normalized separately, so that volume does not intervene: intensity remains measured by $c_i$, REGE describes form.

The REGE procedure is iterative. Each iteration broadens the relational comparison to partners of partners, and later iterations can gradually emphasize shared neighbourhoods. We therefore use three iterations, selected on the controlled benchmark of Section 11.4 to balance recognition of known roles with a low dependence on community membership. Appendix C reports the calibration, allowing the empirical results to be read with a fixed and reproducible setting.

REGE produces similarities between pairs of nodes. We use them directly to compare role patterns, and we also convert them into classes by average-linkage clustering when a visual grouping is useful. For these illustrative partitions, the number of classes is chosen by the maximal silhouette among three to ten classes. These are ways to present and compare the relational similarities already computed on the allocation.

The domain of circulatory roles is narrower than that of ordinary flow roles. A node that takes part in no closed walk has a zero row and a zero column in $C$. In an acyclic chain, a source, relays and a sink nevertheless have well-defined functions, whereas $C = 0$. These functions concern open transmission; the allocation specifically identifies participation in feedback. Accordingly, all nodes without return are gathered in one “non-circulatory” role. The benchmark of Section 11.4 makes it possible to measure the consequences.

Two equivalent loops located in separate regions may contain homologous nodes with the same circulatory role even though they belong to different communities. Conversely, a single community may bring together a node that receives feedback from many directions and another whose return is concentrated on one partner. The contrast becomes especially visible in the citation and vehicle-parts examples. In national input–output networks, as Section 12.5 shows, the boundary of the country can also shape both community and role.

The sequence is now complete. The determinant measures the quantity of feedback; a partition locates where it closes; an allocation reveals the arcs and nodes carrying it; its antisymmetric part reveals how it is oriented; and role comparison identifies similar forms of participation. In the running example, A, B and C all take part in the closed return, while D receives an open flow and no circulatory allocation. The distinction characterizes a specific function—participation in feedback—without conflating it with the broader economic functions of open transmission.

## 11.3 Four small structures, four kinds of participation

The four elementary structures of Table 10 gather the distinctions established so far. An acyclic chain transmits influence without circularity. A reciprocal dyad creates feedback without orientation. A symmetric triangle contains odd-length returns whose two directions compensate. An oriented cycle combines circularity with a net current. Each example shows why the successive EDT constructions add information to the same original network.

**Table 10. Four minimal structures.**

| Structure | $J$ | Odd circularity | $\Omega$ | Reading |
| --- | --- | --- | --- | --- |
| Acyclic chain | $0$ | $0$ | $0$ | Propagation without circulation |
| Reciprocal dyad | $> 0$ | $0$ | $0$ | Circulation reduced to the round trip |
| Symmetric triangle | $> 0$ | $> 0$ | $0$ | Multilaterality without orientation |
| Oriented cycle | $> 0$ | $> 0$ | $\neq 0$ | Oriented circulation |

In the dyad $B = \begin{pmatrix} 0 & a \\ b & 0 \end{pmatrix}$, $J(z) = -\log(1 - abz^2)$; all closed walks have even length, $C$ is symmetric and $\Omega = 0$, even when $a$ and $b$ are very different. This is the elementary check that forbids assimilating asymmetry of weights to orientation. The symmetric triangle carries walks of odd length, but its two directions balance. The odd filter and orientation thus answer two different questions.

In the oriented cycle $1 \xrightarrow{a} 2 \xrightarrow{b} 3 \xrightarrow{c} 1$, every closed walk uses the three arcs the same number of times. By Proposition 16, the three arcs receive the same allocation, $J/3$, whatever $a$, $b$ and $c$. Closure erases a heterogeneity of weights that does not affect the return. $\Omega$ has a single plane, carried by three nodes: by Proposition 24, amplitudes are $\sqrt{2/3}$ and phases are $2\pi/3$ apart. This case does not illustrate a difference of role between $B$ and $C$: REGE with normalized profiles already makes the three nodes equivalent in $B$, since each has one incoming arc and one outgoing arc.

Finally, a dyad and the centre of a figure-of-eight structure can be parameterized so as to have the same participation. $N_i^{\mathrm{eff}}$ is 1 in the first case and 2 in the second, and the length profiles differ. REGE distinguishes the two configurations in $B$ as in $C$: this case separates participation and form, not $B$ and $C$.

## 11.4 A controlled illustration with known roles

> **Why use a planted benchmark?** A simple thought experiment clarifies what is being tested. Imagine four copies of the same local organization. The copies form separate communities, yet the corresponding nodes ought to have similar functions. Within each copy, relays on an open chain resemble nodes on a cycle in their immediate incoming and outgoing links. The allocation of closed walks distinguishes the two: only the cycle relays actually take part in returns. The benchmark formalizes this situation and then introduces noise.

The preceding analytical cases do not produce a situation in which the roles of $B$ and of $C$ can really diverge. We therefore build an exploratory benchmark. A motif of eleven nodes is replicated four times, each copy forming a community. It comprises an oriented cycle of length five with heterogeneous weights, a hub linked reciprocally to two leaves and to one node of the cycle, then an acyclic chain source → relay → relay → hub. The relays have in $B$ the same local profile as the nodes of the cycle (one incoming arc and one outgoing arc) but they take part in no return. Each copy receives a volume factor between 0.5 and 2; a common sink guarantees $\rho(B) < 1$. An inter-copy noise of intensity $\varepsilon$ adds, with probability 0.3, a uniform flow between nodes belonging to different copies. Twenty draws are produced for each noise level.

The assessment rests on four similarity AUCs (areas under the ROC curve): recognition of the six planted roles; recognition of circulatory roles, where source and relays are gathered in one non-circulatory class; discrimination between nodes of the cycle and relays; finally, prediction of membership in the same copy, which measures community contamination and should ideally remain at 0.5. The comparators are $B$, $C$, $C^{\text{odd}}$, a transformation into open paths with the same weights, $\sum_t B^t/t$ with its diagonal removed, and the similarity of Cooper and Barahona (2010) computed on $B$ (Table 11).

**Table 11. Benchmark with planted roles (AUC; REGE, 3 iterations; mean of 20 draws).**

| Criterion | $\varepsilon$ | $B$ | $C$ | $C^{\text{odd}}$ | Open paths | Cooper–Barahona |
| --- | --- | --- | --- | --- | --- | --- |
| Circulatory roles | 0 | 0.856 | 0.979 | 0.998 | 0.815 | 0.878 |
| | 0.1 | 0.818 | 0.937 | 0.905 | 0.747 | 0.769 |
| | 0.2 | 0.770 | 0.878 | 0.775 | 0.715 | 0.712 |
| | 0.4 | 0.640 | 0.814 | 0.507 | 0.630 | 0.629 |
| Six planted roles | 0 | 0.966 | 0.938 | 0.959 | 0.936 | 0.912 |
| | 0.4 | 0.667 | 0.801 | 0.502 | 0.661 | 0.640 |
| Cycle versus relays | 0 | 0.863 | 1.000 | 1.000 | 0.926 | 0.933 |
| | 0.1 | 0.661 | 0.959 | 0.997 | 0.711 | 0.703 |
| | 0.2 | 0.591 | 0.700 | 0.856 | 0.611 | 0.591 |
| Same copy (ideal 0.5) | 0 | 0.463 | 0.465 | 0.469 | 0.489 | 0.502 |
| | 0.4 | 0.603 | 0.488 | 0.562 | 0.585 | 0.512 |

On circulatory roles, $C$ dominates $B$ at all noise levels, and the gap widens as noise increases. The transformation into open paths with the same weights stays behind $B$: the advantage therefore seems to come from the closure of walks and not from mere smoothing. $C$ remains almost insensitive to communities, with an AUC between 0.46 and 0.49, whereas $B$ and open paths progressively come closer to a community similarity. The marginal sensitivity $\Gamma$, not reported in the table, produces results very close to those of $C$.

On the six planted roles, $B$ does better than $C$ in the absence of noise (0.966 against 0.938), because $C$ confuses by construction the source and the relays, whose rows are zero. This result therefore also measures the cost of the restriction to the circulatory domain. As soon as noise introduces a little circulation around the relays, $C$ regains the advantage. For the same reason, the discrimination between cycle and relays is perfect without noise, but this performance deteriorates quickly for $C$.

$C^{\text{odd}}$ has a different profile. At low noise, it discriminates cycle and relays very finely (0.997 at $\varepsilon = 0.1$, against 0.959 for $C$); at high noise, its performance approaches 0.5 ($\varepsilon = 0.4$). Three explanations remain possible. The odd filter may be more selective, keeping only the part of circulation that does not come from back-and-forth movements. It may also be more fragile, because this mass is small relative to noise. Finally, the result may be due to the motif chosen, whose cycle of length five is the only source of odd walks.

This benchmark demonstrates how the change of relational object can reveal different functions. Its design uses one motif in which the roles of $B$ and $C$ can diverge, and the number of iterations of REGE was calibrated on it. Its results illustrate when closure separates roles from communities; Section 12 examines how this distinction appears in observed networks.

# 12 Returning to the networks: communities, directions, and roles

## 12.1 From the selected blocks to the organization of their returns

> **Three readings of the same network.** We have already met these networks as examples of where circularity is internalized. We now return to them with three further questions: which nodes carry the feedback, how is it oriented, and which actors have similar ways of participating? This repeated examination is the main empirical thread of the paper. The journals show how a specialized circular block can dominate the allocation and the oriented current; vehicle-parts trade connects regional communities to multilateral directional returns; the input–output table reveals the weight of national circulation regimes; electricity illustrates large feedback with little net orientation.

Four networks are used. The first takes up the cross-citations among 42 economics journals compiled by Pieters and Baumgartner (2002) for 1995–1997: $w_{ij}$ counts the citations of journal $i$ by journal $j$, so that a row describes the diffusion of the cited journal; self-citations are removed. The second bears on heading HS 8708 (parts and accessories of motor vehicles) in BACI for 2023 (Gaulier and Zignago, 2010). It gathers 35 countries representing 91% of the flows of the heading, $w_{ij}$ measuring the exports of $i$ to $j$. Heading HS 2716, devoted to electricity, provides a contrasting trade case. The fourth network is the 2011 world input–output table of the WIOD (Timmer et al., 2015), restricted to eleven countries and to the industries of its classification.

The protocol is identical in the four applications. After removal of self-loops, capacities are computed and $B$ is obtained by the normalization $m_i = \max(s_i^{\text{out}}, s_i^{\text{in}})$. We then compute $C$, $C^{\text{odd}}$, $\Omega$ and the associated modes according to the sign convention of Section 10.4. Orientation is assessed by means of a placebo that reverses independently, with probability 1/2, the direction of the flows of each pair of nodes. The undirected support and the total mass of each pair are therefore preserved, whereas the direction of imbalances is redistributed at random. For comparability, we report capacity-normalized placebo results first, but reversing pairs then also changes node capacities. A controlled comparison uses the sum margin $m_i^+ = s_i^{\text{out}} + s_i^{\text{in}}$, which remains invariant under permutation and therefore isolates reorientation from changes in the normalization. Both specifications are reported. We generate 500 draws, except for the input–output table, where 200 are sufficient given the computational cost. Roles are computed by REGE with three iterations on $B$, $C$ and $C^{\text{odd}}$. Table 12 gives the global diagnostics.

**Table 12. Global diagnostics (capacity normalization).**

| Network | $n$ | SCC | $\rho(B)$ | $J$ | Odd share | $\omega_1$ | $N_\Omega$ |
| --- | ---: | ---: | ---: | ---: | ---: | ---: | ---: |
| Economics journals | 42 | 1 | 0.546 | 0.664 | 14.3% | 0.955 | 1.10 |
| Vehicle parts 8708 | 35 | 1 | 0.753 | 1.184 | 21.0% | 0.612 | 2.44 |
| WIOD input–output table 2011 | 373 | 1 | 0.681 | 4.272 | 22.0% | 0.149 | 18.58 |
| Electricity 2716 | 53 | 10 | 0.821 | 3.703 | 5.4% | 0.588 | 2.57 |

*Note.* SCC: number of strongly connected components. $\omega_1$: share of oriented energy of the first mode of $\Omega$; $N_\Omega$: effective number of modes.

The four networks span contrasting forms of oriented circulation. The journals have one dominant oriented mode, the trade layers have a few, and the input–output table distributes its current across many modes. These profiles help us see whether a community is organized around one main directed loop or around several distinct directions of return.

The quantitative comparisons are used to illuminate the mechanisms already introduced. First we compare the observed current with random orientations of the bilateral imbalances. Then we look at the actors and loops responsible for the observed direction, before examining the circulatory roles. The same sequence is followed for each network, making their structural differences easy to interpret.

## 12.2 An empirical regularity: much feedback, weak net orientation

**Table 13. Observed orientation and orientation placebo.**

| Network | Observed | Placebo: mean [q5–q95] | $p$ | Obs. (sum) | Placebo (sum) | $p$ (sum) |
| --- | ---: | ---: | ---: | ---: | ---: | ---: |
| Economics journals | 0.037 | 0.149 [0.118–0.182] | 0.002 | 0.025 | 0.054 | 0.002 |
| Vehicle parts 8708 | 0.033 | 0.092 [0.071–0.112] | 0.002 | 0.014 | 0.036 | 0.002 |
| WIOD table 2011 | 0.094 | 0.217 [0.197–0.239] | 0.005 | 0.048 | 0.090 | 0.005 |
| Electricity 2716 | 0.011 | 0.089 [0.023–0.214] | 0.002 | 0.006 | 0.059 | 0.002 |

*Note.* The statistic is $\| \Omega \| / \| C \|$, with $\| \cdot \|$ the Frobenius norm. The first three columns of results use the capacity normalization; the last three, marked “sum”, use the sum margin. $p$: empirical proportion of draws lower than or equal to the observed value, with the correction $(1 + k)/(N + 1)$; the minimum attainable is 0.002 for 500 draws and 0.005 for 200.

All four networks have a smaller observed orientation than the pair-reversal placebo in both reported specifications (Table 13). The comparison using the sum margin holds the normalization denominators fixed; the capacity-normalized specification also allows them to change after the reversal of a pair. Under the capacity normalization, the observed oriented share is between two and eight times lower than the mean under random orientations; under the sum margin, the ratio ranges from about two to ten (Figure 9). This finding gives substance to the distinction between circularity and directional circulation: many returns coexist, yet their net orientations compensate to a remarkable degree in these examples.

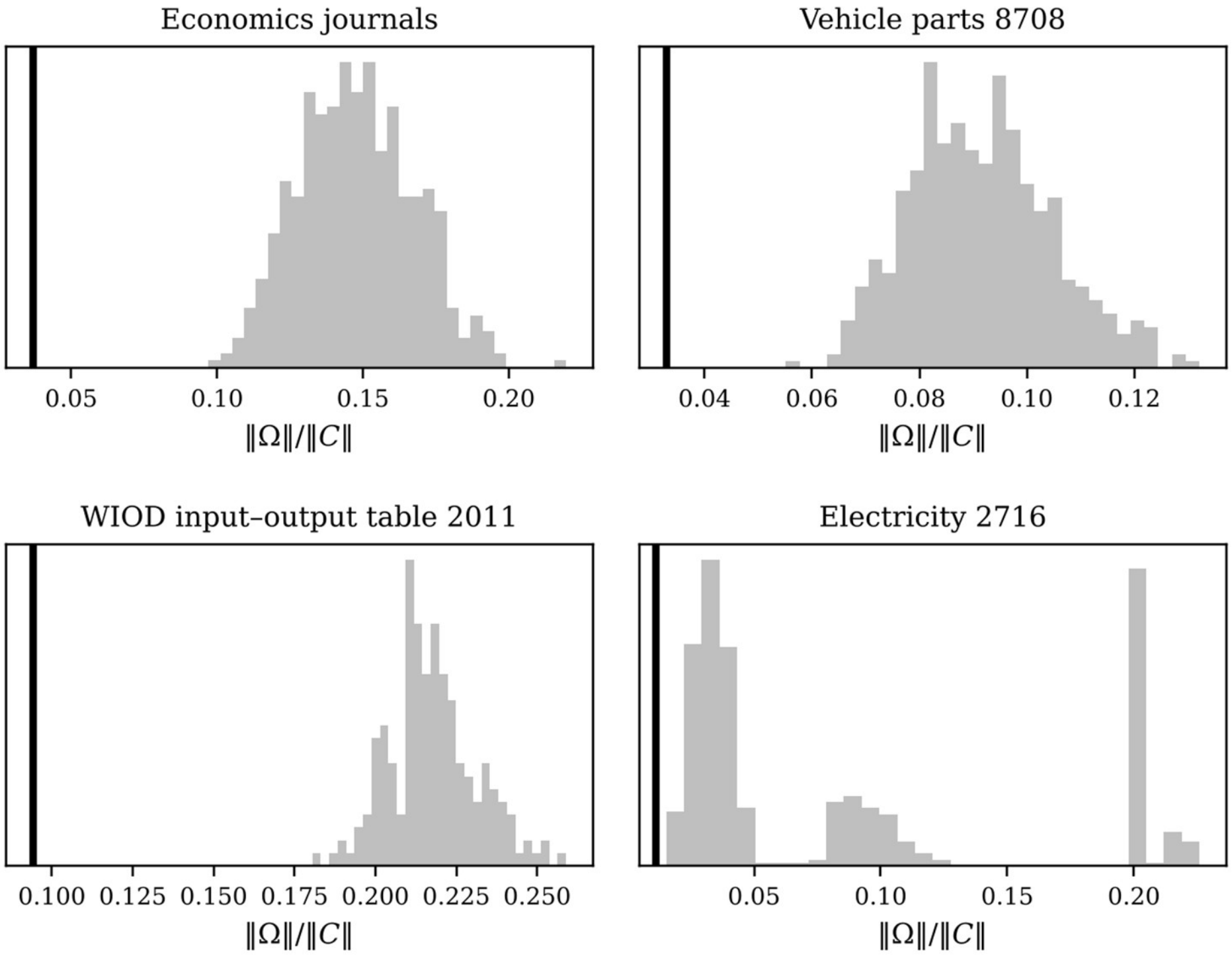

**Figure 9. Orientation placebo.**

*Note.* Distribution of $\| \Omega \| / \| C \|$ when the direction of each pair is permuted at random (capacity normalization). The black line indicates the observed value.

The test refines the result of Section 8.6, which showed an organization of imbalances that is transitive more than cyclic. Proposition 22 indicates that orientation vanishes when the products of ratios $w_{ij}/w_{ji}$ equal 1 along all cycles. The observed networks are much closer to this multiplicative reversibility than random orientations are: bilateral imbalances largely offset one another when they are composed around loops. This result is empirical and does not follow from the construction. The case of electricity is less clear-cut, because its null distribution is trimodal: with only 233 arcs, reversing a few large pairs moves the statistic strongly.

> **Key point.** The four networks carry substantial feedback, but their bilateral imbalances tend to compensate along closed tours. The orientation of circularity therefore has its own geography: it is concentrated in particular loops even where total circularity is much more widely distributed.

## 12.3 Economics journals: a specialized block that organizes feedback

The same economic-history triad that appeared as a strong circular community in Sections 4 and 8 now stands out inside the allocation. EHR, EEH and JEH carry 35.6% of total circularity while accounting for only 2.2% of citation volume. At the other extreme, the American Economic Review accounts for 10.6% of citation volume but 4.3% of circularity, spread over about twenty effective circulatory partners rather than fewer than two for the history journals (Table 14). The partition located the block; the allocation now explains why it matters and how concentrated its internal circulation is.

**Table 14. Economics journals: circulatory participation (first ten journals).**

| Journal | Share of volume | Share of $J$ | $N^{\text{eff}}$ | Odd share of $c_i$ | $\iota_i$ |
| --- | ---: | ---: | ---: | ---: | ---: |
| JEH | 1.0% | 15.5% | 1.8 | 10.2% | 0.037 |
| EHR | 0.5% | 12.6% | 1.5 | 11.6% | 0.040 |
| EEH | 0.7% | 7.5% | 1.7 | 19.2% | 0.074 |
| JET | 4.2% | 5.5% | 3.9 | 11.8% | 0.021 |
| AER | 10.6% | 4.3% | 20.2 | 23.4% | 0.048 |
| E | 8.7% | 3.4% | 5.0 | 17.2% | 0.037 |
| JEEM | 1.3% | 3.1% | 1.8 | 6.1% | 0.018 |
| JME1 | 1.0% | 2.9% | 1.4 | 7.6% | 0.015 |
| LAE | 1.1% | 2.9% | 1.5 | 5.3% | 0.014 |
| JPE2 | 3.4% | 2.4% | 10.3 | 17.9% | 0.053 |

*Note.* Volume: citations sent and received. $\iota_i$: irreversibility (equation (32)).

The first mode of $\Omega$ concentrates 95.5% of oriented energy ($N_\Omega = 1.10$) and is localized at 99.9% on EHR, EEH and JEH. Proposition 24 then imposes its geometry almost entirely: a mode carried by three nodes has amplitudes $\sqrt{2/3} \approx 0.82$ and phases $120°$ apart. The observed amplitudes, 0.78, 0.84 and 0.83, are therefore not the main result. The relevant information is the localization of the mode on this triad and the direction of rotation that follows from it.

Circulation passes in excess from EHR to EEH, from EEH to JEH and from JEH to EHR (Figure 10). In the Ghosh reading, EHR is cited by EEH more than the reverse, EEH by JEH more than the reverse, and JEH by EHR more than the reverse. The triad is therefore already cyclic in the sign of its imbalances; its cycle ratio is $\kappa = 0.79$. It nevertheless ranks only 652nd among the 930 fully reciprocal triangles in the weighting of Section 8.6, based on the product of absolute imbalances. Its bilateral gaps are small: it is the concentration of circulation on the triad that makes them visible in $\Omega$.

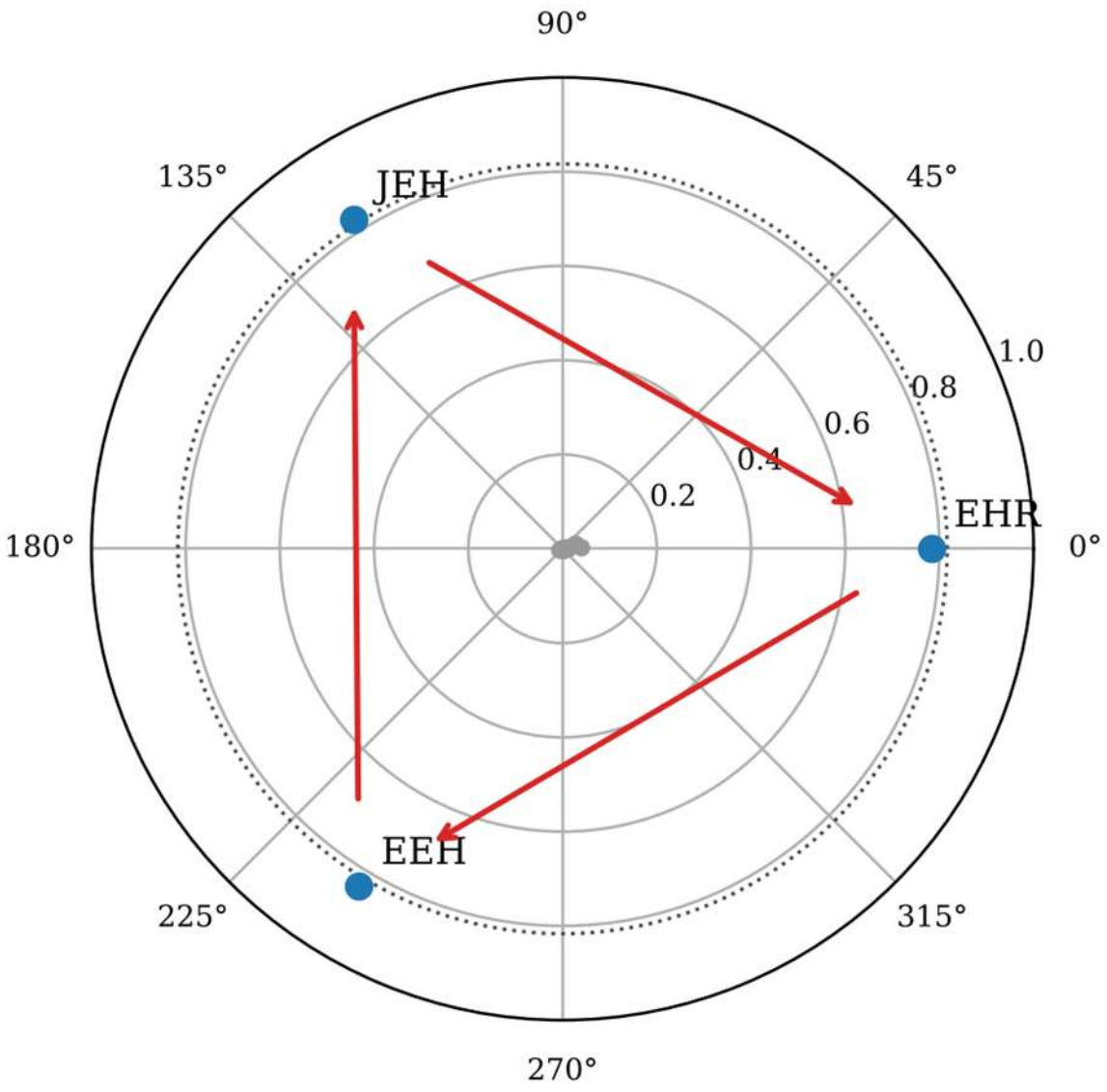

**Figure 10. Economics journals: dominant oriented mode of $\Omega$ (95.5% of oriented energy).**

*Note.* Polar diagram of the oriented positions $(a_{i1}, \phi_{i1})$. Arrows: direction of $\Omega$ ($\Omega_{ij} > 0$). Dotted circle: amplitude $\sqrt{2/3}$. The angular origin is arbitrary.

The placebo makes it possible to distinguish two mechanisms. The triad receives a circulation mass strong enough for a mode to be localized there by a mere volume effect, which does occur in some draws. On the other hand, it carries 95% of oriented energy in the observed network, against 4% on average under the placebo (q95: 12%, $p = 0.002$). Relative to its own participation, it is nevertheless not exceptionally irreversible: its ratio, between 0.04 and 0.07, is of the same order as that of AER. The reading is therefore relative to the rest of the network: elsewhere, orientations offset one another much more strongly than under the placebo; in the triad, they offset one another less.

The decomposition of $\Omega^+$ into cycles confirms this reading. The loop EHR → EEH → JEH → EHR alone carries 32.4% of the current, whereas none of the following loops, which cross the generalist and theory journals, exceeds 2.3%. When the triad is removed, or when the first mode is subtracted, residual orientation becomes multimodal ($N_\Omega = 6.2$). Its first mode then represents only 27% of it and is distributed among JET, AER, JIE, IER and JPE1. The method therefore does not mechanically impose a triangular structure.

The role similarities obtained on $\Gamma$ and $C$ are almost identical (correlation 0.995), whereas those of $B$ with $C$ and of $C$ with $C^{\text{odd}}$ are further apart (0.887 and 0.839). The cutting rule retains three classes for each of the three objects. On $B$ and $C^{\text{odd}}$, the triad forms a class of its own, as does the group CJE1–EG–HE. On $C$, it joins AJAE, JEEM, JHE and LAE, four specialized journals whose circulation is also concentrated on few partners. All lengths taken together, several fields therefore share a specialist role dominated by the round trip; when the analysis is restricted to odd-length feedback, the triad stands out again. These roles are very far from the all-length communities of Section 8.1 (adjusted Rand index between 0.06 and 0.10) and remain distinct from its odd-length communities (0.26 to 0.38): they describe the form of participation, not the place where it is internalized.

> **What the comparison reveals.** The three readings therefore converge without collapsing into one another. The selected partition identifies the economic-history block as a place where feedback closes. The allocation shows that much of that feedback passes through just three journals. The oriented current singles out a loop inside the block, while the role analysis compares its concentrated participation with that of specialized journals elsewhere in the network. This is precisely the additional understanding gained by moving from community boundaries to the circulation that sustains them.

## 12.4 Vehicle-parts trade: regional communities and directed returns

Section 8 identified European, North American and Asian blocks with the all-length criterion, and a transcontinental grouping with the odd-length filter. We now ask which relations animate these different geographical readings. The allocation and its modes show how a block can be strongly interconnected while its oriented part is carried by a more localized set of countries and routes.

For $C$, the first mode concentrates 61.2% of oriented energy. It is mainly carried by Germany (44%), China (25%) and France (8%), then by several Central European economies. For $C^{\text{odd}}$, the first mode keeps a similar composition and represents 54.8% of energy. The second, which carries 19.0%, is localized at 90.5% on Mexico, the United States and Canada. The third (10.9%) mainly concerns France, Spain, Czechia, Belgium and Poland.

The North American mode resists the placebo. Its maximal localization on the trio reaches 0.91, against 0.51 on average under random orientation (q95: 0.76, $p = 0.002$). All lengths taken together, this localization is no longer significant ($p = 0.08$): the mode therefore becomes clearly visible under the odd-length filter. Its share in the oriented energy of the trio nevertheless remains lower than under the placebo (18% against 34%). The trio carries less orientation than a random orientation would attribute to it, but this orientation is concentrated in a spectral plane of its own.

Circulation passes in excess from Mexico to the United States, from the United States to Canada, then from Canada to Mexico (Figure 11). The case illustrates Proposition 22 directly. The bilateral imbalances are transitive: Mexico exports more to the United States and Canada than it imports from them, and the United States exports more to Canada than it imports from it. Signs therefore favour no cycle. On the other hand, the product of ratios along Mexico → United States → Canada → Mexico is $2.00 \times 1.17 \times 0.69 = 1.63$, that is, $\kappa = 0.49$. Kolmogorov’s criterion is violated and the loop is oriented in this direction; the Canada → Mexico branch even runs against the raw bilateral imbalance. $\Omega$ thus measures the composition of imbalances along a loop, not their mere pair-by-pair asymmetry.

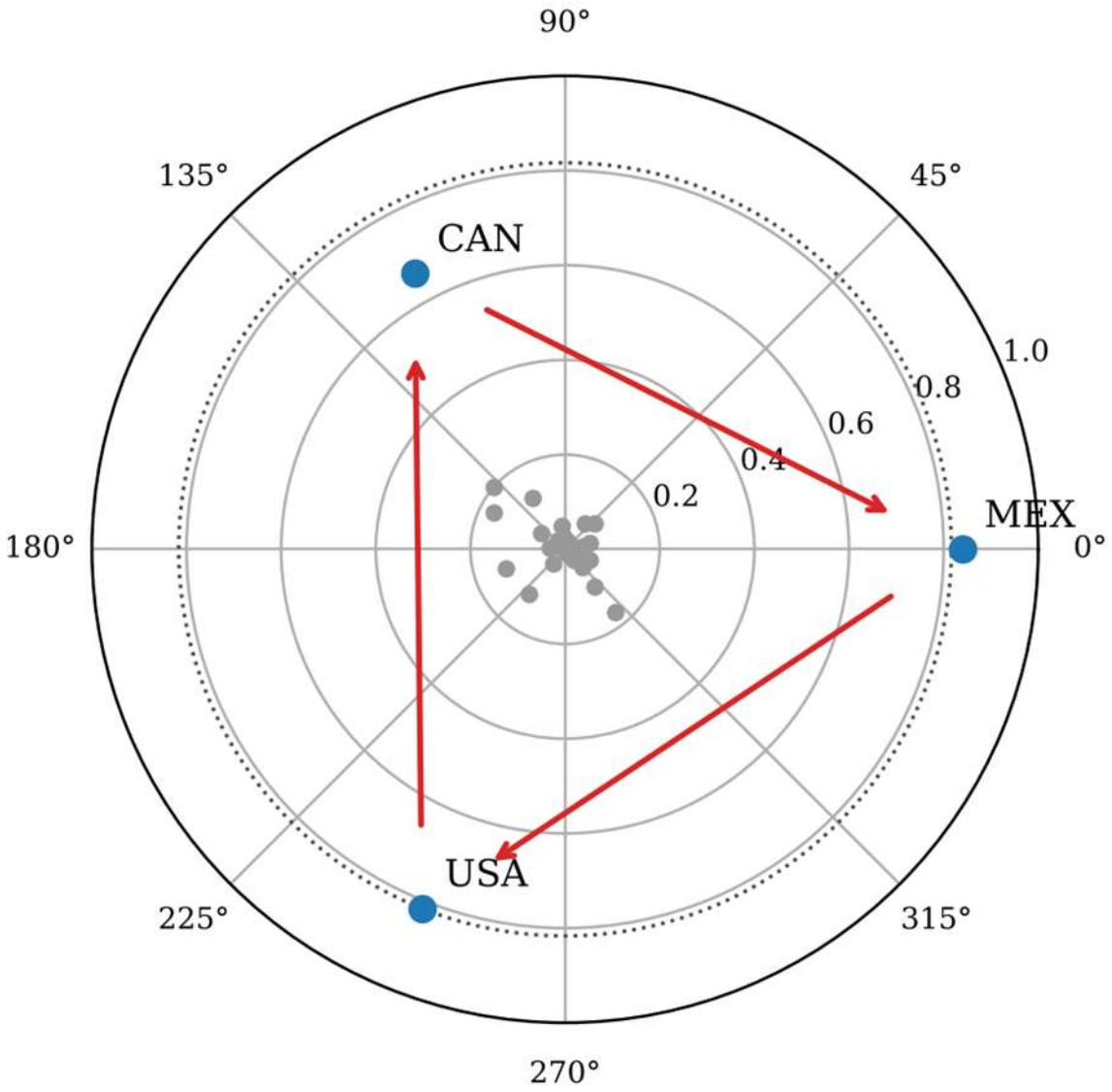

**Figure 11. Vehicle parts 8708: second oriented mode of $\Omega^{\text{odd}}$ (19.0% of oriented energy).**

*Note.* Polar diagram of the oriented positions $(a_{i2}, \phi_{i2})$. Arrows: direction of $\Omega$. Dotted circle: amplitude $\sqrt{2/3}$. The angular origin is arbitrary.

The decomposition of $\Omega^+$ into cycles makes this orientation immediately readable. The main loops of $C^{\text{odd}}$ are United States → Canada → Mexico → United States (6.5% of the current), France → Germany → Sweden → Belgium → France (6.2%) and Germany → China → Poland → Czechia → Germany (3.8%). Then come an intercontinental loop passing through Germany, China, India, Mexico, the United States, Spain, Portugal and France, and an Asian loop Thailand → Vietnam → Japan → Thailand.

For large countries, participation remains close to volume: the United States represents 15.3% of $J$ for 15.4% of trade, and Germany 13.7% for 13.6%. China stands apart more, with 2.8% of $J$ for 7.4% of volume and the highest irreversibility among large economies (0.18). A large part of its trade therefore does not come back; the part that comes back is strongly oriented. Mexico and Canada each have only one effective circulatory partner ($N^{\text{eff}} \approx 1.2$), against nearly thirteen for Germany.

The cutting rule retains three roles for $C$: the United States alone; Argentina, Brazil, Canada and Mexico; then all the other countries. The second set groups economies whose circulation passes almost entirely through one dominant partner, which corresponds to a satellite role. It is not close to the communities of Section 8.3 (adjusted Rand index of 0.17). For $C^{\text{odd}}$, five roles appear: a Europe extended to Morocco, Turkey, Russia and South Africa; an Asia–Pacific set; South-East Asia; the North American trio; finally Argentina. The correlation between the similarities of $C$ and of $C^{\text{odd}}$ is 0.71.

Roles complete the geographical reading. The communities of Section 8 identify where returns close: for all lengths, several regional blocs; for odd lengths, a large transcontinental connection. Role similarity asks how countries take part in these returns. It groups several economies with a satellite-like dependence on a principal circulatory partner even when they belong to different blocks. The comparatively close alignment of odd roles with the regional all-length communities (adjusted Rand index 0.65) is an empirical reminder that the function of a country and the location of its circular links may reflect overlapping but different organizational principles.

## 12.5 The input–output table: national feedback and industrial roles

The input–output network comes from the World Input–Output Database, 2013 release, for the year 2011 (Timmer et al., 2015). We retain eleven countries (Germany, France, Italy, Spain, the United Kingdom, the United States, Canada, Mexico, China, Japan and South Korea) and the 35 industries of the classification, in millions of current dollars. This set represents 60.8% of world intermediate consumption. The industry of households as employers, which has no intermediate consumption, and the Chinese industry of motor-vehicle trade, empty in the source, are removed. The final network comprises 373 nodes and 69,783 arcs. Self-loops, that is, the flows from an industry of a country to itself, represent 23.2% of flows and are excluded; among the remaining flows, 90.2% are domestic.

The construction is well defined on this network: it forms a single strongly connected component, with $\rho(B) = 0.681$, $\det(I - B) > 0$, $J = 4.27$ and 22.0% of odd circularity. A version aggregated into 13 groups of industries would have reduced the computational cost, but it was discarded. Grouping the 35 industries into 13 categories would raise the share of removed flows from 23.2% to 32.6%: it would turn 9.5 percentage points of flows between distinct industries into deleted self-loops (Section 2.1), which appreciably modifies the role results.

Observed orientation is about twice as weak as under the placebo (0.094 against 0.217). It is, however, very dispersed ($N_{\Omega} = 18.6$), and its first modes remain almost entirely confined to a single country: business services, other services and finance in Japan; real estate, finance and retail trade in the United Kingdom; electrical equipment and metallurgy in China; construction and real estate in Spain; finance and real estate in the United States. This strong localization is nevertheless not specific to the observed orientation, since the placebo reproduces it almost exactly. It comes from the structure in national blocks. The allocation itself is even more domestic than flows: 97.4% of circularity lies on arcs internal to a country.

The input–output table allows us to compare two meaningful classifications. Countries identify geographical blocks in which most returns take place; industries identify productive functions that may be comparable across countries. If a German and a Mexican automotive industry played similar circulatory roles, the method could recognize their similarity across a national boundary. The empirical test therefore asks whether the role similarities capture industrial resemblance and, separately, how much national circulation still enters that resemblance (Table 15).

**Table 15. WIOD input–output table 2011: roles and communities (373 nodes).**

| Object | AUC same industry | AUC same country (ideal 0.5) |
| --- | --- | --- |
| REGE on $B$ | 0.643 | 0.613 |
| REGE on $C$ | 0.612 | 0.597 |
| REGE on $C^{\mathrm{odd}}$ | 0.564 | 0.689 |
| Features of $C$, raw | 0.634 | 0.594 |
| Features of the open paths of $B$, raw | 0.612 | 0.679 |
| Features of $C$, relative to the country | 0.699 | 0.495 |
| Features of the open paths of $B$, relative to the country | 0.721 | 0.491 |

*Note.* Features of $C$: length profile $\alpha_i^{(t)}$ ($t = 2, \ldots, 8$), effective numbers of incoming and outgoing partners, international share of incoming and outgoing circulation. Features of open paths: normalized profiles $(B^t \mathbf{1})_i$ and $(\mathbf{1}^\top B^t)_i$ ($t = 1, \ldots, 7$), same effective numbers and international shares computed on $B$. “Relative to the country”: features standardized within each country. Similarity: negative of the Euclidean distance.

The input–output case reveals a different circulatory organization. REGE applied to $C$ does not recognize industries better than when it is applied to $B$, and $C^{\text{odd}}$ does worse. We then standardized role features within each country in order to neutralize the national circulatory regime. The recognition of industries improves and contamination by the country disappears, but the gain is comparable for $C$ and for its analogue in open paths. On raw features, $C$ remains slightly better and less national than $B$, without the gap being large.

The contrast is informative. Industry roles are strongly embedded in national circulation regimes because almost all allocated circularity remains domestic. The industry classification is consequently better recognized after features are standardized within each country, but the corresponding improvement is also found for the open-path comparator. The case identifies a substantive source of role similarity: participation in returns is one aspect of an industry's position, alongside its upstream and downstream function in production chains (Antràs et al., 2012). The allocation makes this national imprint measurable rather than hiding it in a global network score.

The level of aggregation confirms this sensitivity. In the version with 13 groups, where 9.5% of inter-industry flows become self-loops and are removed, the “same country” AUC of REGE on $C$ reaches 0.76, against 0.60 in the native classification. The other diagnostics remain close. Part of the national signature of roles therefore does come from the relations that aggregation erases.

## 12.6 Electricity: strong feedback with little orientation

The HS 2716 layer is strongly constrained by geography and infrastructure. It comprises 53 countries, 233 arcs and ten strongly connected components; the allocation is zero between these components. Circularity is high ($J = 3.70$), but its odd share represents only 5.4%, and the oriented component of the allocation 1.1%, about eight times less than under the placebo. Circulation is therefore large but almost reversible. The first oriented mode (58.8%) mainly involves Germany, the Netherlands, Poland, Czechia, Belgium and Denmark.

Electricity gives the clearest final contrast between the amount of feedback and the direction of that feedback. The observed contractual exchange network sustains extensive circular interdependence, while opposite directions of return largely compensate. Its small set of geographically constrained connections also explains why a few pairs can strongly affect the placebo distribution. Since BACI records commercial transactions rather than physical power flows, the interpretation concerns trade relations; the underlying mechanism remains a useful example of near-reversible circulation in a highly interconnected system.

# 13 Discussion

## 13.1 A unified analysis of circular organization

EDT now provides a continuous way to move from the existence of feedback to the identification and interpretation of the communities it sustains. The determinant measures closed interdependence; arc contributions and partition trajectories locate it; length filters show what kinds of returns compose it; the allocation distributes it over relations; the oriented current distinguishes a net direction; and circulatory roles compare ways of taking part. The theoretical gain is the coherence of this sequence. Each new question is answered through a different reading of the same closed walks.

This coherence also clarifies the place of the present paper in the EDT programme. The earlier paper (Lebert, 2026a) followed circular interdependence across dates and layers. The present paper examines the internal anatomy of a network at a given date and shows how that anatomy generates communities. Together, the two perspectives connect structural change with the spatial and relational organization of feedback.

## 13.2 What EDT adds to community and role methods

**Community detection.** Modularity and its directed extensions group nodes from the concentration of observed connections relative to a reference. EDT groups them from the circular interdependence internalized by blocks. Both ask for informative network partitions, but they illuminate different structural properties. The cat cortex example gives a concrete illustration: on the reported settings, the odd-length EDT partition reaches 0.88 agreement with the four functional systems, compared with 0.84 for Infomap (Rosvall and Bergstrom, 2008) and 0.60 on average for Louvain (Blondel et al., 2008). Markov stability (Delvenne et al., 2010), Markovian loop theories (Le Jan and Lemaire, 2013), and cycle-based approaches (Djurdjevac Conrad et al., 2015) provide closely related ways of thinking about flows and returns. EDT's characteristic contribution lies in its normalization, its determinantal decomposition, and its explicit principle of internalization for selecting partitions.

The higher-order motif perspective (Benson et al., 2016) is especially relevant to the length filters. The trace expansion adds an important distinction: a class of closed-walk lengths is not the same as an elementary motif of that length, because walks can repeat nodes and arcs. The odd-length class removes all two-way back-and-forth constructions while retaining other forms of collective return of odd length. This algebraic interpretation helps a reader understand what a filtered community means before any comparison of algorithmic scores.

**Roles.** The literature on roles already offers many notions (structural, automorphic or regular equivalence, blockmodels, learned representations) and the objective is not to add one more distance to them. The displacement bears on the object to which these methods are applied: the allocation $C$ of the closed walks that compose Lantner’s determinant. REGE serves here as a controlled method of comparison. Other role tools could be applied to the same object without changing the central question.

Cooper and Barahona (2010) offer a close comparison because their approach describes directed roles from profiles of incoming and outgoing paths. EDT asks what changes when the relational object is restricted to allocated closed feedback. The planted benchmark demonstrates that this can separate some role patterns from their surrounding communities. The WIOD illustration then shows how the effect depends on the empirical organization of circulation: where national circuits dominate, industry roles retain a pronounced country signature. The result is a new substantive question about roles rather than a claim of general superiority for one algorithm.

**Hodge decomposition and reversibility.** $\Omega$ is a divergence-free current. In a formulation on links, it belongs to the cyclic component of the Hodge decomposition and not to its gradient component (Jiang et al., 2011). It is not, however, the Hodge decomposition of a given field of asymmetries, since $\Omega$ is built after transformation of the network by the allocation of closed walks. Proposition 22 specifies the link. At the level of the allocation, $\Omega$ equals half the total circularity times the stationary probability current of the Markov chain defined by $C$, and its vanishing is equivalent to the reversibility of this chain. At the level of flows, Kolmogorov’s criterion on the ratios $w_{ij}/w_{ji}$ is sufficient to cancel orientation. This condition, which is multiplicative, is more demanding than the mere transitivity of signs. The North American trio of Section 12.4 illustrates it: transitive in sign, it nevertheless carries a net orientation.

## 13.3 Conditions of use and directions for further work

**Normalization.** All the objects depend on the capacities retained. In particular, the fixed global capacities must also be used for every principal submatrix and every partition block, without local renormalization. Proposition 18 shows that the allocation is independent of the direction of normalization, but another definition of capacities would produce another allocation, and Sections 4.4 and 8.7 show that partitions are unequally robust to the sum margin. When Kolmogorov’s criterion is satisfied, on the other hand, the vanishing of $\Omega$ does not depend on the normalization. We keep the capacity normalization because fully stochastic canonical normalizations make the determinant vanish (Proposition 1), and because it penalizes deficits of emitted influence and thus has a direct economic interpretation.

**Spectral condition.** The condition $\rho(B) < 1$ is satisfied in all applications, but when the spectral radius approaches one, long walks take more weight and the computation becomes numerically more demanding. If the condition no longer holds, the horizon $z$ must be chosen strictly below $1/\rho(B)$.

**The reference.** The uniform-pair term makes the internalization criterion interpretable and comparable across candidate partitions. It also favours groups whose circularity is substantial relative to their number of internal pairs; sparse long cycles can therefore require particular attention. References that incorporate node size or other structural information offer a natural extension of the present approach.

**Exploration.** The trajectories of exploration are greedy: the union of several paths of candidates improves the search without guaranteeing the global maximum of the criterion. The application to citations, in which merging improved on the partition first selected by arc removal for its own criterion, is a reminder of this. Merging is, moreover, sensitive to ties: in a class made of odd lengths all first mergers are tied, which is why procedure B is excluded there, and exact ties can also arise with integer or ordinal weights.

**Cardinality.** A partition has both a substantive composition and a numerical size. The applications show why the former should lead interpretation: the number of selected blocks alone is rarely an informative invariant, whereas the feedback internalized by particular blocks and the stability of their membership can be read directly.

**Null models.** The checkerboard null model preserves the support: it does not test topology, which limits its scope for physically constrained networks such as electricity networks. The orientation placebo preserves the undirected support and the mass of each pair. Only its sum-margin implementation also preserves the normalization denominators, so that it isolates orientation alone; it remains one null model among others.

**Rotation.** The networks studied rotate little: the part of asymmetry that translates into rotation of the spectrum stays below 20% in all the trade headings screened, as in the cat cortex.

**Roles.** Roles depend on the method chosen and, in the case of REGE, on the number of iterations. This number was calibrated on a benchmark built for the occasion, which necessarily makes the simulation results slightly favourable to the method. The null result obtained on the input–output table is a reminder that this performance does not automatically carry over to real data.

**Phases.** A phase has a meaning only when the node carries a sufficient amplitude in a mode that is itself well isolated. Close eigenvalues lead to reasoning on subspaces and not on a particular axis.

Proposition 24 adds a useful constraint: when a mode is carried by very few nodes, a large part of its geometry is imposed. Its localization, its weight and its direction are then what remains informative.

**Comparisons.** The common criterion can evaluate candidates supplied by further algorithms, including methods based directly on elementary cycles or motifs. A broader synthetic benchmark programme (Lancichinetti and Fortunato, 2009) would map the classes of networks in which the different exploratory paths find the most informative partitions.

**Applications.** The present examples cover citations, cortical connections, two trade layers and a multi-country input–output table. Their role is to demonstrate how the same objects are read in networks with different economic meanings. Longer time series and wider input–output coverage would allow these structural diagnoses to be extended to comparative and dynamic questions.

**Statics.** Finally, the analysis remains static. Following $C$, roles and the subspaces of $\Omega$ over time would require aligning modes from one date to the next, in particular when eigenvalues cross.

# 14 Conclusion

Economic Dominance Theory offers a way to detect communities from the interdependence that returns through circuits. This working paper has developed that possibility from first principles: beginning with globally normalized flows, Lantner's determinant measures feedback, arc contributions identify the relations that sustain it, and structured exploration procedures generate candidate partitions. A common internalization criterion then selects the blocks that capture the greatest excess of circularity relative to their size. The result is an intelligible and reproducible construction of circular communities in weighted directed networks.

The applications show what this change of perspective brings. In the citation network, a small group of economic-history journals organizes a remarkable share of circular interdependence even though the largest volumes of citations belong to generalist journals. The extended search finds a thirteen-block partition with a higher internalization criterion than the initial nineteen-block removal solution; both are understood through the same theoretical principle. The cat cortex and vehicle-parts trade then show how the composition of returns can transform the detected grouping: a community built from all closed walks need not be organized like one built from odd-length feedback.

The length decomposition deepens the meaning of a community. A reciprocal pair, a collective triangle and a longer closed tour all contribute to Lantnerian circularity, but in different ways. Traces and roots-of-unity filters distinguish these contributions, while the combination of arc removal, Schur-complement merging and a hybrid procedure makes the partition search responsive to different circuit structures. The reader can therefore move from the identification of a block to an explanation of the feedback that gives it structural coherence.

On allocation and orientation, the matrix $C$ decomposes Lantner’s circularity exactly among arcs: every closed walk shares its weight equally among its steps. It coincides with the Aumann–Shapley allocation, does not depend on the direction of normalization and provides the additive version of the removal measures of EDT. Its antisymmetric part $\Omega$ isolates what scalar circularity cannot see: a divergence-free current, odd in the asymmetry, zero at length two and under Kolmogorov’s criterion. The most robust empirical result is common to the four networks examined. Observed orientation is two to eight times weaker than under a random orientation of pairs: bilateral imbalances therefore tend to offset one another when they are composed along loops. A few structures nevertheless resist the placebo, notably the economic-history triad in citations and the North American trio in automotive trade. The latter shows that a loop can be oriented even though the signs of its bilateral imbalances are transitive.

Sections 9–12 complete this interpretation from within the blocks. Allocation specifies which relations sustain circularity and which nodes participate in it; the oriented current identifies net directions of return; circulatory roles compare functions that may recur in different communities. These objects extend the original partition problem in a natural sequence. They make it possible to describe not only where a circular community lies, but also how its circulation is distributed and organized.

Roles add a complementary level of structural interpretation. On the benchmark, methods applied to $C$ separate role and community better than when they operate on the raw network or on open paths. Citations and automotive trade bring out roles distinct from communities, such as those of concentrated specialist or satellite. On the input–output table, no comparable advantage appears, and the circulatory role of an industry remains marked first by its country. The distinction between role and community is therefore conceptual; their effective separation remains an empirical question.

The sequence obtained can be summarized as

$$\text{network} \rightarrow J \rightarrow C \rightarrow \{\Omega \text{ (orientation)}, \text{ participations and roles}\},$$

with partitions and length classes read on $J$ itself.

The resulting practical message is straightforward. An EDT analysis of a directed network can report a partition, the arcs and closed walks that explain it, the distribution of its internal feedback, and the net orientation and roles of its participants. Each level comes with a clear mathematical definition and a corresponding interpretation. The framework thereby turns a weighted digraph into a readable structural representation of circular interdependence.

The next developments can build directly on this foundation. Alternative references may sharpen the detection of long, sparse circuits; further candidate-search procedures may widen the range of partitions explored; and time series can reveal how communities, allocations and oriented currents reorganize during structural change. A complementary extension would let the dependence matrix vary with the state of the system. The key theoretical advantage is that each of these questions can be posed with the same clear starting point: the circulation encoded in Lantner's determinant.

## Statement on the use of generative AI

I used OpenAI’s ChatGPT and Anthropic’s Claude as writing aids. These tools were primarily employed to translate the text into American academic English and to verify its consistency and mathematical accuracy. They were also used to refine the Python scripts (statistics, figures). I designed the method, checked the derivations, the code, the numerical results and the references, and take full responsibility for the content of the paper.

# Appendix A. Proofs

Propositions 1, 2, 6, 7 and 8 are proved in the text.

**Proposition 3 (trace formula).** For $|z|\rho < 1$, the Neumann series converges and $\mathrm{logdet}(I - zB) = \mathrm{trlog}(I - zB) = -\sum_{t \geq 1} z^t \, \mathrm{tr}(B^t)/t$, the series converging absolutely; the branch thus defined is the one starting from $J(0) = 0$. The equality with $-\sum_{\ell} \log(1 - z\lambda_{\ell})$ follows from $\mathrm{tr}(B^t) = \sum_{\ell} \lambda_{\ell}^{t}$. For $|z| = 1$, convergence is ensured by $\rho < 1$.

**Proposition 4 (removals and closed walks).** (i) By Cramer’s rule, $R_{ii}(z) = D_{\bar{\imath}}(z)/D(z)$. Applying Proposition 3 to $B$ and to the sub-matrix deprived of $i$,

$$\log R_{ii}(z) = \sum_t \frac{z^t}{t}\left[\mathrm{tr}(B^t) - \mathrm{tr}(B_{\bar{\imath}}^t)\right];$$

the difference of traces is the weight of the closed walks of length $t$ that visit $i$. (ii) The removal of the arc $(i,j)$ is a rank-one perturbation; by the matrix determinant lemma, $\det\left(I - zB^{(ij)}\right) = D(z)\left(1 + z\,b_{ij}R_{ji}(z)\right)$. Proposition 3 applied to the two matrices gives a difference of traces equal to the weight of the closed walks that use the arc at least once.

**Proposition 5 (determinant lemma).** This is the case $z = 1$ of the previous argument. Setting the coefficient $(i,j)$ of $M$ to zero amounts to adding $b_{ij}\,e_i e_j^\top$ to $M$, where $e_i$ is the $i$-th vector of the canonical basis. The matrix determinant lemma gives $\det\left(M + b_{ij}e_i e_j^\top\right) = \det(M)\left(1 + b_{ij}\,e_j^\top M^{-1} e_i\right)$, and $b_{ij} = -M_{ij}$.

**Proposition 9 (selectivity).** In a bipartite digraph, every arc links the two classes of nodes, and a closed walk alternates between them: its length is even. If $k$ is even and $s$ odd, all lengths of the class are odd, and $J_{k,s}(B[A]) = 0$. Otherwise, the class contains arbitrarily large even lengths: if $k$ is odd, $s + jk$ changes parity with $j$; if $k$ and $s$ are even, all its lengths are even. A reciprocity $\{i,j\}$ produces the closed walk $(i\,j)^a$ of length $2a$ and weight $\left(b_{ij}b_{ji}\right)^a > 0$, hence $J_{k,s} > 0$.

**Proposition 10 (invariance to the reading direction).** See the text; one uses $\det\left((E^{-1}X^\top E)[A]\right) = \det(X[A])$ for every set of indices $A$, every square matrix $X$ and every invertible diagonal matrix $E$. The arc masses of the transposed reading are those of the reverse arcs, so that trajectories coincide up to transposition when ties are broken in a paired manner. For parity in $K$: $\mathrm{tr}((S - K)^t) = \mathrm{tr}(((S + K)^\top)^t) = \mathrm{tr}((S + K)^t)$; for $t = 2$, $\mathrm{tr}(SK) = 0$ and $\mathrm{tr}(K^2) = -\| K \|_F^2$; for $t = 3$, the terms of odd degree in $K$ have zero trace and the three terms of degree 2 have the same trace $\mathrm{tr}(SK^2)$.

**Proposition 11 (bounds, decomposition, generalization).** (i) For every $t$, $\sum_b \mathrm{tr}\,(B[A_b]^t) \leq \mathrm{tr}(B^t)$, the closed walks internal to a block being closed walks of the network, of positive weight and counted only once. One sums over the lengths of the class, weighted by $r^t/t$. (ii) and (iii): see the text.

**Proposition 12 (merger gain).** Order the nodes of $U \cup V$ and write

$$I - rB[U \cup V] = \begin{pmatrix} I - rB[U] & -rB_{UV} \\ -rB_{VU} & I - rB[V] \end{pmatrix}.$$

By the Schur complement, its determinant equals

$$\begin{aligned} D_{U \cup V}(r) &= D_U(r)\det(I - rB[V] - r^2 B_{VU}R_U(r)B_{UV}) \\ &= D_U(r)\,D_V(r)\det(I - r^2 R_V(r)B_{VU}R_U(r)B_{UV}), \end{aligned}$$

hence $\Lambda_{U,V} = -\log\det\left(I - T_{U,V}\right)$. Positivity follows from Proposition 11 (i) applied to the partition $\{U, V\}$ of $U \cup V$. The variation of the criterion follows from the fact that the merger adds $2|U||V|$ internal ordered pairs. The identity has been checked numerically to within $10^{-15}$.

**Proposition 13 (mass bound).** $\mathrm{tr}(B^t) = \sum_\ell \lambda_\ell^t \leq \sum_\ell |\lambda_\ell|^t \leq n\rho^t$, hence

$$J_{k,0} \leq n \sum_{j \geq 1} \frac{\rho^{jk}}{jk} = -\frac{n}{k}\log\left(1 - \rho^k\right).$$

**Proposition 14 (detectability).** Dissolving a block $A_b$ into singletons subtracts $J_{k,s}(B[A_b])$ from internalization and $\frac{n_b(n_b-1)}{n(n-1)}J_{k,s}$ from the reference; the operation strictly increases $\Delta_{k,s}$ if and only if the condition of the statement is not satisfied. Pruning applies it to each block of the partition retained.

**Proposition 15 (marginal sensitivity).** Since $d\mathrm{logdet}(I - zB) = -z\,\mathrm{tr}(R\,dB)$, one has $\partial J/\partial b_{ij} = zR_{ji}$, hence the expression of $\Gamma$. Non-negativity follows from $R = \sum_{t\geq 0} z^t B^t \geq 0$. One has $\sum_j \Gamma_{ij} = z\sum_j b_{ij} R_{ji} = z(BR)_{ii}$ and $\sum_j \Gamma_{ji} = z\sum_j b_{ji} R_{ij} = z(RB)_{ii}$; and $BR = RB$ since $R$ is a series in $B$. Finally $\sum_{ij} \Gamma_{ij} = z\,\mathrm{tr}(BR)$ and $J'(z) = \sum_{t\geq 1} z^{t-1}\,\mathrm{tr}(B^t) = \mathrm{tr}(BR)$.

**Proposition 16 (complete and balanced allocation).** (i) Each term of the series is non-negative. (ii) $\sum_{ij} b_{ij}\,(B^{t-1})_{ji} = \mathrm{tr}(B^t)$, and one sums over $t$. (iii) $\sum_j b_{ij}\,(B^{t-1})_{ji} = (B^t)_{ii} = \sum_j (B^{t-1})_{ij}\,b_{ji}$, for each $t$. (iv) The product $b_{ij}(B^{t-1})_{ji}$ is the sum of the weights of the closed sequences $(i, j, k_1, \ldots, k_{t-2}, i)$, that is, of the closed walks rooted at $i$ whose first step is $(i, j)$. For the reading in equal shares, let $\gamma$ be a closed sequence of length $t$, of weight $w$ and of period $d$ (the smallest circular shift that leaves it invariant). Its orbit under circular shifts contains $t/d$ distinct sequences, which together contribute $\frac{z^t}{t} \cdot \frac{t}{d}\,w = z^t w/d$ to $J$. Among the $t$ shifts, in which each distinct sequence appears $d$ times, those that begin with the arc $(i, j)$ number $n_{ij}(\gamma)$, the number of occurrences of the arc. The orbit therefore contributes

$$\frac{z^t}{t} \cdot \frac{n_{ij}(\gamma)}{d}\,w = \frac{z^t w}{d} \cdot \frac{n_{ij}(\gamma)}{t}$$

to $C_{ij}$: the fraction $n_{ij}/t$ of its weight, that is, an equal share per step.

**Proposition 17 (Aumann–Shapley).** Since $\det(I - zB) = \det\big(I - (zB)\big)$, one has $J(z; B) = J(1; zB)$, and $\partial J(z;\cdot)/\partial b_{ij}$ evaluated at $uB$ equals $z[(I - zuB)^{-1}]_{ji}$. With $v = zu$,

$$b_{ij}\int_0^1 z\,[(I - zuB)^{-1}]_{ji}\,du = b_{ij}\int_0^z R_{ji}\,(v)\,dv = \int_0^z \frac{\Gamma_{ij}(v)}{v}\,dv = C_{ij}(z).$$

**Proposition 18 (invariance under diagonal similarity).** (i) $(E^{-1}BE)^{t-1} = E^{-1}B^{t-1}E$, so, writing $e_i$ for the diagonal entries of $E$,

$$(E^{-1}BE)_{ij}[(E^{-1}BE)^{t-1}]_{ji} = e_i^{-1}b_{ij}e_j \cdot e_j^{-1}(B^{t-1})_{ji}e_i = b_{ij}(B^{t-1})_{ji};$$

the spectral radius is unchanged. (ii) If $E_1E_2 = \mathrm{diag}(m)$, then $E_1^{-1}WE_2^{-1} = E_1^{-1}\mathrm{diag}(m)\,B\,E_2^{-1} = E_2BE_2^{-1}$, and (i) applies. (iii) $C_{ij}(B^\top) = \sum_t \frac{z^t}{t}\,b_{ji}(B^{t-1})_{ij} = C_{ji}(B)$. The capacities of $W^\top$ are those of $W$; by (ii) applied to $W^\top$, the row normalization of $W^\top$ gives the same allocation as its column normalization $W^\top\mathrm{diag}(m)^{-1} = B^\top$, hence $C(W^\top) = C(B^\top) = C(W)^\top$.

**Proposition 19 (allocation and removals).** The rooted walks whose first step is $(i, j)$ form a part of those that use $(i, j)$: $\nu_{ij}(t) \leq \mu_{ij}(t)$. If such a walk exists, its shift by one step still uses $(i, j)$ but begins with an arc starting from $j \neq i$: the inequality is strict. Likewise, $(B^t)_{ii}$ counts the walks rooted at $i$, which form a strict part of those that visit $i$. One sums over $t$ with the weights $z^t/t$. For the sums, $\sum_{ij} \mu_{ij}\,(t)$ counts each rooted walk as many times as it uses distinct arcs, and $\sum_i \mu_i\,(t)$ as many times as it visits distinct nodes; without self-loops, these two numbers are at least 2. For the remark on internalization, the walks confined within a block use only intra-block arcs; their first steps are therefore intra-block, and $J(B[A_b])$ is at most the sum of the $C_{ij}$ over the arcs of $A_b$.

**Proposition 20 (divergence-free current).** (i) $\Omega\mathbf{1} = 1/2\,(C\mathbf{1} - C^\top\mathbf{1}) = 0$ by Proposition 16 (iii). (ii) follows from Proposition 18 (iii). (iii) By Proposition 18 (ii), $C(\hat{B}) = C(B)$. Now $\hat{B}(W^\top) = \hat{B}(W)^\top = S - K$; so $C(S - K) = C(S + K)^\top$, which gives $\Sigma(S - K) = \Sigma(S + K)$ and $\Omega(S - K) = -\Omega(S + K)$.

**Proposition 21 (first orders).** $C_{ij}^{(2)} = \frac{z^2}{2} b_{ij} b_{ji}$ is symmetric. $C_{ij}^{(3)} = \frac{z^3}{3} b_{ij} (B^2)_{ji}$ with $(B^2)_{ji} = \sum_k b_{jk}\, b_{ki}$; one forms $1/2\,(C^{(3)} - C^{(3)\top})$.

**Proposition 22 (reversibility).** (i) For a normalization $B = E_1^{-1} W E_2^{-1}$, with diagonal entries $e_{1i}$ and $e_{2i}$,

$$\frac{b_{ij}}{b_{ji}} = \frac{w_{ij}}{w_{ji}} \cdot \frac{e_{1j}\, e_{2i}}{e_{1i}\, e_{2j}};$$

along a cycle, the diagonal factors cancel out and the criterion on $W$ is equivalent to the criterion on $B$. In each connected component of the undirected support, choose a root $v_0$ and a spanning tree; set $g_{v_0} = 1$ and, for every edge of the tree linking $i$ to its descendant $j$, $g_j = g_i\, b_{ji}/b_{ij}$. For an edge $(i, j)$ outside the tree, the cycle it closes with the tree and the criterion still give $g_j/g_i = b_{ji}/b_{ij}$. With $E = \mathrm{diag}(\sqrt{g})$, $(E^{-1}BE)_{ij} = b_{ij}\sqrt{g_j/g_i} = \sqrt{b_{ij} b_{ji}}$, a symmetric matrix. By Proposition 18 (i), $C(B) = C(E^{-1}BE)$, and by Proposition 18 (iii), the allocation of a symmetric matrix is symmetric. (ii) If $c_i > 0$ and $C_{ij} > 0$, then $c_j \geq C_{ij} > 0$; the restriction to the nodes of positive participation is therefore closed. The rows of $P$ sum to 1, and $\sum_i c_i\, P_{ij} = \sum_i C_{ij} = c_j$. Reversibility reads $c_i P_{ij} = c_j P_{ji}$, that is, $C_{ij} = C_{ji}$.

**Proposition 23 (modal representation).** A real antisymmetric matrix is normal; there exists an orthogonal matrix $Q$ such that $Q^\top \Omega Q$ is block diagonal, made of blocks $\begin{pmatrix} 0 & -\sigma_h \\ \sigma_h & 0 \end{pmatrix}$ and of zeros. The associated columns $(p_h, q_h)$ satisfy $\Omega p_h = \sigma_h q_h$ and $\Omega q_h = -\sigma_h p_h$, and the proposed sum coincides with $\Omega$ on the basis formed by the columns of $Q$. The entry $(i, j)$ equals

$$\sigma_h (q_{ih} p_{jh} - p_{ih} q_{jh}) = \sigma_h a_{ih} a_{jh} (\sin\phi_{ih} \cos\phi_{jh} - \cos\phi_{ih} \sin\phi_{jh}).$$

Finally $\sum_i a_{ih}^2 = \| p_h \|^2 + \| q_h \|^2 = 2$. The rotation $p' = \cos\theta\, p + \sin\theta\, q$, $q' = -\sin\theta\, p + \cos\theta\, q$ still satisfies $\Omega p' = \sigma q'$ and replaces each $u_{ih}$ by $e^{-i}\, u_{ih}$. One also checks that $\Omega(p_h - iq_h) = i\sigma_h (p_h - iq_h)$.

**Proposition 24 (centering of modes).** By Proposition 20 (i), $\mathbf{1} \in \ker\Omega$. Since $p_h = -\Omega q_h/\sigma_h$ belongs to the image of $\Omega$, which is the orthogonal complement of $\ker\Omega^\top = \ker\Omega$, one has $\mathbf{1}^\top p_h = 0$; likewise for $q_h$. Hence $\sum_i u_{ih} = 0$. Moreover $\sum_i u_{ih}^2 = \| p_h \|^2 - \| q_h \|^2 + 2i\, p_h^\top q_h = 0$. (i) A mode carried by a single node would have $u = 0$; carried by two nodes, it would have $u_2 = -u_1$ and $2u_1^2 = 0$; both cases contradict $\sum_i |u_{ih}|^2 = 2$. (ii) If the mode is carried by three nodes, $u_3 = -(u_1 + u_2)$ and $0 = u_1^2 + u_2^2 + (u_1 + u_2)^2 = 2(u_1^2 + u_1 u_2 + u_2^2)$. The ratio $x = u_1/u_2$ satisfies $x^2 + x + 1 = 0$, so $x = e^{\pm 2i\pi/3}$: the three numbers have the same modulus and are pairwise $2\pi/3$ apart. The condition $3a^2 = 2$ gives $a = \sqrt{2/3}$.

# Appendix B. Journal acronyms

**Table 16. The 42 economics journals of the citation network (Pieters and Baumgartner, 2002).**

| Acronym | Journal |
| --- | --- |
| AER | *American Economic Review* |
| AJAE | *American Journal of Agricultural Economics* |
| BPEA | *Brookings Papers on Economic Activity* |
| CJE1 | *Cambridge Journal of Economics* |
| CJE2 | *Canadian Journal of Economics* |
| E | *Econometrica* |
| EG | *Economic Geography* |
| EHR | *Economic History Review* |
| EI | *Economic Inquiry* |
| EJ | *Economic Journal* |
| EER | *European Economic Review* |
| EEH | *Explorations in Economic History* |
| HE | *Health Economics* |
| IER | *International Economic Review* |
| JCE | *Journal of Comparative Economics* |
| JDE | *Journal of Development Economics* |
| JE | *Journal of Econometrics* |
| JEH | *Journal of Economic History* |
| JEL | *Journal of Economic Literature* |
| JEP | *Journal of Economic Perspectives* |
| JET | *Journal of Economic Theory* |
| JEEM | *Journal of Environmental Economics and Management* |
| JHE | *Journal of Health Economics* |
| JHR | *Journal of Human Resources* |
| JIE | *Journal of International Economics* |
| JLE1 | *Journal of Labor Economics* |
| JLE2 | *Journal of Law and Economics* |
| JLEO | *Journal of Law, Economics and Organization* |
| JME1 | *Journal of Mathematical Economics* |
| JME2 | *Journal of Monetary Economics* |
| JPE1 | *Journal of Political Economy* |
| JPE2 | *Journal of Public Economics* |
| JUE | *Journal of Urban Economics* |
| LAE | *Land Economics* |
| NTJ | *National Tax Journal* |
| OBES | *Oxford Bulletin of Economics and Statistics* |
| OEP | *Oxford Economic Papers* |
| QJE | *Quarterly Journal of Economics* |
| RJE | *Rand (Bell) Journal of Economics* |
| RES1 | *Review of Economic Studies* |
| RES2 | *Review of Economics and Statistics* |
| WD | *World Development* |

# Appendix C. Calibration of the number of REGE iterations

The number of iterations is calibrated on the benchmark of Section 11.4 before any application to real data. For each object and each number of iterations, we compute, over six draws and three noise levels ($\varepsilon = 0, 0.1$ and $0.2$), the AUC of circulatory roles and the “same copy” AUC. The score retained is the former minus the deviation of the latter from 0.5 (Table 17).

**Table 17. Calibration score (mean over 18 simulated networks).**

| Iterations | 1 | 2 | 3 | 4 | 5 | 8 | 12 | 16 |
| --- | --- | --- | --- | --- | --- | --- | --- | --- |
| $B$ | 0.692 | 0.778 | 0.772 | 0.757 | 0.740 | 0.699 | 0.679 | 0.674 |
| $C$ | 0.857 | 0.920 | 0.904 | 0.907 | 0.893 | 0.872 | 0.843 | 0.814 |
| $C^{\text{odd}}$ | 0.801 | 0.841 | 0.838 | 0.827 | 0.815 | 0.773 | 0.733 | 0.708 |

For the three objects, the score peaks at two or three iterations and then decreases. The recognition of roles deteriorates while community contamination increases: the “same copy” AUC of $B$ goes from 0.51 at three iterations to 0.58 at sixteen, and that of $C$ from 0.48 to 0.53. We therefore retain three iterations, in the middle of the plateau. This choice affects real data. In an earlier version, REGE was iterated eight times and the roles of the cat cortex seemed to recognize the functional systems better on $C$ than on $B$. The advantage disappears at three iterations, which shows that it came from the community drift of REGE and not from the change of object.

# Appendix D. Implementation, data and conventions

**Code.** Computations are carried out in Python (NumPy, SciPy, scikit-learn, NetworkX and Matplotlib). Two sets of scripts, written independently, implement the method. The first computes the normalization, the filtered circularity, the arc masses, the criterion, procedures A, B and H, pruning and the maximum rule, the checkerboard null model and the orientation placebo, the allocation and its odd part, the oriented current and its modes; it produces the figures and the statistics of Tables 3, 7 and 9. The second re-implements the partition procedures, the length filters and the null model. Both give the same observed values of the criterion for the four networks and all classes of lengths, and their null distributions agree (for the cat cortex and all lengths, mean values of 0.863 and 0.865 over 100 rewirings). Roles are computed with a REGE implementation with separately normalized incoming and outgoing profiles. The seeds of the random generators are fixed. The reproduction of the first application serves as a first check: 19 blocks and $\Delta = 0.4056$ for procedure A with all lengths. The following results were obtained with an earlier version of the scripts and have not been recomputed with the current ones: the detection frequencies of Figure 5, the Louvain and Infomap rows of Table 5, the triangle and Hodge rows of Table 8, the likelihood comparison of Section 4.6, the role classes of Section 12.4, and the role scores of Tables 11 and 15 and of Appendix C. A companion computational archive contains the core implementation, figure scripts and saved numerical arrays. It is not a complete replication package: the citation and cortical matrices and BACI extracts are not included. The missing inputs and the earlier role and benchmark scripts are available from the author on request. The archive documents its scope and input paths.

**Identity checks.** The identities of Section 9 are checked numerically on the four networks of Section 12: sum of $C$ equal to $J$, duality by transposition, invariance under diagonal similarity and under the direction of normalization, $\Omega \mathbf{1} = 0$, centering of modes, modal reconstruction of $\Omega$ and inequalities of Proposition 19. All deviations are below $10^{-13}$.

**Data.** The citation data come from Pieters and Baumgartner (2002) and the cat cortex from Scannell et al. (1999) in the version of Zamora-López et al. (2010). The trade layers are extracted from BACI (Gaulier and Zignago, 2010) for 2023. The input–output data come from the WIOD, 2013 release, world table of 2011, obtained through the R package wiod (B. Quast and O. Reiter); the 373-node network is rebuilt from it by the selection described in Section 12.5.

**Sign convention for modes.** The sign convention of modes is that of Section 10.4: $\Omega p_h = \sigma_h q_h$ and $\phi_{ih} = \mathrm{atan2}(q_{ih}, p_{ih})$. Linear-algebra libraries return for $+i\sigma_h$ an eigenvector proportional to $p_h - iq_h$, whose argument is $-\phi_{ih}$. Using this argument directly reverses the apparent direction of rotation of all modes. The direction of the loops reported in the text is read directly on the entries of $\Omega$, which depends on no convention.

# Appendix E. Notation

Table 18 relates the notation of Lebert (2026a) to this paper; Table 19 defines the main symbols. Here $D(z)$ denotes the determinant, $\Delta$ the partition criterion, $C$ the allocation and $t$ the length of walks, not time.

**Table 18. Correspondence with the notation of the first paper.**

| Object | Lebert (2026a) | This paper |
| --- | --- | --- |
| Flow matrix | $X = (x_{ij})$ | $W = [w_{ij}]$ |
| Out- and in-totals of node $i$ | $E_i$, $M_i$ | $s_i^{\mathrm{out}}$, $s_i^{\mathrm{in}}$ |
| Margin (capacity) | $q_i = \max(E_i, M_i)$, $Q$ | $m_i$, $\mathrm{diag}(m)$ |
| Normalized coefficient matrix | $\Phi = Q^{-1}X$ | $B = \mathrm{diag}(m)^{-1}W$ |
| Ghosh (interdependence) matrix | $G = I - \Phi$ | $M = I - B$ |
| Determinant (diffusion index) | $D = \det(I - \Phi)$ | $D(1) = \det M$ |
| Log-determinant | $\log D$ | $-J$ |
| Lantner centrality | $L_i = D_{-i}/D$ | $L_i = R_{ii}(1)$ |
| Closed walks of a given length | $\mathrm{Tr}(\Phi^k)$, order $k$ | $\mathrm{tr}(B^t)$, length $t$ |
| Partition and its blocks | $\mathcal{P} = (N_1, \ldots, N_P)$ | $\Pi = \{A_1, \ldots, A_K\}$ |
| Window-induced determinant | $D^\circ = \prod_r D_r$ | $\exp\left(-J^{\mathrm{intra}}(\Pi)\right)$ |

**Table 19. Main symbols of this paper.**

| Symbol | Meaning |
| --- | --- |
| $D(z)$, $R(z)$, $J(z)$ | Determinant polynomial, resolvent, circularity at $z$; $J = J(1)$ |
| $f_{ij}$, $\log f_{ij}$ | Arc factor and circulation mass of the arc $(i,j)$ |
| $J^{\mathrm{intra}}(\Pi)$, $\Delta(\Pi)$ | Internalized interdependence and internalization criterion |
| $(k,s)$, $J_{k,s}$, $\Delta_{k,s}$ | Lengths congruent to $s$ modulo $k$, and filtered quantities |
| $r$ | Real horizon in $(0,1]$ |
| $\Lambda_{U,V}$, $T_{U,V}$ | Merger gain of two blocks and round-trip operator |
| $\hat{B} = S + K$ | Symmetric normalization: reciprocity and bilateral imbalances |
| $\Gamma_{ij}$ | Marginal circulatory sensitivity of the arc $(i,j)$ |
| $C$, $C^{(t)}$, $C^{\mathrm{odd}}$ | Allocation of circularity, its layer of length $t$, its odd part |
| $c_i$, $\alpha_i^{(t)}$, $N_i^{\mathrm{eff}}$ | Node participation $i$, length profile, partner diversity |
| $\Sigma$, $\Omega$ | Non-oriented and oriented components of the allocation |
| $\sigma_h$, $(a_{ih}, \phi_{ih})$ | Singular value of mode $h$ and oriented position of node $i$ in it |
| $\omega_h$, $N_\Omega$ | Share of oriented energy of mode $h$, effective number of modes |
| $\iota_i$ | Irreversibility of node $i$ |
| $\kappa$ | Logarithm of the cycle ratio |

The marginal sensitivity $\Gamma_{ij}$, indexed by two nodes, should not be confused with the merger gain $\Lambda_{U,V}$, indexed by two blocks; nor the Lantner centrality $L_i$ with the allocation $C$.